\documentclass[12pt]{scrartcl}

\newcommand{\FileAuthor}{%
  \begin{tabular}{@{}c@{\hspace{2.5em}}c@{}}
  {Lucas D. Konrad} &
  {Nikolas Kuschnig} \\[.1em]
  \small\textit{Vienna University of Economics and Business} &
  \small\textit{Monash University} \\[.1em]
  \small\href{mailto:lucas.konrad@wu.ac.at}{\textcolor{ink}{lucas.konrad@wu.ac.at}} &
  \small\href{mailto:nikolas.kuschnig@monash.edu}{\textcolor{ink}{nikolas.kuschnig@monash.edu}}
  \end{tabular}%
}
\newcommand{\FileAuthorShort}{%
  Konrad,~L.D. and Kuschnig,~N.%
}
\newcommand{\FileVersionDate}{December 3\textsuperscript{rd}, 2026}
\newcommand{\FileDate}{%
  \FileVersionDate
}
\newcommand{\FileTitle}{ Tipping Fractions for Regression Conclusions }
\newcommand{\FileSubtitle}{  }
\newcommand{\FileSubject}{  }
\newcommand{\FileKeywords}{ sensitivity analysis, selective attrition, regression diagnostics, breakdown inference }

\KOMAoptions{
    paper=a4,
    twoside=semi,
    BCOR=0pt,
    DIV=9,
    headinclude=false,
    footinclude=false,
    mpinclude=true
}

\usepackage{microtype}
\usepackage{setspace}
\usepackage{fontspec}
\usepackage{mathtools}
\usepackage{amsthm}
\usepackage{unicode-math}
\usepackage{xcolor}
\definecolor{main}{HTML}{008080}
\definecolor{link}{HTML}{006060}
\definecolor{crosslink}{HTML}{006060}
\definecolor{url}{HTML}{006060}

\definecolor{ink}{HTML}{0f0f0f}
\definecolor{main}{HTML}{008080}
\definecolor{alt}{HTML}{800080}

\usepackage{graphicx}
\usepackage{booktabs}
\usepackage{array}
\usepackage{longtable}

\usepackage{tikz} 
\usepackage{pgfplots} 
\pgfplotsset{compat=1.18}
\usetikzlibrary{arrows.meta}
\tikzset{
  ci segment/.style={
    line width=1.4pt,
    {Bar[width=7pt]}-{Bar[width=7pt]},
  },
}

\setkomafont{caption}{\small}
\setkomafont{captionlabel}{\scshape}

\usepackage{enumitem}

\usepackage[
    backend=biber,
    style=ext-authoryear-comp,
    giveninits=true,
    uniquename=false,
    maxcitenames=3,
    date=year,
    doi=true,
    isbn=false,
    eprint=false,
    url=false,
    natbib=true
]{biblatex}
\usepackage{csquotes}

\usepackage[singlespacing=true]{scrlayer-scrpage}
\clearpairofpagestyles

\automark[section]{section}
\lehead[]{\FileTitle}
\rehead[]{\FileAuthorShort}
\lohead[]{\rightmark}
\setkomafont{pageheadfoot}{\footnotesize}
\setkomafont{pagehead}{\itshape}

\setkomafont{title}{\LARGE\bfseries\sffamily}
\setkomafont{subtitle}{\Large\bfseries\sffamily}
\setkomafont{author}{\large\normalfont}
\setkomafont{date}{\normalsize}

\usepackage[
    pdfencoding=unicode,
    colorlinks=true,
    linkcolor=link,
    filecolor=crosslink,
    citecolor=link,
    urlcolor=url,
    anchorcolor=link,
    bookmarksdepth=section
]{hyperref}

\hypersetup{
    pdfauthor={\FileAuthorShort},
    pdftitle={\FileTitle},
    pdfsubject={\FileSubject},
    pdfkeywords={\FileKeywords},
    pdfcreator={LaTeX},
    pdfproducer={LaTeX}
}

\usepackage[capitalize,nosort]{cleveref}

\title{\FileTitle}
\subtitle{\FileSubtitle}
\author{\FileAuthor}
\date{\FileDate}
\newcommand{\R}{\mathbb{R}}
\newcommand{\E}{\mathbb{E}}
\newcommand{\Var}{\mathbb{V}}

\newcommand{\Pop}{{P}}
\newcommand{\Prob}{\mathbb{P}}
\newcommand{\GG}{\mathbb{G}}
\newcommand{\indic}[1]{\mathbb{1}\{#1\}}
\newcommand{\indep}{\perp\!\!\!\perp}
\newcommand{\plim}{\xrightarrow{\ p\ }}
\newcommand{\dlim}{\xrightarrow{\ d\ }}
\newcommand{\norm}[1]{\left\| #1 \right\|}
\newcommand{\abs}[1]{\left| #1 \right|}
\newcommand{\quant}[1]{F^{-1}_{#1}}
\newcommand{\Normal}{\mathrm{N}}

\newcommand{\gG}{\mathcal{G}}
\newcommand{\Set}{\mathcal{S}} 
\newcommand{\gU}{\mathcal{U}}
\newcommand{\fP}{\mathcal{P}} 
\newcommand{\Tp}{\mathrm{T}_p} 

\newcommand{\vth}{\vartheta}
\newcommand{\ddir}{{\delta}}
\newcommand{\Ddir}{{\hat\delta}}
\newcommand{\dsc}{{\delta^{\mathrm{sc}}}} 
\newcommand{\Ba}{{B_a}} 
\newcommand{\xia}{{\xi_a}} 
\newcommand{\Envel}{\Phi_a} 
\newcommand{\gradient}{G_a} 
\newcommand{\rhat}{\hat r}

\newtheorem{proposition}{Proposition}
\newtheorem{corollary}{Corollary}
\newtheorem{assumption}{Assumption}
\newtheorem{theorem}{Theorem}
\newtheorem{lemma}{Lemma}
\newtheorem{remark}{Remark}
\newtheorem{definition}{Definition}
\newtheorem{example}{Example}

\renewcommand{\thecondition}{N\arabic{condition}}

\crefname{assumption}{Assumption}{Assumptions}
\Crefname{assumption}{Assumption}{Assumptions}
\crefname{condition}{Condition}{Conditions}
\Crefname{condition}{Condition}{Conditions}
\crefname{remark}{Remark}{Remarks}
\Crefname{remark}{Remark}{Remarks}
\crefname{corollary}{Corollary}{Corollaries}
\Crefname{corollary}{Corollary}{Corollaries}
\crefname{example}{Example}{Examples}
\Crefname{example}{Example}{Examples}

\providecommand{\MSMathTheta}{0.36935}
\providecommand{\MSMathThetaDisplay}{0.3693}
\providecommand{\MSMathN}{535}
\providecommand{\MSMathHalfK}{31}
\providecommand{\MSMathHalfShare}{5.79}
\providecommand{\MSMathHalfInterval}{[3.36,8.60]}
\providecommand{\MSMathHalfIntervalLower}{3.36}
\providecommand{\MSMathHalfIntervalUpper}{8.60}

\providecommand{\MSMathSignK}{77}
\providecommand{\MSMathSignShare}{14.39}
\providecommand{\MSMathSignLower}{8.41}

\providecommand{\MSMathHalfOffered}{15}
\providecommand{\MSMathHalfControls}{16}
\providecommand{\MSMathHalfRefit}{0.1843}
\providecommand{\MSMathHalfThreshold}{0.1847}

\providecommand{\STARTheta}{4.205}
\providecommand{\STARFocalN}{62}
\providecommand{\STARHalfArmShare}{12.9}
\providecommand{\STARHalfRefit}{1.867}
\providecommand{\STARHalfBaseline}{78.11}
\providecommand{\STARHalfResidual}{14.98}

\pgfmathsetmacro{\tippingHalfX}{100*\MSMathHalfK/\MSMathN}
\pgfmathsetmacro{\tippingSignX}{100*\MSMathSignK/\MSMathN}
\pgfmathsetmacro{\tippingHalfY}{\MSMathTheta/2}
\pgfmathsetmacro{\tippingSignY}{\MSMathTheta}

\begin{document}
\maketitle

\begin{abstract} \noindent
  How much selective loss would it take to overturn a regression conclusion?
  We develop inference for the \emph{population tipping fraction} --- the smallest population share whose selective loss overturns that conclusion with the reference adjustments held fixed.
  Ranking observations by their signed support for the conclusion gives the exact sample deletion count, and interpolation estimates the population share.
  We construct confidence intervals by testing the remaining support at candidate loss shares, jointly accounting for the fitted reference adjustments and any coefficient floor estimated from the data.
  In Mindspark, excluding $\MSMathHalfK$ of $\MSMathN$ assessed students cuts the estimated math gain by at least half.
  The $95\%$ interval for the halving share, $[\MSMathHalfIntervalLower$--$\MSMathHalfIntervalUpper\%]$, lies entirely below the $13.6\%$ loss benchmark --- adverse loss of that size would halve the population math gain.
\end{abstract}

\pagebreak

\section{Introduction}
\label{sec:intro}

A regression estimate can be precise without being broadly supported by the data.
In the Mindspark education experiment, which offered students an after-school program with personalized software and instructor support, the estimated effect on math achievement is positive and statistically significant \citep{muralidharan2019Disrupting}.
Adversarially excluding $\MSMathHalfK$ of the $\MSMathN$ assessed students ($\MSMathHalfShare$\%) cuts the estimated gain by at least half, holding both full-sample reference adjustments fixed.
What share of the population would have to be lost to halve that gain --- or erase it altogether --- and how precisely can we infer those shares from the data?

We study the \emph{population tipping fraction}, the smallest share of a reference population whose selective exclusion overturns a specified regression conclusion under fixed reference adjustments.
The conclusion may be that a coefficient is positive, exceeds a policy threshold, or remains above a specified fraction of its reference magnitude.
This share provides a targeted ``third number'' alongside the estimate and standard error, measuring robustness to who is represented in the analysis.\footnote{
  Reporting a ``third number'' alongside the estimate and standard error also motivates \citet{giordano2026Automatic,giordano2026Automatic2} for sample deletion and \citet{spini2026Simple} for robustness to covariate shifts.
}
If the share at risk of loss falls below the tipping fraction, it is too small to overturn the conclusion --- even if the loss is as adverse as possible.

We use \emph{fixed reference adjustments} to isolate support for the original regression comparison.
Consider plotting endline achievement against treatment offer in Mindspark, adjusting both variables for baseline achievement in the full sample.
Holding these adjustments fixed keeps every student's coordinates unchanged as observations are excluded, so fitting a new slope measures how the remaining students support that original comparison.
A full refit instead re-estimates the control adjustments on the retained sample, shifting the remaining points and mixing lost support with a new control adjustment.
Fixing the adjustments isolates the effect of lost support, and refitting on the retained observations then checks whether the same exclusion overturns the conclusion under unrestricted refitting.

\subsection{Contributions}

Our starting point is an \emph{exact link} between a sample audit and a population target.
We show that each observation contributes a signed support score combining its influence on the slope with the identifying variation lost upon its removal.
When net support is positive and at least one score is negative, deleting the largest contributors until they exhaust net support yields the exact minimum deletion count to overturn the sample conclusion.
Interpolation within the last deletion gives an estimator of the population tipping fraction.
This characterization draws on the score-over-curvature representation of \citet{konrad2026Finding} and the conditional value-at-risk of \citet{rockafellar2000Optimization}.

Our main contribution is \emph{inference for the population tipping fraction} when the support scores are estimated.
Selecting the most supportive observations generally breaks the full-population orthogonality of the adjusted outcome and regressor to the controls, and estimation error in the reference adjustments enters at first order.
We derive the influence of fitting both adjustments and any proportional floor, while an envelope argument shows that estimating the support-score cutoff adds no separate term.
We construct confidence intervals by inverting local sign tests of remaining support, avoiding score-density estimation and division by an estimated cutoff.
The interval identifies a preservation range below its lower endpoint and an overturning range above its upper endpoint, within the reporting range.

\begin{figure}[htbp]
  \centering
  \begin{tikzpicture}
  \begin{axis}[
    width=10cm, height=6cm,
    xmin=0, xmax=20, ymin=0, ymax=0.52,
    axis lines=left,
    axis line style={ink!65, line width=0.55pt},
    tick style={ink!50, line width=0.5pt},
    xtick={0,5,10,15,20},
    ytick={0,0.1,0.2,0.3,0.4,0.5},
    tick label style={font=\footnotesize, text=ink!85},
    xlabel={Excluded share (\%)},
    ylabel={Drop in math gain},
    label style={font=\small, text=ink},
    xlabel style={at={(axis description cs:0.5,-0.13)}, anchor=north},
    ylabel style={at={(axis description cs:-0.13,0.5)}, anchor=south},
    clip=false,
  ]
    \draw[ink!30, densely dotted, line width=0.65pt]
      (axis cs:0,\tippingHalfY) --
      (axis cs:\tippingHalfX,\tippingHalfY) --
      (axis cs:\tippingHalfX,0);
    \draw[ink!30, densely dotted, line width=0.65pt]
      (axis cs:0,\MSMathTheta) --
      (axis cs:\tippingSignX,\MSMathTheta) --
      (axis cs:\tippingSignX,0);
    \draw[ink!60, dashed, line width=0.8pt]
      (axis cs:13.6,0) -- (axis cs:13.6,0.50);
    \node[font=\scriptsize, text=ink, anchor=south] at (axis cs:13.6,0.50)
      {13.6\% benchmark};
    \addplot[ink!55, line width=0.8pt, no marks] coordinates {
      (0,0)
      (0.186915887850,0.000000000000) (0.186915887850,0.014598622526)
      (0.373831775701,0.014598622526) (0.373831775701,0.026943884034)
      (0.560747663551,0.026943884034) (0.560747663551,0.035104925259)
      (0.747663551402,0.035104925259) (0.747663551402,0.043121131857)
      (0.934579439252,0.043121131857) (0.934579439252,0.050782707676)
      (1.121495327103,0.050782707676) (1.121495327103,0.057254708064)
      (1.308411214953,0.057254708064) (1.308411214953,0.063110031899)
      (1.495327102804,0.063110031899) (1.495327102804,0.068913878560)
      (1.682242990654,0.068913878560) (1.682242990654,0.074717301653)
      (1.869158878505,0.074717301653) (1.869158878505,0.080505622234)
      (2.056074766355,0.080505622234) (2.056074766355,0.085976491048)
      (2.242990654206,0.085976491048) (2.242990654206,0.091414676627)
      (2.429906542056,0.091414676627) (2.429906542056,0.096759521713)
      (2.616822429907,0.096759521713) (2.616822429907,0.101960633572)
      (2.803738317757,0.101960633572) (2.803738317757,0.107106204120)
      (2.990654205607,0.107106204120) (2.990654205607,0.112231575231)
      (3.177570093458,0.112231575231) (3.177570093458,0.117373379551)
      (3.364485981308,0.117373379551) (3.364485981308,0.122348652657)
      (3.551401869159,0.122348652657) (3.551401869159,0.127342460452)
      (3.738317757009,0.127342460452) (3.738317757009,0.132262045782)
      (3.925233644860,0.132262045782) (3.925233644860,0.137175718197)
      (4.112149532710,0.137175718197) (4.112149532710,0.142094120363)
      (4.299065420561,0.142094120363) (4.299065420561,0.146980726429)
      (4.485981308411,0.146980726429) (4.485981308411,0.151780406331)
      (4.672897196262,0.151780406331) (4.672897196262,0.156542575502)
      (4.859813084112,0.156542575502) (4.859813084112,0.161293963026)
      (5.046728971963,0.161293963026) (5.046728971963,0.166060559082)
      (5.233644859813,0.166060559082) (5.233644859813,0.170843166448)
      (5.420560747664,0.170843166448) (5.420560747664,0.175574632358)
      (5.607476635514,0.175574632358) (5.607476635514,0.180235292626)
      (5.794392523364,0.180235292626) (5.794392523364,0.184873503416)
      (5.981308411215,0.184873503416) (5.981308411215,0.189460968766)
      (6.168224299065,0.189460968766) (6.168224299065,0.193780731294)
      (6.355140186916,0.193780731294) (6.355140186916,0.198106401569)
      (6.542056074766,0.198106401569) (6.542056074766,0.202435924422)
      (6.728971962617,0.202435924422) (6.728971962617,0.206766279246)
      (6.915887850467,0.206766279246) (6.915887850467,0.211047982617)
      (7.102803738318,0.211047982617) (7.102803738318,0.215320183333)
      (7.289719626168,0.215320183333) (7.289719626168,0.219608272347)
      (7.476635514019,0.219608272347) (7.476635514019,0.223850080386)
      (7.663551401869,0.223850080386) (7.663551401869,0.228091394403)
      (7.850467289720,0.228091394403) (7.850467289720,0.232315997570)
      (8.037383177570,0.232315997570) (8.037383177570,0.236464006969)
      (8.224299065421,0.236464006969) (8.224299065421,0.240574487242)
      (8.411214953271,0.240574487242) (8.411214953271,0.244659511394)
      (8.598130841121,0.244659511394) (8.598130841121,0.248736123437)
      (8.785046728972,0.248736123437) (8.785046728972,0.252805952268)
      (8.971962616822,0.252805952268) (8.971962616822,0.256803556365)
      (9.158878504673,0.256803556365) (9.158878504673,0.260815575204)
      (9.345794392523,0.260815575204) (9.345794392523,0.264820299651)
      (9.532710280374,0.264820299651) (9.532710280374,0.268824126339)
      (9.719626168224,0.268824126339) (9.719626168224,0.272827482873)
      (9.906542056075,0.272827482873) (9.906542056075,0.276831600804)
      (10.093457943925,0.276831600804) (10.093457943925,0.280848405250)
      (10.280373831776,0.280848405250) (10.280373831776,0.284860197849)
      (10.467289719626,0.284860197849) (10.467289719626,0.288884582361)
      (10.654205607477,0.288884582361) (10.654205607477,0.292912873038)
      (10.841121495327,0.292912873038) (10.841121495327,0.296949469356)
      (11.028037383178,0.296949469356) (11.028037383178,0.300903264990)
      (11.214953271028,0.300903264990) (11.214953271028,0.304872620814)
      (11.401869158879,0.304872620814) (11.401869158879,0.308836196987)
      (11.588785046729,0.308836196987) (11.588785046729,0.312816604230)
      (11.775700934579,0.312816604230) (11.775700934579,0.316808750967)
      (11.962616822430,0.316808750967) (11.962616822430,0.320747740957)
      (12.149532710280,0.320747740957) (12.149532710280,0.324643619793)
      (12.336448598131,0.324643619793) (12.336448598131,0.328533954983)
      (12.523364485981,0.328533954983) (12.523364485981,0.332408758361)
      (12.710280373832,0.332408758361) (12.710280373832,0.336254894027)
      (12.897196261682,0.336254894027) (12.897196261682,0.340075917045)
      (13.084112149533,0.340075917045) (13.084112149533,0.343892839703)
      (13.271028037383,0.343892839703) (13.271028037383,0.347715860460)
      (13.457943925234,0.347715860460) (13.457943925234,0.351534666548)
      (13.644859813084,0.351534666548) (13.644859813084,0.355335599356)
      (13.831775700935,0.355335599356) (13.831775700935,0.359072191949)
      (14.018691588785,0.359072191949) (14.018691588785,0.362770211958)
      (14.205607476636,0.362770211958) (14.205607476636,0.366483368288)
      (14.392523364486,0.366483368288) (14.392523364486,0.370205421581)
      (14.579439252336,0.370205421581) (14.579439252336,0.373934154923)
      (14.766355140187,0.373934154923) (14.766355140187,0.377671766165)
      (14.953271028037,0.377671766165) (14.953271028037,0.381410609296)
      (15.140186915888,0.381410609296) (15.140186915888,0.385153790228)
      (15.327102803738,0.385153790228) (15.327102803738,0.388906606473)
      (15.514018691589,0.388906606473) (15.514018691589,0.392643266492)
      (15.700934579439,0.392643266492) (15.700934579439,0.396391772258)
      (15.887850467290,0.396391772258) (15.887850467290,0.400135165247)
      (16.074766355140,0.400135165247) (16.074766355140,0.403858910466)
      (16.261682242991,0.403858910466) (16.261682242991,0.407594265624)
      (16.448598130841,0.407594265624) (16.448598130841,0.411343568502)
      (16.635514018692,0.411343568502) (16.635514018692,0.415103346515)
      (16.822429906542,0.415103346515) (16.822429906542,0.418865107051)
      (17.009345794393,0.418865107051) (17.009345794393,0.422627979442)
      (17.196261682243,0.422627979442) (17.196261682243,0.426388948862)
      (17.383177570093,0.426388948862) (17.383177570093,0.430120784030)
      (17.570093457944,0.430120784030) (17.570093457944,0.433840952709)
      (17.757009345794,0.433840952709) (17.757009345794,0.437553617993)
      (17.943925233645,0.437553617993) (17.943925233645,0.441210531233)
      (18.130841121495,0.441210531233) (18.130841121495,0.444873451531)
      (18.317757009346,0.444873451531) (18.317757009346,0.448551985345)
      (18.504672897196,0.448551985345) (18.504672897196,0.452238021579)
      (18.691588785047,0.452238021579) (18.691588785047,0.455937416592)
      (18.878504672897,0.455937416592) (18.878504672897,0.459608656611)
      (19.065420560748,0.459608656611) (19.065420560748,0.463283776682)
      (19.252336448598,0.463283776682) (19.252336448598,0.466931779036)
      (19.439252336449,0.466931779036) (19.439252336449,0.470546002250)
      (19.626168224299,0.470546002250) (19.626168224299,0.474174058702)
      (19.813084112150,0.474174058702) (19.813084112150,0.477797068329)
      (20.000000000000,0.477797068329) (20.000000000000,0.481436126095)
    };
    \draw[main, ci segment]
      (axis cs:\MSMathHalfIntervalLower,\tippingHalfY) --
      (axis cs:\MSMathHalfIntervalUpper,\tippingHalfY);
    \node[font=\scriptsize, text=main!85!black, anchor=north, yshift=-3pt]
      at (axis cs:9.0,\tippingHalfY)
      {95\% interval: \MSMathHalfIntervalLower--\MSMathHalfIntervalUpper\%};
    \draw[alt, ci segment]
      (axis cs:\MSMathSignLower,\tippingSignY) --
      (axis cs:20,\tippingSignY);
    \fill[main] (axis cs:5.794392523364,0.184873503416)
      circle[radius=2.2pt];
    \fill[alt] (axis cs:14.392523364486,0.370205421581)
      circle[radius=2.2pt];
    \node[font=\footnotesize, text=main!85!black,
          anchor=south east, align=right, xshift=16pt, yshift=5pt]
      at (axis cs:\tippingHalfX,\tippingHalfY)
      {Halve the gain\\\textbf{\MSMathHalfShare\%}};
    \node[font=\footnotesize, text=alt!80!black,
          anchor=north west, align=left, xshift=-2pt, yshift=-5pt]
      at (axis cs:\tippingSignX,\MSMathTheta)
      {Erase the gain\\\textbf{\MSMathSignShare\%}};
  \end{axis}
  \end{tikzpicture}
  \caption{
    Tipping shares for the adjusted Mindspark math gain.
    The step curve shows the largest drop in the adjusted math gain (in baseline standard deviations) from excluding a given share with the reference adjustments held fixed.
    Dots mark the first steps that halve the gain ($\MSMathHalfK$ students) or bring it to zero or below ($\MSMathSignK$ of $\MSMathN$).
    Horizontal segments give $95\%$ intervals for the population tipping fractions, and the dashed line marks the loss benchmark.
  }
  \label{fig:tipping-illustration}
\end{figure}
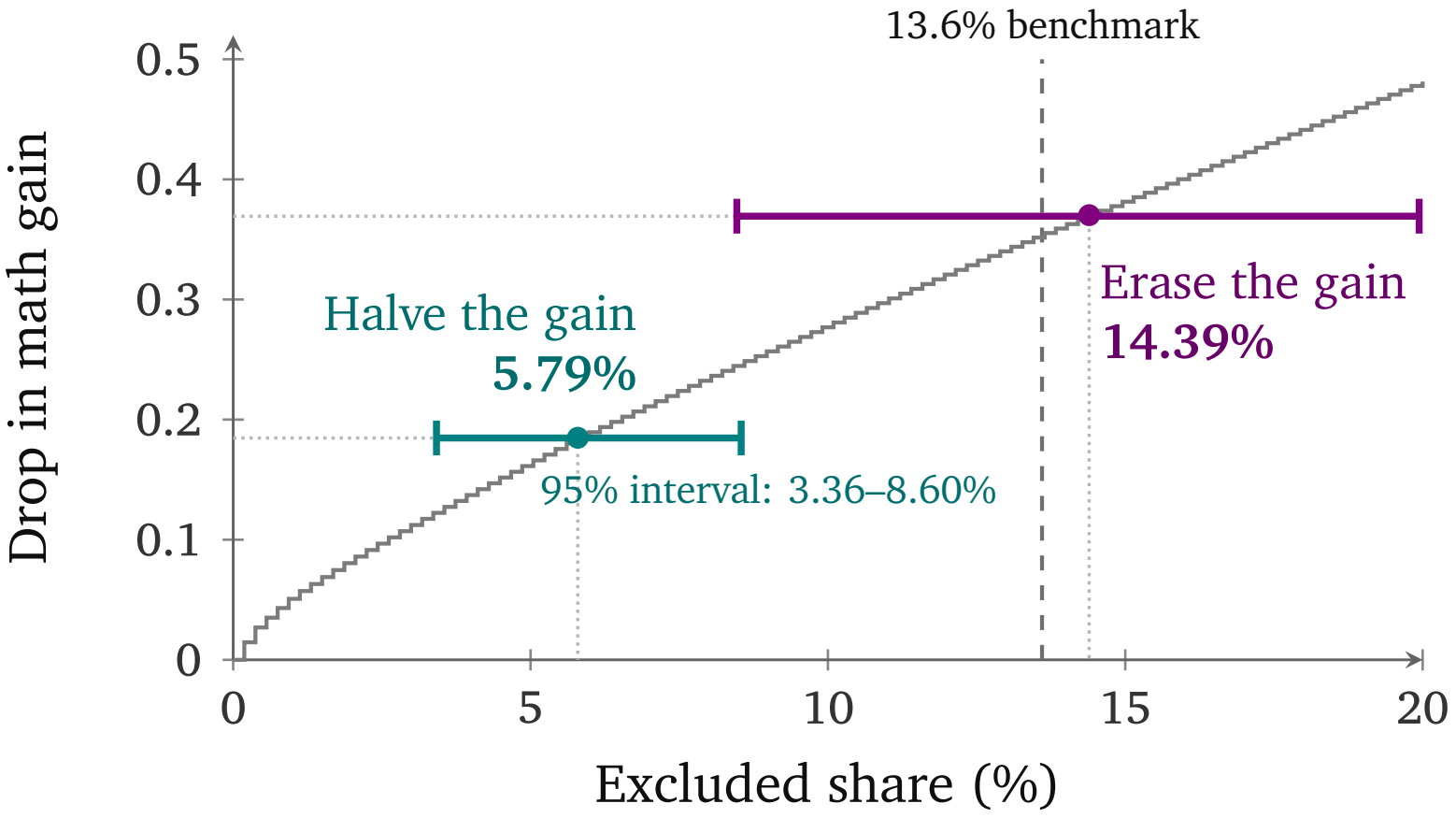

In Mindspark, $84$ of the $619$ lottery participants ($13.6\%$) lack the scores needed for the math regression.
\Cref{fig:tipping-illustration} uses this rate as a loss benchmark for further selective exclusions from the population with usable scores.
Erasing the gain in-sample takes $\MSMathSignK$ of $\MSMathN$ assessed students ($\MSMathSignShare\%$), above $13.6\%$.
The nominal $95\%$ interval begins at $\MSMathSignLower\%$, leaving open the possibility that such a loss could erase the population gain.
By contrast, the nominal $95\%$ interval for halving the gain lies entirely below $13.6\%$, placing that benchmark in the overturning range for the adjusted population gain.

Two further sample audits illustrate what the tipping set itself reveals.
In the Student Achievement and Retention Project \citep[STAR; see][]{angrist2009Incentives}, all eight students selected to halve the combined-offer coefficient received that offer.
For the differential effects of ruggedness on income \citep{nunn2012Ruggedness}, excluding ten countries reverses the sign under fixed adjustments. 
The selected countries carry more than half of the identifying variation, and the first-order approximation reaches zero or below only at $31$ deletions.

\subsection{Related literature}

Our approach connects to work on subset influence, sensitivity and breakdown inference, and robust statistics.
Case-deletion diagnostics ask which observations drive a fitted result \citep{cook1979Influential,chatterjee1986Influential}, while work on influential subsets examines collective leverage and the limits of single-observation heuristics \citep{koh2017Understanding,kuschnig2021Hidden,hu2024Most}, motivating search algorithms and certificates \citep{moitra2023Provably,rubinstein2024Robustness}.
The Approximate Maximum Influence Perturbation (AMIP) of \citet{giordano2026Automatic,giordano2026Automatic2} provides a first-order approximation to the largest adverse movement from deleting a subset and refitting.
The exact coefficient change under fixed adjustments shares AMIP's influence numerator but divides it by the fraction of retained identifying variation, altering the magnitude of the movement and possibly the maximizing subset.
\citet{konrad2026Finding} fix the number of deletions and maximize movement for fixed residualized inputs, while \citet{konrad2026Testing} test for excessive maximal influence among fixed-size and vanishing-share sets.
We fix the conclusion and estimate the population share at which it first fails.

Our reporting goal is shared by work on breakdown frontiers \citep{masten2020Inference}, policy conclusions under covariate shifts \citep{spini2026Simple}, and worst-case effects over covariate-defined subpopulations \citep{jeong2020Robust}.
In this paper, exclusion can depend on outcomes as well as covariates, placing the retained distributions in the contaminated-sampling neighborhood of \citet{horowitz1995Identification}.
In concurrent work, \citet{palomba2026Sensitivity} develops sensitivity bounds and breakdown inference for trimmed expectations in that neighborhood.
Applied to our population support score, the lower trimmed-expectation bound in his contamination model first reaches zero at our tipping fraction.
With a known score, the crossing has the asymptotics of \citet{mafusalov2018Estimation}.
For a regression conclusion, however, the score depends on unknown reference projections and must be estimated.
We derive the joint contribution of the two fitted projections and any proportional floor, and use it to construct a two-sided interval by testing the balance locally at the crossing.
Our focus on who is represented complements sensitivity to unobserved confounding \citep{oster2019Unobservable,cinelli2020Making}, missing-data sensitivity bounds \citep{kline2013Sensitivity,ober-reynolds2026Robustness}, and counterfactual analysis under changes in latent-variable distributions \citep{christensen2023Counterfactual}.

Our setting, with adverse exclusions of a nonvanishing population share, draws on the robust-statistics tradition of breakdown and maximum-bias curves \citep{hampel1974Influence,huber1981Robust,donoho1983Notion,berrendero2001Maximum}.
Related work studies local misspecification \citep{kitamura2013Robustness,armstrong2021Sensitivity,bonhomme2022Minimizing}, local moment sensitivity \citep{andrews2017Measuring}, or alternative robust estimators \citep{dewaskar2025Robustifying}.
We keep the standard regression specification fixed and conduct inference on the smallest nonvanishing share whose exclusion overturns a stated conclusion.

\paragraph{Roadmap}

\Cref{sec:setup} defines the reference adjustments, admissible loss, support scores, and the population target.
\Cref{sec:directional} characterizes the crossing, develops estimation and inference, connects the crossing to fixed-budget sensitivity curves, and evaluates finite-sample coverage.
\Cref{sec:empirical-illustrations} presents three applications.
\Cref{sec:discussion} discusses heterogeneity, refitting, and the scope of population inference, and gives practical guidance.
\Cref{sec:conclusion} concludes.
The Appendix gives the proofs and implementation details.
The Supplement develops additional finite-type and stratified results, inference for the sensitivity curve, and further material.

\section{Regression Conclusions and Their Support}
\label{sec:setup}

To measure support for a conclusion, we specify which coefficient to compute after an exclusion, how far it has to fall to overturn the conclusion, and which exclusions are allowed.

\subsection{Fixed reference adjustments}

Consider the coefficient on a regressor $w$ in the linear projection of an outcome $y$ on $w$ and controls $z$, under a reference population law $\Pop$ with finite second moments and nonsingular design.
We write $\Pop(\cdot)$ for probabilities under that law and $\Prob(\cdot)$ for probabilities over repeated samples.
For example, $w$ may be a treatment offer and $z$ a vector containing an intercept and baseline characteristics.

By the Frisch--Waugh--Lovell theorem, this projection coefficient equals the slope in the population added-variable plot.
The reference adjustments
\[
  \pi \coloneqq \E[zz']^{-1} \E[zw], \qquad
  \eta \coloneqq \E[zz']^{-1} \E[zy]
\]
give the residualized regressor $v \coloneqq w - z'\pi$ and residualized outcome $h \coloneqq y - z'\eta$ that form the plot's coordinates.
The coefficient $\vth = \E[vh]/L$ is the slope through the origin, where $L \coloneqq \E[v^2]$ is the identifying variation and $u \coloneqq h - \vth v$ the reference residual.
For a retention weight $R \in [0,1]$, the retained slope through the origin is
\[
  \vth(R) \coloneqq \arg\min_t \left\{
    \E\left[ R(h-tv)^2 \right]
  \right\} = \frac{\E[R\,vh]}{\E[R\,v^2]},
\]
which is defined for $\E[R\,v^2] > 0$.

Exclusion keeps the residualizing projections $(\pi,\eta)$ fixed, so every retained unit keeps its original coordinates.
At any slope $t$, the implied fitted value is $tv + z'\eta = tw + z'(\eta - t\pi)$, with control coefficients $\eta - t\pi$.
By orthogonality of $v$ to $z$, this path minimizes the mean squared change in fitted values over the reference population among coefficient vectors with the coefficient of interest fixed at $t$.
Holding $(\pi,\eta)$ fixed thus separates lost support from re-estimation of the control adjustments, while still allowing the retained sample and its identifying variation to shift.
Practically, this makes the worst-case exclusion problem exact, well-defined, and tractable --- reducing sample search to a single ranking and yielding a clean target for population inference.

\subsection{Conclusions and signed support}

We audit a \emph{conclusion} of the form $\vth > b$, with coefficient floor $b$, and orient the coefficient so that decreases are adverse.
A fixed floor is specified directly, for example as zero for a sign conclusion or as a policy threshold.
A proportional floor $b=\kappa\vth$ is calculated from the positive reference coefficient using a prespecified fraction $0\le\kappa<1$ and is held fixed across exclusions.
The margin $c \coloneqq \vth-b$ is the drop needed to overturn the conclusion, with sample counterpart $\hat c=\hat\vth-\hat b$.

Each observation contributes a \emph{signed support score}
\[
  q_b \coloneqq v(h - bv), \qquad \E[q_b] = cL.
\]
Here $vh$ is the observation's contribution to the slope numerator and $bv^2$ is the contribution required to sustain a slope of $b$ given its identifying variation $v^2$.\footnote{
  For intuition, take a balanced treatment comparison with only an intercept as control and a zero floor $b = 0$.
  Then $v = \pm 1/2$ and $q_0 = \pm(y - \E[y])/2$, so high treated outcomes and low control outcomes support a positive effect, while low treated outcomes and high control outcomes oppose it.
}
Positive scores support a slope above the floor, negative scores offset that support, and the expected score $cL$ is net support for the conclusion.
Because $\vth(R) - b = \E[Rq_b] / \E[Rv^2]$,
\[
  \vth(R) > b \quad \Longleftrightarrow \quad \E[Rq_b] > 0
\]
whenever $\E[Rv^2] > 0$.
With exclusion weight $d = 1 - R$, the conclusion fails once deleted support exhausts net support, i.e., $\E[dq_b] \ge \E[q_b]$.

\subsection{The population tipping fraction}

An \emph{admissible exclusion} of share $p$ is a measurable weight $d = d(y,w,z) \in [0,1]$ with $\E[d] = p$.
Let $\mathcal D_p$ denote the class of all such weights.
Selection may use the full observed record, including outcomes.
Fractional weights can split probability mass at a tied score, and indicator weights correspond to subsets.
If the conclusion survives every exclusion in $\mathcal D_p$, it also survives narrower rules, such as baseline-only loss or loss that is confined to one treatment arm.

\begin{definition}[Population tipping fraction]
  \label{def:tipping}
  For the conclusion $\vth > b$, define
  \[
    p^\dagger \coloneqq \inf \left\{
      p \in (0,1):\ \exists d \in \mathcal D_p,\ 
      \E[(1-d)v^2] > 0,\ 
      \vth(1 - d) \le b
    \right\},
  \]
  with $\inf\emptyset = +\infty$.
\end{definition}

The constraint $\E[(1-d)v^2] > 0$ rules out exclusions that eliminate all identifying variation and leave the retained slope undefined, while $\inf\emptyset = +\infty$ covers cases where no admissible exclusion overturns the conclusion.
This is a conclusion-specific breakdown point for selective exclusion, where the floor specifies what counts as breakdown.

In a sample of size $N$, the sample counterpart fixes the reference adjustments and evaluates the retained slope $\hat\vth_{-S}$ after deleting a subset $S \subset \{1,\dots,N\}$.
The \emph{sample tipping count} $k^\dagger$ is the smallest cardinality of $S$ that preserves positive retained variation and achieves $\hat\vth_{-S} \le \hat b$.

\subsection{From sample counts to population shares}
\label{subsec:population-target}

The count $k^\dagger$ is exact for the observed sample.
A new draw from $\Pop$ changes the fitted reference adjustments and the observations available for deletion, so $k^\dagger/N$ varies across samples even though $p^\dagger$ stays fixed.
Because $p^\dagger$ is a feature of $\Pop$, it can be compared with budgets for attrition, nonresponse, or selective reporting in that population --- motivating the estimation and inference developed in \Cref{sec:directional}.

\begin{example}[Gaussian location]
  \label{ex:gaussian-location}
  With no controls and the intercept as the target coefficient, $v=1$, and the support score is simply $y-b$.
  If $y \sim \Normal(\vth,\sigma^2)$ with $\vth > 0$ and the floor is $b = 0$, deleting the upper tail $y > \vth + t\sigma$ brings the retained mean to zero when
  \[
    \frac{\phi(t)}{\Phi(t)} = \frac{\vth}{\sigma}, \qquad 
    p^\dagger = 1 - \Phi(t),
  \]
  where $\phi$ and $\Phi$ are the standard-normal density and distribution function.
  At $\vth/\sigma = 0.1$, the tipping fraction is about $4.54\%$.
  With $N = 1{,}000$, the reference signal-to-noise ratio $\sqrt N\,\vth/\sigma$ is about $3.16$, while removing the most supportive share of about $4.54\%$ exhausts the positive mean.
\end{example}

\section{Characterization, Estimation, and Inference}
\label{sec:directional}

At a given exclusion share, the most support one can remove comes from the upper tail of the score distribution.
This observation gives a population characterization, a sample calculation, and a way to test candidate fractions.

\subsection{Tipping as exhaustion of net support}
\label{subsec:exhaustion}

For an integrable score $U$ and $s \in (0,1)$, let $\quant{U}(s) \coloneqq \inf \{t:F_U(t) \ge s\}$ be its left-continuous quantile function.
The upper-tail integral
\[
  \Tp(U) \coloneqq \int_{1-p}^1\quant{U}(s)\,ds
\]
sums the largest values occupying population share $p$.
For $0<p<1$, it is the maximum expected contribution that can be removed by excluding share $p$:
\begin{equation} \label{eq:tail-dual}
  \Tp(U)
  = \sup_{d \in \mathcal D_p}\left\{\E[dU]\right\}
  = \min_{\xi \in \R}\left\{\E[(U-\xi)_+] + p\xi\right\}.
\end{equation}
The second equality is the upper-tail allocation duality \citep{rockafellar2000Optimization}, and fractional weights split mass when needed.
The \emph{support balance}
\[
  A_b(p) \coloneqq \Tp(q_b) - \E[q_b]
\]
is the excess of maximal deleted support over the original net support.
When the balance is negative, even the worst exclusion leaves positive net support and the conclusion remains intact.
At zero, that support is exhausted.

The upper-tail integral is concave in $p$ because successive exclusions add progressively less supportive observations.
With positive net support for the conclusion and some negative scores, the support balance has a unique zero in $(0,1)$ and stays positive between that crossing and $1$.

\begin{proposition}[Tipping by support exhaustion]
  \label{prop:tipping}
  Suppose $\E[|q_b|] < \infty$, $\E[q_b] > 0$, and $\Pop(q_b < 0) > 0$.
  Then:
  \begin{enumerate}[label=\textup{(\roman*)}]
    \item The tipping fraction (\Cref{def:tipping}) is the first share at which maximal deleted support exhausts net support:
      \[
        p^\dagger = \inf\{p \in [0,1] : A_b(p) \ge 0\}.
      \]
      It satisfies $0 < p^\dagger < \Pop(q_b > 0)$;
    \item for every $p < p^\dagger$ and every $d \in \mathcal D_p$, retained variation is positive and $\vth(1 - d) > b$;
    \item for every $p \in [p^\dagger,1)$, deleting the upper $p$-tail of $q_b$ (splitting cutoff mass if necessary) leaves positive retained variation and $\vth(1 - d) \le b$, and at $p = p^\dagger$, this exclusion removes only positive support.
  \end{enumerate}
\end{proposition}
The proof is in \Cref{subsec:support-characterization}, and \Cref{cor:minimum-exclusion} gives the equivalent minimum-exclusion problem and its scalar dual.

\subsection{Sample tipping count and population fraction}
\label{subsec:sample-computation}

Estimate the reference adjustments $\hat\pi$ and $\hat\eta$ once, using full-sample ordinary least squares (OLS).
Then $\hat v_i = w_i-z_i'\hat\pi$ and $\hat h_i = y_i-z_i'\hat\eta$ give the fitted support scores
\[
  \hat q_i \coloneqq \hat v_i(\hat h_i - \hat b\hat v_i).
\]
Their sum is $\sum_i\hat q_i = N\hat c\hat L$, where $\hat c = \hat\vth - \hat b$ and $\hat L = N^{-1}\sum_i\hat v_i^2$.
Use $\hat b=b$ for a fixed floor and $\hat b=\kappa\hat\vth$ for a proportional floor.
When fitted net support is positive and at least one score is negative, a single sort per conclusion gives both the exact sample tipping count and a fractionally interpolated estimate:
\begin{enumerate}[label=\textup{Step \arabic*.},leftmargin=*]
  \item Sort $\hat q_{[1]} \ge \cdots \ge \hat q_{[N]}$, breaking ties by observation index.
  \item Find the first count exhausting net support:
    \[
      k^\dagger \coloneqq \min\Bigl\{ k:\ \sum_{j \le k}\hat q_{[j]} \ge \sum_i\hat q_i \Bigr\}.
    \]
    These $k^\dagger$ observations form a minimum-size deletion that brings the slope to at most $\hat b$.
  \item Interpolate between $k^\dagger-1$ and $k^\dagger$ deletions:
    \[
      \widehat p^\dagger = \frac{k^\dagger - 1}{N} + \frac{\sum_i\hat q_i - \sum_{j<k^\dagger}\hat q_{[j]}}{N\hat q_{[k^\dagger]}}.
    \]
\end{enumerate}

For $0<p<1$, put $k=\lfloor Np\rfloor$ and $t=Np-k$.
The sorted-sum form of the empirical support balance is
\begin{equation} \label{eq:sorted-support-balance}
  \hat A_b(p) = \frac1N \left(\sum_{j=1}^k
    \hat q_{[j]}+t\hat q_{[k+1]}-\sum_{i=1}^N\hat q_i
  \right).
\end{equation}
At a count node $p=k/N$, deleting the top $k$ scores attains maximal deleted support.
At the crossing, the negative scores remain in the sample and ensure positive identifying variation.
The interpolated share $\widehat p^\dagger$ is the unique interior zero of $\hat A_b$.
Rounding the interpolated estimate up recovers the exact count, $k^\dagger=\lceil N\widehat p^\dagger\rceil$.

Under an \emph{orientation check}, no interval is reported when $\hat c\le0$, because the reference estimate is already at or below the floor.
When all scores are nonnegative, reaching the floor requires deleting every positive score.
Such a deletion is admissible if a remaining zero-score observation has positive identifying variation.
If every remaining zero-score observation also has zero identifying variation, no admissible deletion reaches the floor. 
The regular inference below requires negative scores with positive probability in the population.

\subsection{Inference for the tipping fraction}
\label{sec:inference}

We use the sign of the support balance to locate the tipping fraction relative to a prespecified reporting range $\fP=[\underline p,\overline p]\subset(0,1)$ with $\underline p<\overline p$.
The resulting interval targets the clipped tipping fraction $p^\dagger_{\fP} \coloneqq \min\{\overline p,\max\{\underline p,p^\dagger\}\}$.

Let $\xi_*$ be the support-score cutoff separating the most supportive share $p^\dagger$ from the rest, as determined by the upper-tail problem in \eqref{eq:tail-dual}.
Write $\ell_{\xi}(q) \coloneqq (q - \xi)_+ - q$ for the score contribution at cutoff $\xi$, so that $A_b(p^\dagger) = \E[\ell_{\xi_*}(q_b)] + p^\dagger \xi_*$.
For data $O \coloneqq (y,w,z)$, let $\varphi_\eta(O)$, $\varphi_\pi(O)$, and $\varphi_b(O)$ denote the influence functions of the estimated outcome adjustment $\hat\eta$, regressor adjustment $\hat\pi$, and floor $\hat b$.
At a regular crossing $p = p^\dagger$, the influence function of $\hat A_b(p^\dagger)$ separates sampling variation at fixed scores from score changes induced by these first-stage estimates:
\begin{equation} \label{eq:support-influence-decomposition}
  \varphi_A(O) =
    \underbrace{\ell_{\xi_*}(q_b)-\E[\ell_{\xi_*}(q_b)]}_{\text{support-tail}} + 
    \underbrace{a_\eta'\varphi_\eta(O)}_{\text{outcome}} +
    \underbrace{a_\pi'\varphi_\pi(O)}_{\text{regressor}} +
    \underbrace{B_v\varphi_b(O)}_{\text{floor}}.
\end{equation}

\Cref{prop:direct-support-null} proves this expansion and variance consistency uniformly on shrinking neighborhoods of the crossing.
The first term captures sampling variation at fixed scores, and the envelope theorem applied to \eqref{eq:tail-dual} shows that estimating $\xi_*$ adds no separate first-order term.
In the Gaussian example with a fixed floor (\Cref{ex:gaussian-location}), this first term is the only one.
In an adjusted regression, the selected tail need not preserve full-population orthogonality, so the middle two terms account for fitting the adjustments.
The final term accounts for estimating the coefficient floor and vanishes for a fixed floor.
The loadings are
\[
  a_\eta = -\E[\indic{q_b>\xi_*}zv], \
  a_\pi = \E[\indic{q_b>\xi_*}z(2bv-h)], \
  B_v = \E[\indic{q_b\le\xi_*}v^2].
\]
Full-population orthogonality ($\E[zv]=\E[zh]=0$) converts each retained projection moment to the negative of its deleted counterpart, while $B_v$ is the retained identifying variation.

\paragraph{Regularity conditions}
\label{subsec:sampling}

The following conditions govern sampling, estimation of the adjustments and floor, and the support-score cutoff at the tipping fraction.

\begin{assumption}[Sampling and regularity for tipping inference]
  \label{ass:scalar-support} \leavevmode\par
  \begin{enumerate}[label=\textup{(\alph*)},ref=\textup{(\alph*)}]
    \item \label{it:scalar-moments} \textbf{Sampling and moments.}
      Observations are independent and identically distributed (i.i.d.) draws from $\Pop$ and the reference design's second-moment matrix is nonsingular.
      The moment condition $\E[(|w|+\norm z)^2(|y|+|w|+\norm z)^2] < \infty$ holds.
    \item \label{it:scalar-nuisance} \textbf{Estimated adjustments and floor.}
      $(\hat\eta,\hat\pi,\hat b)$ is asymptotically linear with centered square-integrable joint influence, and estimates of these nuisance influence functions are consistent in empirical mean square.
    \item \label{it:scalar-crossing} \textbf{Regular crossing.}
      Some observations oppose the conclusion with positive probability, $\Pop(q_b < 0) > 0$.
      At $p=p^\dagger$, the upper-tail problem in \eqref{eq:tail-dual} has a unique minimizing cutoff $\xi_*$, with $\Pop(q_b = \xi_*) = 0$, and the complete influence in \eqref{eq:support-influence-decomposition} has positive variance.
  \end{enumerate}
\end{assumption}

For least-squares adjustments with a fixed or proportional floor, \ref{it:scalar-nuisance} follows from \ref{it:scalar-moments}.
Cutoff regularity at the crossing gives a uniform expansion in shrinking neighborhoods of $p^\dagger$ without requiring a positive score density or a cutoff rate.
This lets us evaluate the balance at moving grid nodes and at the estimated crossing.
Neither a linear conditional mean nor homoskedasticity is assumed.

\begin{theorem}[Asymptotic normality of the tipping estimator]
  \label{thm:tipping-estimator}
  Suppose the reference conclusion holds, \Cref{ass:scalar-support} holds, and $p^\dagger \in (\underline p, \overline p)$.
  Then $\widehat p^\dagger$ and $k^\dagger/N$ are interior to $\fP$ with probability tending to one, and
  \begin{equation}
    \label{eq:tipping-al}
    \sqrt N(\widehat p^\dagger - p^\dagger)
    = -\frac1{\xi_*\sqrt N}\sum_{i=1}^N\varphi_A(O_i)
    + o_p(1),
  \end{equation}
  where $\varphi_A$ is the complete influence function in \eqref{eq:support-influence-decomposition}.
  Consequently,
  \[
    \sqrt N(\widehat p^\dagger - p^\dagger)\ \dlim\ 
      \Normal\!\left(0,\Var(\varphi_A)/\xi_*^2\right).
  \]
  The integer share satisfies $0 \le k^\dagger/N - \widehat p^\dagger < 1/N$ and has the same limit.
\end{theorem}

The proof is given in \Cref{subsec:tipping-estimator-proof}.

In the intercept-only, fixed-floor case, the moment requirement reduces to $\E[y^2]<\infty$ and the adjustment and floor corrections drop out.
This is the known-score case of \citet{mafusalov2018Estimation}. 
Its variance, $\Var(\min\{q_b,\xi_*\})/\xi_*^2$, is positive because the score has mass on both sides of zero and $\xi_*>0$.
When the adjustments or floor are estimated, covariances across the four components of $\varphi_A$ can increase or decrease $\Var(\varphi_A)$ relative to treating fitted scores as known.
In \Cref{ex:gaussian-location}, for instance, with $\vth=0.2\sigma$ and proportional floor $b=\vth/2$, a larger sample mean raises the fitted floor.
Accounting for this covariance cuts the first-order standard error for $\widehat p^\dagger$ roughly in half relative to treating the floor as fixed.

At a regular crossing, the derivative $A_b'(p^\dagger)$ equals the support-score cutoff $\xi_*>0$.
When the cutoff is close to zero, a small increase in the excluded share changes the balance only slightly, so a given error in the estimated balance translates into a larger error in the tipping fraction.

\subsection{Confidence intervals by support-test inversion}
\label{subsec:tipping-intervals}

A candidate share below the crossing has negative support balance, and a share above it has positive balance.
We test the sign of that balance across a deterministic grid $p_{0,N} < \cdots < p_{J_N,N}$ covering $\fP$, where $\underline p > 0$ excludes vanishing shares from fixed-share asymptotics and $\overline p < 1$ reflects the largest substantively plausible loss budget.
We clip the reported estimates $\widehat p^\dagger$ and $k^\dagger/N$ to $\fP$.

At each grid node $p$, we sum the four fitted influence components in \eqref{eq:support-influence-decomposition} and use the empirical standard deviation of that sum, $\hat\sigma_A(p)$, as the plug-in scale for the endpoint tests (\Cref{app:grid-implementation}).
We then form the two-sided test bounds
\begin{align*}
  L_A(p) & = \hat A_b(p) - z_{1-\alpha/2}\hat\sigma_A(p)/\sqrt N, \\
  U_A(p) & = \hat A_b(p) + z_{1-\alpha/2}\hat\sigma_A(p)/\sqrt N.
\end{align*}
A grid cell $[p_{j,N}, p_{j+1,N}]$ is ruled out if $L_A(p_{j,N}) > 0$ (the crossing lies earlier) or $U_A(p_{j+1,N}) < 0$ (the crossing lies later).
The endpoint signs suffice for each cell test because a crossing anywhere in the cell implies a nonpositive balance at the left endpoint and a nonnegative balance at the right.
We omit the left test on the first cell and the right test on the last cell, so that the end cells can represent crossings beyond the grid.
The reported confidence interval $[\hat p_L,\hat p_U]$ is the hull of all surviving cells clipped to $\fP$, defaulting defensively to $\fP$ if none survive (\Cref{app:grid-implementation,app:scalar-validation} give the boundary tests and padded count grid).
For coverage it suffices to retain the cell containing $p^\dagger$, using the nearest end cell for a crossing beyond the grid.
At an interior crossing, the two endpoints of that cell approach $p^\dagger$, where each one-sided error has asymptotic probability at most $\alpha/2$.

\begin{theorem}[Tipping interval and ranges]
  \label{thm:breakdown-interval}
  Suppose the reference conclusion holds, $\Pop(q_b<0)>0$, and \Cref{ass:scalar-support}\ref{it:scalar-moments}--\ref{it:scalar-nuisance} hold.
  If $p^\dagger \in \fP$, impose the cutoff and variance conditions in \ref{it:scalar-crossing}.
  Suppose the grid satisfies $p_{0,N}\le\underline p<\overline p\le p_{J_N,N}$.
  As its mesh tends to zero and its outer nodes converge to the boundaries of $\fP$,
  \[
    \liminf_{N \to \infty}\Prob\left(\hat p_L \le p^\dagger_{\fP} \le \hat p_U\right)
    \ge 1 - \alpha,
  \]
  for the interval before diagnostic checks that suppress reporting.
  On this coverage event:
  \begin{enumerate}[label=\textup{(\roman*)}]
    \item \emph{Preservation range.}
      At every share $p \in (\underline p,\hat p_L)$, every fractional exclusion preserves the conclusion;
    \item \emph{Overturning range.}
      At every share $p \in (\hat p_U,\overline p)$, some fractional exclusion leaves the coefficient at or below the floor.
  \end{enumerate}
\end{theorem}

The proof is given in \Cref{app:grid-implementation}.
For shares strictly between $\hat p_L$ and $\hat p_U$, the interval alone leaves both preservation and overturning open.
Whenever an endpoint touches a boundary of $\fP$, the data do not rule out a crossing beyond that boundary.

This coverage guarantee holds pointwise for a fixed population (\Cref{subsec:inferential-scope}).
When $p^\dagger$ lies strictly outside $\fP$, consistency of the boundary balance estimate and vanishing test half-widths suffice for coverage of the corresponding reporting boundary.
Counting cases where no interval is reported as noncoverage preserves the asymptotic guarantee whenever the orientation, model-fit, standard-error, and retained-variation checks pass with probability tending to one.

\begin{remark}[Inversion or Wald] \label{rem:wald}
  For an interior crossing, \Cref{thm:tipping-estimator} justifies the Wald interval $\widehat p^\dagger \pm z_{1-\alpha/2} \hat\sigma_A(\widehat p^\dagger) / (\hat\xi\sqrt N)$, where $\hat\xi$ is the fitted support-score cutoff at $\widehat p^\dagger$.
  We prefer test inversion because it handles crossings near or outside $\fP$ and avoids dividing by a potentially small $\hat\xi$.
\end{remark}

\begin{corollary}[Atomless and finite-type inference] \label{cor:crossing-models}
  Suppose $c>0$ and $\Pop(q_b<0)>0$, with OLS adjustments and either a fixed floor or a proportional floor $b=\kappa\vth$ for a prespecified $0\le\kappa<1$.
  Assume one of the following.
  \begin{enumerate}[label=\textup{(\roman*)}]
    \item \Cref{ass:scalar-support} holds.
    \item The reference law has finitely many record types and a nonsingular design.
      At tipping, the optimal deletion takes a fraction in $(0,1)$ of a single cutoff type with a distinct positive score.
      The complete influence using that split weight in its loadings has positive variance.
      Sampling is i.i.d.\ or follows the fixed-count design of \Cref{cor:finite-type-strata}, using the design-weighted observed-case mixture as the reference law in the fixed-count case.
  \end{enumerate}
  The same fractional estimator applies in both cases.
  At the crossing, the i.i.d.\ variance estimator is consistent under i.i.d.\ sampling and asymptotically conservative under fixed-count stratification.
  Under the grid conditions and boundary conventions of \Cref{thm:breakdown-interval}, the grid-cell interval before diagnostic checks has asymptotic coverage at least $1-\alpha$ for $p^\dagger_{\fP}$.
\end{corollary}

The proof combines \Cref{thm:breakdown-interval} with the finite-type results in the Supplement (\Cref{prop:finite-type-support,cor:finite-type-strata}).

\subsection{Fixed-budget sensitivity curves and AMIP}
\label{subsec:functional}

The tipping fraction fixes a conclusion and finds the smallest overturning loss share; a complementary \emph{sensitivity curve} fixes a loss share $p$ and asks how far the coefficient can fall.
Using the reference residual $u$ and identifying variation $L$, define the normalized influence and leverage variables
\begin{equation} \label{eq:dir-pair}
  Y \coloneqq \frac{vu}{L}, \qquad Z \coloneqq \frac{v^2}{L},
\end{equation}
so that any exclusion $d$ retaining positive identifying variation produces the exact coefficient drop
\[
  \vth - \vth(1-d) = \frac{\E[Yd]}{\E[Z(1-d)]}.
\]
On the domain where every share-$p$ exclusion preserves positive identifying variation ($\Tp(Z)<1$), the fixed-adjustment sensitivity curve $\ddir(p)$ is the supremum of this drop over $d\in\mathcal D_p$.
Since $q_b=L(Y+cZ)$, $\ddir(p)\ge c$ exactly when $A_b(p)\ge0$ by \Cref{prop:criterion}.
Under \Cref{prop:tipping}, this domain contains $p^\dagger$.

By contrast, the first-order AMIP approximation ranks observations by $Y$ alone and holds the retained fraction of identifying variation $\E[Z(1-d)]$ fixed at unity.
AMIP therefore lower-bounds $\ddir(p)$ (\Cref{prop:amip}), and the gap between the two can reflect both denominator shrinkage and reranking when high-leverage observations carry substantial identifying variation.
Neither curve is uniformly ordered relative to unrestricted refitting.
For a fixed linear contrast $a'\beta$, where $\beta$ is the reference coefficient vector, the fixed-budget construction uses the constrained least-squares profile in \Cref{prop:contrast-profile}.
The fitted curve is nondecreasing over counts for which every eligible set retains positive identifying variation (\Cref{lem:emp-curve}).
The Supplement (\Cref{app:curve-inference}) develops pointwise intervals and simultaneous bands for $\ddir(p)$ under stronger regularity conditions than those needed for local crossing inference.

\subsection{Finite-sample performance}
\label{sec:monte-carlo}

We evaluate the finite-sample coverage and width of our nominal $95\%$ tipping intervals via Monte Carlo simulation across $38$ combinations of data-generating process, sample size, and conclusion (\Cref{tab:scalar-calibration}; see \Cref{app:scalar-validation} for details).
Two design families resample covariates and treatment assignments from Mindspark and STAR while varying the conditional outcome distribution.
Synthetic four-cell designs compare Gaussian and heavy-tailed Student-$t_3$ errors across sample sizes, and rounded and discrete-residual designs serve as stress tests outside the atomless-crossing assumptions.

\begin{table}[htbp]
  \centering
  \small
  \caption{Coverage and width of nominal 95\% tipping intervals in simulations} \label{tab:scalar-calibration}
  \begin{tabular*}{0.95\linewidth}{@{\extracolsep{\fill}}lrrrr@{}}
    \toprule
    Population & $N$ &
      \shortstack{Coverage\\(\%)} &
      \shortstack{Mean width\\(pp)} &
      \shortstack{Lower bound\\(\%)} \\
    \midrule
    \multicolumn{5}{@{}l}{\emph{Calibrated designs}} \\
    \quad Mindspark math (5) & 535 & 95.16--95.93 & 5.09--10.55 & 94.50 \\
    \quad Mindspark Hindi (5) & 537 & 95.11--96.34 & 4.04--10.86 & 94.44 \\
    \quad STAR (6) & 729 & 95.83--97.25 & 1.30--4.65 & 95.22 \\
    \addlinespace
    \multicolumn{5}{@{}l}{\emph{Stylized four-cell designs}} \\
    \quad Normal & 200 & 95.59 & 13.82 & 94.96 \\
     & 800 & 95.38 & 8.36 & 94.73 \\
     & 3,200 & 95.13 & 4.20 & 94.47 \\
    \addlinespace
    \quad Student-$t_3$ & 200 & 94.34 & 13.65 & 93.63 \\
     & 800 & 95.39 & 8.03 & 94.74 \\
     & 3,200 & 95.01 & 4.17 & 94.34 \\
    \bottomrule
  \end{tabular*}
  \par\smallskip
  \begin{minipage}{0.95\linewidth} \footnotesize
    \emph{Notes.} Each law and sample size uses $12{,}000$ Monte Carlo replications.
    Parentheses indicate law counts, and ranges span laws and conclusions.
    Coverage targets clipped crossings and counts draws without an interval as misses.
    Lower bounds are row minima of simultaneous 95\% confidence bounds across all 38 coverage rates.
    See \Cref{app:calibration-methods} for methods and \Cref{app:calibration-designs} for specifications.
  \end{minipage}
\end{table}

Across all $38$ combinations, empirical coverage ranges from $94.34\%$ to $97.25\%$, reaching its lowest value under Student-$t_3$ errors at $N=200$.
The last column of \Cref{tab:scalar-calibration} reports, for each row, the smallest Monte Carlo lower confidence limit, with simultaneous adjustment across all designs.
Replications without a reported interval count as noncoverage.
In three stress tests with small positive margins and proportional floors, no interval is reported in $17.45$--$26.12\%$ of draws because the estimated coefficient is nonpositive (\Cref{app:scalar-additional}).
For Mindspark math, mean interval widths are $5.09$--$5.42$ percentage points (pp) for halving the gain and $10.28$--$10.55$ pp for erasing it.
STAR half-effect intervals average $1.30$--$1.83$ pp and touch the lower reporting boundary in $78.18$--$93.83\%$ of attempts.

\section{Applications}
\label{sec:empirical-illustrations}

Mindspark illustrates population inference for a tipping fraction.
Two sample audits --- the STAR experiment and the differential effects of Ruggedness on income --- demonstrate how to interpret the composition of a tipping set and the identifying variation it removes.\footnote{
  We report sample audits rather than population intervals for STAR, where the small tipping count, coarsened grades, and single-cohort design leave the cutoff-stability and sampling conditions of \Cref{cor:crossing-models} unverified, and for Ruggedness, where we do not impose an i.i.d.\ superpopulation model on the $170$-country frame.
}

\subsection{Mindspark and uncertainty about the tipping fraction}
\label{sec:mindspark-illustration}

The Mindspark experiment evaluated an after-school program combining personalized software with instructor support \citep{muralidharan2019Disrupting}.
Regressing endline math achievement on the lottery offer indicator, baseline math achievement, and an intercept yields an estimated math gain of $\MSMathThetaDisplay$ baseline standard deviations among $\MSMathN$ students with usable scores.
Of the $619$ students assigned by lottery, $84$ ($13.6\%$) lack the scores needed for this regression.
Under response monotonicity, the authors use Lee bounds for the effect of the offer among always-observed students.
The lower endpoint of the reported $95\%$ confidence interval is $0.157$ baseline standard deviations (their Table~A.8).
Our reference population is the design-weighted mixture of students with usable scores under their assigned offer status.
We audit the observed-case regression gain using $13.6\%$ as a benchmark for \emph{further} selective exclusion from that population.

\Cref{fig:tipping-illustration} illustrates that, in the sample, cutting the math gain to at most half its original value (a floor of $\MSMathHalfThreshold$) takes $\MSMathHalfK$ students ($\MSMathHalfShare\%$), and erasing it takes $\MSMathSignK$ students ($\MSMathSignShare\%$, interpolated estimate $14.35\%$).
On our reporting range $p \in [0.005, 0.20]$, the nominal $95\%$ interval for the halving share, $\MSMathHalfInterval\%$, lies entirely below $13.6\%$. 
The benchmark therefore falls in the overturning range for the half-effect conclusion.
The $95\%$ sign interval begins at $\MSMathSignLower\%$ and reaches the $20\%$ upper boundary.\footnote{
  Extending the upper boundary to $40\%$ yields a nominal $95\%$ interval of $[\MSMathSignLower,20.93]\%$.
}
A $13.6\%$ loss falls short of erasing the sample gain, but the sign interval includes $13.6\%$ --- leaving open whether a worst-case loss of that size could erase the population gain.

Because the released test scores take finitely many values under the study's scoring map, both intervals rely on the finite-type regime of \Cref{cor:crossing-models}.
Holding that scoring map fixed, we assume that the population crossing splits a single cutoff type with a distinct score (\Cref{app:mindspark-details}).
We further assume independent student records under fixed within-stratum lottery counts, under which the i.i.d.\ variance estimator is asymptotically conservative (Supplement, \Cref{cor:finite-type-strata}).
Refitting the full regression after each exclusion confirms both sample crossings. 
The retained math slopes are $\MSMathHalfRefit$ for the half-effect set and $-0.00198$ for the sign set.

\begin{table}[htbp]
  \centering
  \small
  \caption{Mindspark sample audits and population tipping intervals} \label{tab:mindspark-primary}
  \begin{tabular*}{0.95\linewidth}{@{\extracolsep{\fill}}lrrrrrr@{}}
    \toprule
        & & & &
    \multicolumn{2}{c}{Sample deletions} &
    \multicolumn{1}{c}{Population} \\
    \cmidrule(lr){5-6}
    \cmidrule(l){7-7}
    Outcome & $N$ & $\hat\vartheta$ & SE
    & \multicolumn{1}{c}{Exact}
    & \multicolumn{1}{c}{Interpolated}
    & \multicolumn{1}{c}{95\% interval} \\
    \midrule
    Math & 535 & 0.3693 & 0.0637
      & 31 (5.79) & 30.96 (5.79) & $[3.36,8.60]$ \\
    Hindi & 537 & 0.2274 & 0.0622
      & 17 (3.17) & 16.55 (3.08) & $[1.12,5.40]$ \\
    \bottomrule
  \end{tabular*}
  \par\smallskip
  \begin{minipage}{0.95\linewidth}\footnotesize
    \emph{Notes.}
    Sample deletions are reported as counts with percentage shares in parentheses, relative to students with usable baseline and endline scores in each subject.
    The exact count is the minimum number of deletions needed to halve the adjusted gain under fixed reference adjustments.
    Population intervals target the clipped tipping fractions, expressed as percentages of the observed-case target population.
    SE denotes the heteroskedasticity-robust standard error of the reference coefficient, with the HC1 degrees-of-freedom adjustment.
    Nominal 95\% intervals invert support-balance tests at adjacent points on a grid covering the $[0.5,20]\%$ reporting range (\Cref{subsec:tipping-intervals}).
    Coverage is asymptotic for each outcome under the maintained model (\Cref{app:finite-type}).
  \end{minipage}
\end{table}

\Cref{tab:mindspark-primary} summarizes the half-effect results for math and Hindi.
Holding the fitted scores, selected students, and count grid fixed, accounting for uncertainty in the proportional floor for math narrows the interval here from $[1.31,11.40]\%$ to $[\MSMathHalfIntervalLower,\MSMathHalfIntervalUpper]\%$, because the sampling errors partly offset in the support balance.
Omitting the two projection corrections leaves the reported endpoints unchanged at this grid resolution.

The comparison with the loss benchmark depends on who is at risk of exclusion.
The unrestricted half-effect set comprises $\MSMathHalfOffered$ offered students and $\MSMathHalfControls$ controls spanning all four baseline-achievement quartiles, with mean outcome residuals of $+1.360$ among offered students and $-1.647$ among controls (Supplement, \Cref{app:additional-empirical-analyses}).
Restricting loss to a single arm raises the minimum count to $46$ offered students or $41$ controls.
Expressed as a share of the full sample ($8.60\%$ and $7.66\%$), both counts remain well below $13.6\%$.
Both counts exceed $13.6\%$ of the eligible arm (the within-arm shares are $17.42\%$ and $15.13\%$).

\subsection{STAR and concentration of support}
\label{sec:star-illustration}

The college STAR experiment offered academic support, financial incentives, both, or neither to incoming students at a Canadian university campus \citep{angrist2009Incentives}.
We reproduce the women's fall-grade regression in Panel~A of Table~5 using all three offer indicators and the original categorical controls (\Cref{app:star-details}).
Among the $729$ women in the regression, only $\STARFocalN$ received the combined offer, yielding an estimated combined-offer effect of $\STARTheta$ grade points (standard error $1.325$).

Under fixed reference adjustments, halving this coefficient requires deleting only eight women --- $1.10\%$ of the full regression sample, but $\STARHalfArmShare\%$ of the combined-offer arm.
The pooled share masks how much of the combined-offer arm the selected exclusion removes.
The eight women with the largest support scores all received the combined offer, and every minimum-size overturning set includes at least six women from that arm.
At least one overturning set of size eight exists for each count of six, seven, or eight women from that arm.
Confining exclusions to the remaining arms raises the minimum deletion count to $31$ of $667$ women (Supplement, \Cref{app:additional-empirical-analyses}).

Inspecting the eight highest-scoring women shows that their mean fall grade is $81.13$ compared with $64.01$ overall, their mean regression residual is $+\STARHalfResidual$, and their mean high-school grade point average is $\STARHalfBaseline$ compared with $79.12$ overall.
Refitting the full regression after removing these eight women yields a combined-offer coefficient of $\STARHalfRefit$ grade points, also below the original proportional floor.

\subsection{Ruggedness and the role of identifying variation}
\label{subsec:ruggedness-illustration}

Using the specification of \citet{nunn2012Ruggedness}, we audit the positive Africa differential in the ruggedness--income relationship, conditional on the controls detailed in \Cref{app:ruggedness-specification}.
This revisits the setting where \citet{kuschnig2021Hidden} identified influential subsets of small countries (in land area and population), and \citet{konrad2026Testing} found excessive influence in an extreme-value test for influential sets.\footnote{
  They examine the Seychelles, Lesotho, Rwanda, Eswatini, and the Comoros.
}

Under fixed reference adjustments, reversing the sign of the $+0.3205$ interaction coefficient requires excluding only ten of the $170$ countries.
At this ten-country budget, the worst-case fixed-adjustment set has an influence numerator of only $0.1523$, but those ten countries carry $53.4\%$ of the identifying variation --- more than doubling the drop.
By contrast, the first-order AMIP approximation ranks countries by the influence numerator alone, ignoring lost identifying variation (\Cref{subsec:functional,prop:amip}).
Even though AMIP's ten-country set removes more raw influence, ignoring denominator shrinkage leaves the coefficient well above zero and requires $31$ deletions to reverse the sign.
Refitting the full regression after deleting the ten countries selected by the sign audit gives an interaction coefficient of $-0.0684$.

\section{Discussion}
\label{sec:discussion}

The tipping fraction captures a dimension of fragility that standard errors cannot summarize.
Standard errors generally shrink at rate $1/\sqrt{N}$ as the sample grows, while the estimated tipping fraction converges to a population share.
Two studies can share the same coefficient and standard error, yet require very different shares of selective loss to overturn the conclusion.
Compare, for instance, two models with the same conditional means and variances, one with Gaussian errors and one with scaled logistic errors, matching both $\vth$ and the asymptotic variance.
In this example, the sign tips earlier under logistic errors because the most supportive observations carry more weight in the upper tail of signed support (see \Cref{app:matched-t-population} in the Supplement).

\subsection{Heterogeneity and selective loss}

A small tipping fraction does not imply that a treatment effect is driven by a handful of high-response outliers.
In the randomized comparison below, exclusion based on baseline covariates $X$ operates through treatment-effect heterogeneity in $\tau(X)$. 
Outcome-dependent exclusion can erase the observed comparison even when the treatment effect is homogeneous.

To see the distinction, consider a randomized offer $w$ with common assignment probability $e\in(0,1)$, independent of baseline characteristics $X$ and potential outcomes $y(0),y(1)$, and let the controls consist of an intercept and functions of $X$.
Among fractional exclusions based only on $X$, the most support that can be removed at share $p$ is $\Tp(\E[q_b | X])$ (see \eqref{eq:information-support}).
Since $v=w-e$,
\[
  \E[q_b\mid X] = e(1-e)\{\tau(X)-b\}, \qquad
  \tau(X) = \E[y(1)-y(0)\mid X].
\]
The most adverse baseline-only rule removes units with the largest conditional treatment effects, and the retained slope equals the average treatment effect among those who remain (see \Cref{rem:rct-equivalence}), connecting directly to worst-case effects over covariate-defined subpopulations \citep{jeong2020Robust}.

Now suppose instead that assignment is balanced ($e=1/2$) and the effect is completely homogeneous: $y(0)=\varepsilon$ and $y(1)=\tau+\varepsilon$, with $\varepsilon\sim\Normal(0,\sigma^2)$ independent of $X$ and $w$.
Every baseline-defined subgroup has the same population effect $\tau$, so no covariate-based exclusion can move the slope.
Yet outcome-dependent exclusion can erase the comparison without even disturbing treatment--control balance.
With an intercept as the only control and $b=0$, symmetry of $\varepsilon$ implies that the optimal exclusion (\Cref{ex:gaussian-location}) removes the highest-outcome $p$ share of treated units and the lowest-outcome $p$ share of controls, for a total excluded share of $p$.
At $\tau=0.2\sigma$, deleting the top $4.54\%$ of treated outcomes lowers the treated mean by $0.1\sigma$, and deleting the bottom $4.54\%$ of control outcomes raises the control mean by $0.1\sigma$ --- the two retained means meet at $0.1\sigma$.
Only $4.54\%$ of the population is lost, yet the comparison vanishes even though every unit benefits equally and the retained treatment share remains one half.

\subsection{Checking the selected set by refitting}
\label{sec:bridge}

With fixed reference adjustments, we evaluate changes in representation using the original residualized coordinates.
This keeps the retained slope well-defined whenever positive identifying variation remains ($\E[R\,v^2] > 0$), even if an exclusion empties sparse control strata or induces collinearity among the retained regressors.
An unrestricted refit re-estimates the control adjustments on the retained sample, and requires the retained design to remain nonsingular.
When that condition holds, two practical facts govern how the two procedures relate.

First, fixed adjustment and unrestricted refitting agree exactly whenever exclusion preserves orthogonality between the adjusted regressor and the controls ($\E[R\,zv]=0$).
This occurs, for example, under covariate-based loss in a randomized experiment with constant assignment probability.
More generally, the gap between the two slopes depends on the retained cross-moments of the controls with both the adjusted regressor and the residual around the fixed-adjustment slope.
The gap can take either sign (\Cref{prop:refit-balance-gap}).

Second, refitting on the complement of the $k^\dagger$ selected observations provides a direct certification check.
If the refitted slope also falls at or below the floor (as in the Ruggedness application, where deleting the ten selected countries moves the unrestricted refit from $+0.3205$ to $-0.0684$), then $k^\dagger$ is a rigorous upper bound on the minimum deletion count under unrestricted refitting, although a smaller set could still suffice.

\subsection{Scope of population inference}
\label{subsec:inferential-scope}

As noted in \Cref{subsec:tipping-intervals,sec:monte-carlo}, our coverage guarantee is pointwise rather than uniform over an unrestricted finite-variance class (see \Cref{app:finite-sample-limits}).
This reflects the Bahadur--Savage boundary: without an a priori support or tail bound, an arbitrarily rare but extreme opposing point mass can erode net support and pull the population tipping fraction downward without noticeably altering a finite sample.
The Supplement (\Cref{prop:uniform-tipping}) gives a regular-class uniform extension allowing crossings to approach or pass either reporting boundary, but excluding weak orientation.
Within a fixed population, finite-sample coverage can also deteriorate when the reference margin is small relative to sampling noise (\Cref{app:scalar-additional}).

Three further extensions are natural for empirical work.
First, with discrete or coarsened data, our finite-type results handle repeated copies of a single record type split at the cutoff.
Distinct types tied at the cutoff can switch rank when the adjustments are fitted.
When tied types have different nuisance-score derivatives, rank-switching can make the first-order limit nonlinear, invalidating standard Gaussian approximations and motivating directional inference methods.
Second, clustered sampling requires a separate inference argument --- even when exclusions remain at the individual level.
The fixed-count stratified result used for Mindspark establishes asymptotic conservativeness of the i.i.d.\ variance estimator under independent student records, but does not cover shared classroom shocks.
Extending inference to independent clusters (by summing observation-level influence terms within clusters under many-cluster regularity conditions) or to whole-cluster exclusions with unequal cluster sizes is left for future work.
Third, developing population intervals under structured exclusion rules --- such as loss confined to a single treatment arm --- remains an open question suggested by our sample audits.

\subsection{Practical guidance}
\label{subsec:applied-guidance}

The tipping fraction is the natural target when a specific conclusion is of interest and the goal is to determine how much selective loss could overturn it.
When the starting point is a fixed loss budget and the goal is to bound how far the coefficient can move, the sensitivity curve (\Cref{subsec:functional}) is the appropriate object.
In empirical work, we recommend a four-step reporting workflow:
\begin{enumerate}[label=\textup{Step \arabic*.},leftmargin=*]
  \item \emph{Define the conclusion, loss benchmark, and reporting range.}
    Specify the coefficient floor (zero, a fixed threshold, or a prespecified fraction of the reference coefficient), state who is at risk of loss, choose a loss benchmark (such as an observed attrition or contamination rate), and fix a reporting range.
  \item \emph{Report the tipping summary.}
    Alongside the coefficient $\hat\vth$ and its standard error, report the exact sample deletion count $k^\dagger$ out of $N$, the interpolated share $\widehat p^\dagger$, and --- where the sampling design supports population inference --- the $95\%$ interval $[\hat p_L, \hat p_U]$.
  \item \emph{Describe the selected deletion set.}
    Inspect which observations form an attaining set --- checking treatment-arm concentration, baseline covariates, and whether the required loss pattern is substantively plausible.
  \item \emph{Cross-check via refitting.}
    Refit the full regression specification on the complement of the $k^\dagger$ selected observations to verify whether the selected set also overturns the conclusion under unrestricted refitting.
\end{enumerate}

\section{Conclusion}
\label{sec:conclusion}

Sampling precision and robustness to selective loss answer different questions.
The population tipping fraction complements the regression estimate and standard error with a directly interpretable loss budget for a stated conclusion, holding reference control adjustments fixed so that every exclusion evaluates support for the same comparison.
Our applications show why inference and inspection matter --- confidence intervals separate sample from population vulnerability, attaining-set audits reveal whether fragility concentrates in a single arm, and the support-balance formulation tracks lost identifying variation alongside outcome residuals.
Reported next to the main estimate, the tipping interval and attaining-set audit give a direct measure of how broadly a regression conclusion is supported.

\printbibliography{}

@article{kitamura2013Robustness,
  title = {Robustness, {{Infinitesimal Neighborhoods}}, and {{Moment Restrictions}}},
  author = {Kitamura, Yuichi and Otsu, Taisuke and Evdokimov, Kirill},
  date = {2013},
  journaltitle = {Econometrica},
  volume = {81},
  number = {3},
  pages = {1185--1201},
  issn = {1468-0262},
  doi = {10.3982/ecta8617},
  url = {https://onlinelibrary.wiley.com/doi/abs/10.3982/ECTA8617},
  urldate = {2026-09-28},
  langid = {english}
}

@article{giordano2026Automatic2,
  title = {An Automatic Finite-Sample Robustness Metric: When Can Dropping a Little Data Change Conclusions? {{Part II}}: Theory and Intuition},
  shorttitle = {An Automatic Finite-Sample Robustness Metric},
  author = {Giordano, Ryan and Meager, Rachael and Broderick, Tamara},
  date = {2026-05-27},
  journaltitle = {Philosophical Transactions of the Royal Society A: Mathematical, Physical and Engineering Sciences},
  shortjournal = {Philos. Trans. R. Soc. Math. Phys. Eng. Sci.},
  volume = {384},
  number = {2321},
  pages = {20240614},
  issn = {1364-503X},
  doi = {10.1098/rsta.2024.0614},
  langid = {english}
}

@article{masten2020Inference,
  title = {Inference on Breakdown Frontiers},
  author = {Masten, Matthew A. and Poirier, Alexandre},
  date = {2020},
  journaltitle = {Quantitative Economics},
  shortjournal = {Quant. Econ.},
  volume = {11},
  number = {1},
  pages = {41--111},
  issn = {1759-7331},
  doi = {10.3982/qe1288},
  url = {https://onlinelibrary.wiley.com/doi/abs/10.3982/QE1288},
  urldate = {2026-09-09},
  langid = {english}
}

@article{kline2013Sensitivity,
  title = {Sensitivity to Missing Data Assumptions: {{Theory}} and an Evaluation of the {{U}}.{{S}}. Wage Structure},
  shorttitle = {Sensitivity to Missing Data Assumptions},
  author = {Kline, Patrick and Santos, Andres},
  date = {2013-07},
  journaltitle = {Quantitative Economics},
  shortjournal = {Quant. Econ.},
  volume = {4},
  number = {2},
  pages = {231--267},
  issn = {17597323},
  doi = {10.3982/qe176},
  url = {http://doi.wiley.com/10.3982/QE176},
  urldate = {2026-09-28},
  langid = {english}
}

@article{andrews2017Measuring,
  title = {Measuring the {{Sensitivity}} of {{Parameter Estimates}} to {{Estimation Moments}}},
  author = {Andrews, Isaiah and Gentzkow, Matthew and Shapiro, Jesse M.},
  date = {2017-11-01},
  journaltitle = {The Quarterly Journal of Economics},
  shortjournal = {Q. J. Econ.},
  volume = {132},
  number = {4},
  pages = {1553--1592},
  issn = {0033-5533},
  doi = {10.1093/qje/qjx023},
  langid = {english}
}

@inproceedings{hu2024Most,
  title = {Most Influential Subset Selection: Challenges, Promises, and Beyond},
  booktitle = {Conference on {{Neural Information Processing Systems}} ({{NeurIPS}} 2024)},
  author = {Hu, Y. and Hu, P. and Zhao, H. and Ma, J. W.},
  date = {2024},
  volume = {38},
  doi = {10.48550/arxiv.2409.18153},
  langid = {english}
}

@article{bonhomme2022Minimizing,
  title = {Minimizing Sensitivity to Model Misspecification},
  author = {Bonhomme, Stéphane and Weidner, Martin},
  date = {2022},
  journaltitle = {Quantitative Economics},
  shortjournal = {Quant. Econ.},
  volume = {13},
  number = {3},
  pages = {907--954},
  publisher = {John Wiley \& Sons, Ltd},
  issn = {1759-7323},
  doi = {10.3982/qe1930},
  langid = {english}
}

@article{chatterjee1986Influential,
  title = {Influential Observations, High Leverage Points, and Outliers in Linear Regression},
  author = {Chatterjee, Samprit and Hadi, Ali S.},
  date = {1986},
  journaltitle = {Statistical Science},
  shortjournal = {Stat. Sci.},
  volume = {1},
  number = {3},
  pages = {379--393},
  publisher = {Institute of Mathematical Statistics},
  doi = {10.1214/ss/1177013622},
  langid = {english}
}

@article{christensen2023Counterfactual,
  title = {Counterfactual {{Sensitivity}} and {{Robustness}}},
  author = {Christensen, Timothy and Connault, Benjamin},
  date = {2023},
  journaltitle = {Econometrica},
  volume = {91},
  number = {1},
  pages = {263--298},
  issn = {1468-0262},
  doi = {10.3982/ecta17232},
  url = {https://onlinelibrary.wiley.com/doi/abs/10.3982/ECTA17232},
  urldate = {2026-08-11},
  langid = {english}
}

@article{cook1979Influential,
  title = {Influential Observations in Linear Regression},
  author = {Cook, Ralph Dennis},
  date = {1979},
  journaltitle = {Journal of the American Statistical Association},
  shortjournal = {J. Am. Stat. Assoc.},
  volume = {74},
  number = {365},
  pages = {169--174},
  publisher = {Taylor \& Francis},
  doi = {10.2307/2286747},
  langid = {english}
}

@article{dewaskar2025Robustifying,
  title = {Robustifying {{Likelihoods}} by {{Optimistically Re-weighting Data}}},
  author = {Dewaskar, Miheer and Tosh, Christopher and Knoblauch, Jeremias and Dunson, David B.},
  date = {2025-07-03},
  journaltitle = {Journal of the American Statistical Association},
  shortjournal = {J. Am. Stat. Assoc.},
  volume = {120},
  number = {551},
  pages = {1787--1798},
  issn = {0162-1459, 1537-274X},
  doi = {10.1080/01621459.2025.2468012},
  url = {https://www.tandfonline.com/doi/full/10.1080/01621459.2025.2468012},
  urldate = {2026-09-22},
  langid = {english}
}

@article{dinkelbach1967Nonlinear,
  title = {On {{Nonlinear Fractional Programming}}},
  author = {Dinkelbach, Werner},
  date = {1967-03},
  journaltitle = {Management Science},
  shortjournal = {Manag. Sci.},
  volume = {13},
  number = {7},
  pages = {492--498},
  issn = {0025-1909, 1526-5501},
  doi = {10.1287/mnsc.13.7.492},
  url = {https://pubsonline.informs.org/doi/10.1287/mnsc.13.7.492},
  urldate = {2026-08-09},
  langid = {english}
}

@incollection{donoho1983Notion,
  title = {The Notion of Breakdown Point},
  booktitle = {A {{Festschrift}} for {{Erich L}}. {{Lehmann}}},
  author = {Donoho, David L. and Huber, Peter J.},
  editor = {Bickel, Peter J. and Doksum, Kjell A. and Hodges, Jr., Joseph L.},
  date = {1983},
  pages = {157--184},
  publisher = {Wadsworth},
  location = {Belmont, CA},
  langid = {english}
}

@inproceedings{koh2017Understanding,
  title = {Understanding Black-box Predictions via Influence Functions},
  booktitle = {Proceedings of the 34th {{International Conference}} on {{Machine Learning}}},
  author = {Koh, Pang Wei and Liang, Percy},
  date = {2017},
  series = {Proceedings of {{Machine Learning Research}}},
  volume = {70},
  pages = {1885--1894},
  publisher = {PMLR},
  url = {https://proceedings.mlr.press/v70/koh17a.html},
  doi = {10.48550/arXiv.1703.04730},
  urldate = {2026-11-09},
  langid = {english}
}

@article{mafusalov2018Estimation,
  title = {Estimation and Asymptotics for Buffered Probability of Exceedance},
  author = {Mafusalov, Alexander and Shapiro, Alexander and Uryasev, Stan},
  date = {2018-11-01},
  journaltitle = {European Journal of Operational Research},
  shortjournal = {Eur. J. Oper. Res.},
  volume = {270},
  number = {3},
  pages = {826--836},
  issn = {0377-2217},
  doi = {10.1016/j.ejor.2018.01.021},
}

@article{cinelli2020Making,
  title = {Making {{Sense}} of {{Sensitivity}}: {{Extending Omitted Variable Bias}}},
  shorttitle = {Making {{Sense}} of {{Sensitivity}}},
  author = {Cinelli, Carlos and Hazlett, Chad},
  date = {2020-02-01},
  journaltitle = {Journal of the Royal Statistical Society Series B: Statistical Methodology},
  shortjournal = {J. R. Stat. Soc. Ser. B Stat. Methodol.},
  volume = {82},
  number = {1},
  pages = {39--67},
  issn = {1369-7412},
  doi = {10.1111/rssb.12348},
  url = {https://doi.org/10.1111/rssb.12348},
  urldate = {2026-11-30},
}

@article{oster2019Unobservable,
  title = {Unobservable {{Selection}} and {{Coefficient Stability}}: {{Theory}} and {{Evidence}}},
  shorttitle = {Unobservable {{Selection}} and {{Coefficient Stability}}},
  author = {Oster, Emily},
  date = {2019-04-03},
  journaltitle = {Journal of Business \& Economic Statistics},
  shortjournal = {J. Bus. Econ. Stat.},
  volume = {37},
  number = {2},
  pages = {187--204},
  publisher = {Taylor \& Francis},
  issn = {0735-0015},
  doi = {10.1080/07350015.2016.1227711},
  url = {https://doi.org/10.1080/07350015.2016.1227711},
  urldate = {2026-11-30}
}

@article{giordano2026Automatic,
  title = {An Automatic Finite-Sample Robustness Metric: When Can Dropping a Little Data Change Conclusions? {{Part I}}: Definitions and Experiments},
  shorttitle = {An Automatic Finite-Sample Robustness Metric},
  author = {Giordano, Ryan and Meager, Rachael and Broderick, Tamara},
  date = {2026-05-27},
  journaltitle = {Philosophical Transactions of the Royal Society A: Mathematical, Physical and Engineering Sciences},
  shortjournal = {Philos. Trans. R. Soc. Math. Phys. Eng. Sci.},
  volume = {384},
  number = {2321},
  pages = {20250001},
  issn = {1364-503X},
  doi = {10.1098/rsta.2025.0001},
  langid = {english}
}

@article{hampel1974Influence,
  title = {The Influence Curve and Its Role in Robust Estimation},
  author = {Hampel, Frank R.},
  date = {1974},
  journaltitle = {Journal of the American Statistical Association},
  shortjournal = {J. Am. Stat. Assoc.},
  volume = {69},
  number = {346},
  pages = {383--393},
  publisher = {Informa UK Limited},
  doi = {10.1080/01621459.1974.10482962},
  langid = {english}
}

@article{horowitz1995Identification,
  title = {Identification and {{Robustness}} with {{Contaminated}} and {{Corrupted Data}}},
  author = {Horowitz, Joel L. and Manski, Charles F.},
  date = {1995-03},
  journaltitle = {Econometrica},
  volume = {63},
  number = {2},
  eprint = {2951627},
  eprinttype = {jstor},
  pages = {281},
  issn = {00129682},
  doi = {10.2307/2951627},
  url = {https://www.jstor.org/stable/2951627?origin=crossref},
  urldate = {2026-09-09},
  langid = {english}
}

@book{huber1981Robust,
  title = {Robust {{Statistics}}},
  author = {Huber, Peter J.},
  date = {1981-02-19},
  series = {Wiley {{Series}} in {{Probability}} and {{Statistics}}},
  edition = {1},
  publisher = {Wiley},
  doi = {10.1002/0471725250},
  url = {https://onlinelibrary.wiley.com/doi/book/10.1002/0471725250},
  urldate = {2026-09-22},
  isbn = {978-0-471-41805-4 978-0-471-72525-1},
  langid = {english}
}

@inproceedings{jeong2020Robust,
  title = {Robust causal inference under covariate shift via worst-case subpopulation treatment effects},
  booktitle = {Proceedings of Thirty Third Conference on Learning Theory},
  author = {Jeong, Sookyo and Namkoong, Hongseok},
  date = {2020-07-15},
  series = {Proceedings of {{Machine Learning}} {{Research}}},
  volume = {125},
  pages = {2079--2084},
  publisher = {PMLR},
  url = {https://proceedings.mlr.press/v125/jeong20a.html},
  urldate = {2026-10-16},
  eventtitle = {33rd {{Annual}} {{Conference}} on {{Learning}} {{Theory}}},
  langid = {english}
}

@article{armstrong2021Sensitivity,
  title = {Sensitivity Analysis Using Approximate Moment Condition Models},
  author = {Armstrong, Timothy B. and Kolesár, Michal},
  date = {2021},
  journaltitle = {Quantitative Economics},
  shortjournal = {Quant. Econ.},
  volume = {12},
  number = {1},
  pages = {77--108},
  issn = {1759-7323},
  doi = {10.3982/qe1609},
  url = {http://qeconomics.org/ojs/index.php/qe/article/view/QE1609},
  urldate = {2026-09-28},
  langid = {english}
}

@inproceedings{konrad2026Finding,
  title     = {Finding Most Influential Sets},
  author    = {Konrad, Lucas Darius and Kuschnig, Nikolas},
  date      = {2026},
  booktitle = {Proceedings of the 43rd International Conference on Machine Learning (ICML)},
  series    = {Proceedings of Machine Learning Research},
  volume    = {306},
  pages     = {60188--60203},
  publisher = {PMLR},
  doi = {10.48550/arxiv.2606.05919},
  url       = {https://proceedings.mlr.press/v306/konrad26a.html},
  langid = {english}
}

@inproceedings{konrad2026Testing,
  title     = {Testing Most Influential Sets},
  author    = {Konrad, Lucas Darius and Kuschnig, Nikolas},
  date      = {2026},
  booktitle = {Proceedings of the 14th International Conference on Learning Representations (ICLR)},
  doi = {10.48550/arxiv.2510.20372},
  url       = {https://proceedings.iclr.cc/paper_files/paper/2026/hash/7c61aa6a4dcf12042fe12a31d49d6390-Abstract-Conference.html},
  langid = {english}
}

@article{kuschnig2021Hidden,
  title = {Hidden in Plain Sight: {{Influential}} Sets in Linear Regression},
  author = {Kuschnig, Nikolas and Zens, Gregor and Crespo Cuaresma, Jesús},
  date = {2021},
  journaltitle = {CESifo Working Paper},
  shortjournal = {CESifo Work. Pap.},
  number = {8981},
  doi = {10.13140/rg.2.2.30682.47042},
  langid = {english}
}

@inproceedings{moitra2023Provably,
  title = {Provably Auditing Ordinary Least Squares in Low Dimensions},
  booktitle = {International {{Conference}} on {{Learning Representations}} ({{ICLR}} 2023)},
  author = {Moitra, Ankur and Rohatgi, Dhruv},
  date = {2023},
  doi = {10.48550/arxiv.2205.14284},
  langid = {english}
}

@article{ober-reynolds2026Robustness,
  title = {Robustness to Missing Data: Breakdown Point Analysis},
  author = {Ober-Reynolds, Daniel},
  date = {2026},
  journaltitle = {Journal of Econometrics},
  shortjournal = {J. Econometrics},
  volume = {253},
  pages = {106151},
  eid = {106151},
  doi = {10.1016/j.jeconom.2025.106151},
  langid = {english}
}

@inproceedings{rubinstein2024Robustness,
  title = {Robustness Auditing for Linear Regression: {{To}} Singularity and Beyond},
  author = {Rubinstein, Ittai and Hopkins, Samuel B.},
  date = {2025},
  booktitle = {Proceedings of the 13th International Conference on Learning Representations (ICLR)},
  doi = {10.48550/arXiv.2410.07916},
  url = {https://proceedings.iclr.cc/paper_files/paper/2025/hash/a31446105fb4789ca1513f55ea14aa44-Abstract-Conference.html},
  langid = {english}
}

@article{spini2026Simple,
  title = {A {{Simple Measure}} of {{Robustness}} for {{External Validity}} under {{Covariate Shifts}}},
  author = {Spini, Pietro Emilio},
  date = {2026},
  journaltitle = {Econometrica},
  pubstate = {forthcoming},
  langid = {english}
}

@article{tsirelson1976Density,
  title = {The {{Density}} of the {{Distribution}} of the {{Maximum}} of a {{Gaussian Process}}},
  author = {Tsirel’son, V. S.},
  date = {1976-09},
  journaltitle = {Theory of Probability \& Its Applications},
  shortjournal = {Theory Probab. Its Appl.},
  volume = {20},
  number = {4},
  pages = {847--856},
  issn = {0040-585X, 1095-7219},
  doi = {10.1137/1120092},
  url = {https://epubs.siam.org/doi/10.1137/1120092},
  urldate = {2026-09-23},
  langid = {english}
}

@book{vandervaart1996Weak,
  title = {Weak Convergence and Empirical Processes: {{With}} Applications to Statistics},
  author = {{van der Vaart}, Aad W. and Wellner, Jon A.},
  date = {1996},
  series = {Springer {{Series}} in {{Statistics}}},
  publisher = {Springer},
  publisher-location = {New York, NY},
  isbn = {978-1-4757-2545-2},
  issn = {0172-7397},
  doi = {10.1007/978-1-4757-2545-2},
  langid = {english}
}

@online{palomba2026Sensitivity,
  title = {Sensitivity Analysis in Population Shares},
  author = {Palomba, Filippo},
  date = {2026-11-03},
  eprint = {2611.05584},
  eprinttype = {arXiv},
  version = {1},
  doi = {10.48550/arxiv.2611.05584},
  url = {https://arxiv.org/abs/2611.05584v1},
  urldate = {2026-11-06},
  langid = {english}
}

@article{berrendero2001Maximum,
  title = {Maximum {{Bias Curves}} for {{Robust Regression}} with {{Non-Elliptical Regressors}}},
  author = {Berrendero, José R. and Zamar, Ruben H.},
  date = {2001},
  journaltitle = {The Annals of Statistics},
  shortjournal = {Ann. Statist.},
  volume = {29},
  number = {1},
  doi = {10.1214/aos/996986507},
  eprint = {2674023},
  eprinttype = {jstor},
  pages = {224--251},
  publisher = {Institute of Mathematical Statistics},
  issn = {0090-5364},
  url = {https://www.jstor.org/stable/2674023},
  urldate = {2026-09-28},
  langid = {english}
}

@article{rockafellar2000Optimization,
  title = {Optimization of Conditional Value-at-Risk},
  author = {Rockafellar, R. Tyrrell and Uryasev, Stanislav},
  date = {2000},
  journaltitle = {The Journal of Risk},
  shortjournal = {J. Risk},
  volume = {2},
  number = {3},
  pages = {21--41},
  doi = {10.21314/JOR.2000.038},
  langid = {english}
}

@article{angrist2009Incentives,
  title = {Incentives and Services for College Achievement: {{Evidence}} from a Randomized Trial},
  author = {Angrist, Joshua D. and Lang, Daniel and Oreopoulos, Philip},
  date = {2009},
  journaltitle = {American Economic Journal: Applied Economics},
  shortjournal = {Am. Econ. J. Appl. Econ.},
  volume = {1},
  number = {1},
  pages = {136--163},
  issn = {1945-7782},
  doi = {10.1257/app.1.1.136},
  langid = {english}
}

@article{nunn2012Ruggedness,
  author = {Nunn, Nathan and Puga, Diego},
  title = {Ruggedness: The Blessing of Bad Geography in Africa},
  journaltitle = {Review of Economics and Statistics},
  date = {2012},
  volume = {94},
  number = {1},
  pages = {20--36},
  doi = {10.1162/rest_a_00161},
  langid = {english}
}

@article{muralidharan2019Disrupting,
  title = {Disrupting Education? Experimental Evidence on Technology-Aided Instruction in India},
  author = {Muralidharan, Karthik and Singh, Abhijeet and Ganimian, Alejandro J.},
  date = {2019-04-01},
  journaltitle = {American Economic Review},
  volume = {109},
  number = {4},
  pages = {1426--1460},
  doi = {10.1257/aer.20171112},
  langid = {english}
}

\newpage
\appendix

\section{Proofs for the Tipping Fraction} \label{app:direct-inference}

We prove \Cref{prop:tipping}, \Cref{thm:tipping-estimator}, and the coverage of the tipping interval in \Cref{thm:breakdown-interval}.
Both theorems rest on \Cref{prop:direct-support-null}, which establishes a local expansion of the fitted support balance near the crossing.
\Cref{app:information-restrictions} relates the unrestricted exclusion class to covariate-based exclusion rules and contaminated sampling.

\subsection{Support characterization and the sample tipping count} \label{subsec:support-characterization}

We use concavity of the upper-tail integral to prove \Cref{prop:tipping} and verify the sorted-sum computation in \Cref{subsec:sample-computation}.
Throughout, $q_b=v(h-bv)$ and $c=\vth-b$ are as in \Cref{sec:setup}.

\begin{lemma}[Concavity of the tail integral] \label{lem:tail-concave}
  Let $V$ be integrable.
  Then $p \mapsto \Tp(V)$ is concave and absolutely continuous on $[0,1]$, with $\mathrm T_0(V) = 0$, $\mathrm T_1(V) = \E[V]$, and derivative $\quant{V}(1 - p)$ almost everywhere.
  Consequently:
  \begin{enumerate}[label=\textup{(\roman*)}]
    \item if $\E[V] = 0$ and $V$ is nondegenerate, then $\Tp(V) > 0$ for every $p \in (0,1)$,
    \item if $\E[|q_b|] < \infty$ and $\E[q_b] > 0$, then $A_b$ is concave with $A_b(0) < 0 = A_b(1)$.
      Writing $p_A^\dagger \coloneqq \inf\{p \in[0,1] : A_b(p) \ge 0\}$, the balance is negative on $[0,p_A^\dagger)$ and nonnegative on $[p_A^\dagger,1]$, and strictly positive on $(p_A^\dagger,1)$ when $\Pop(q_b < 0) > 0$.
  \end{enumerate}
\end{lemma}

\begin{proof}[Proof of \Cref{lem:tail-concave}]
Integrability of the quantile gives absolute continuity and the endpoint values.
Its almost-everywhere derivative $\quant{V}(1-p)$ is nonincreasing, giving concavity.
For (i), a concave function with zero endpoints is nonnegative, and an interior zero forces it to vanish everywhere by the chord inequalities.
Its derivative would then give $V=0$ almost surely, contradicting nondegeneracy.
For (ii), the closed superlevel set $\{p \in [0,1] : A_b(p) \ge 0\}$ is an interval containing $1$ and excluding $0$, so it equals $[p_A^\dagger,1]$ with $A_b(p_A^\dagger)=0$.
If $\Pop(q_b<0)>0$, then $p_+ \coloneqq \Pop(q_b>0)<1$ and $\mathrm T_{p_+}(q_b) = \E[(q_b)_+]$, so $A_b(p_+) = \E[(-q_b)_+] > 0$ and hence $p_A^\dagger < p_+$.
The chords from $p_A^\dagger$ to $p_+$ and from $p_+$ to $1$ give strict positivity on $(p_A^\dagger,1)$.
\end{proof}

\begin{proof}[Proof of \Cref{prop:tipping}]
Let $p_A^\dagger$ be the first zero of $A_b$.
By \Cref{lem:tail-concave}, $0<p_A^\dagger<\Pop(q_b>0)$ and the balance is strictly signed on either side for $p<1$.
Below that zero, \eqref{eq:tail-dual} gives $\E[(1-d)q_b]>0$ for every $d\in\mathcal D_p$, which implies positive retained variation since $q_b=0$ wherever $v=0$.
At and above the zero for $p<1$, upper-tail exclusion leaves support $-A_b(p)\le0$ and retains some negative scores, hence positive variation.
At the zero it deletes only positive scores.
With positive retained variation, $\vth(1-d)-b$ has the same sign as $\E[(1-d)q_b]$.
Hence $p_A^\dagger=p^\dagger$ and the slope comparisons in \textup{(ii)} and \textup{(iii)} follow.
\end{proof}

\begin{corollary}[Minimum-exclusion primal--dual form] \label{cor:minimum-exclusion}
  Under the conditions of \Cref{prop:tipping}, the tipping fraction is the value of the minimum-exclusion problem and its scalar dual:
  \begin{equation} \label{eq:minimum-exclusion}
    p^\dagger = \min_{0\le d\le1} \left\{\E[d]:\E[dq_b]\ge\E[q_b]\right\}
      = \max_{\upsilon\ge0}\left\{\E[\min\{\upsilon q_b,1\}]\right\}.
  \end{equation}
  The minimizing tail cutoffs at $p^\dagger$ in \eqref{eq:tail-dual} are positive and reciprocals of the maximizing multipliers.
\end{corollary}

\begin{proof}
Write $m=\E[q_b]$.
By \Cref{prop:tipping} and \eqref{eq:tail-dual}, $p^\dagger$ is the smallest deleted mass satisfying $\E[dq_b]\ge m$, giving the primal equality in \eqref{eq:minimum-exclusion}.
At $p^\dagger$, \eqref{eq:tail-dual} gives $m=\min_\xi\{\E[(q_b-\xi)_+]+p^\dagger\xi\}$.
Every minimizing $\xi$ is positive: if $\xi\le0$, the mass strictly above it exceeds $p^\dagger$ since $p^\dagger<\Pop(q_b>0)$.
Thus for any $\xi>0$,
\[
  \E[\min\{q_b/\xi,1\}] = \frac{m-\E[(q_b-\xi)_+]}{\xi} \le p^\dagger,
\]
with equality exactly at the minimizing cutoffs.
The substitution $\upsilon=1/\xi$ gives the scalar dual and the reciprocal correspondence, since $\upsilon=0$ gives zero.
\end{proof}

\paragraph{Verification of the sample tipping count}

To verify \eqref{eq:sorted-support-balance}, apply \eqref{eq:tail-dual} to the fitted scores and subtract their mean to obtain
\begin{equation} \label{eq:direct-estimator}
  \hat A_b(p) = \min_{\xi\in\R}\left\{\frac1N\sum_{i=1}^N\bigl[(\hat q_i-\xi)_+-\hat q_i\bigr] + p\xi\right\}.
\end{equation}
The cutoff $\hat q_{[\lceil Np\rceil]}$ minimizes the objective because the counts strictly above and at or above it bracket $Np$, and substitution yields the sorted sum.
At $p=k/N$, the top $k$ observations attain the tail maximum.
With positive net support and at least one negative score, the first crossing score is positive, so the negative scores remain and ensure positive retained variation.
The balance is negative at $(k^\dagger-1)/N$ and nonnegative at $k^\dagger/N$, giving the ceiling identity by linear interpolation.

\subsection{Influence function of the support balance} \label{app:support-expansion}

The expansion with influence function \eqref{eq:support-influence-decomposition} and the variance consistency both hold uniformly over shrinking neighborhoods of the crossing.

Let $d_p^*=\indic{q_b>\xi_p}+\gamma_p\indic{q_b=\xi_p}$, where $\xi_p$ is the upper-$p$ support-score cutoff and $\gamma_p\in[0,1]$ satisfies $\E[d_p^*]=p$.
At the crossing $p=p^\dagger$, \Cref{ass:scalar-support}\ref{it:scalar-crossing} rules out a cutoff atom, so the fractional term vanishes almost surely and $d_{p^\dagger}^*=\indic{q_b>\xi_*}$.
Define
\[
  \begin{aligned}
    \ell_{\xi_p}(q_b) &= (q_b-\xi_p)_+-q_b,
    &\qquad a_\eta(p) &= -\E[d_p^*zv], \\
    a_\pi(p)  &= \E[d_p^*z(2bv-h)],
    &\qquad B_v(p)    &= \E[(1-d_p^*)v^2],
  \end{aligned}
\]
which specialize at $p=p^\dagger$ to the quantities in \eqref{eq:support-influence-decomposition}.

\begin{proposition}[Local expansion of the support balance] \label{prop:direct-support-null}
  Suppose \Cref{ass:scalar-support} holds, and let $p=p^\dagger\in(0,1)$ be its scalar crossing, with $\xi_p=\xi_*$.
  Let $(\varphi_\eta,\varphi_\pi,\varphi_b)$ be the joint nuisance influence.
  Then
  \begin{equation}\label{eq:direct-if}
    \begin{aligned}
      \sqrt{N}\{\hat A_b(p)-A_b(p)\}
      &= \frac{1}{\sqrt{N}}\sum_{i=1}^N \varphi_{A,i}(p) + o_p(1), \\
      \varphi_{A,i}(p)
      &= \ell_{\xi_p}(q_{b,i})-\E[\ell_{\xi_p}(q_b)] \\
      &\quad + a_\eta(p)'\varphi_{\eta,i} + a_\pi(p)'\varphi_{\pi,i} + B_v(p)\varphi_{b,i}.
    \end{aligned}
  \end{equation}
  For ordinary least squares, let $Q_z\coloneqq\E[zz']$, $\varphi_\eta=Q_z^{-1}zh$, $\varphi_\pi=Q_z^{-1}zv$, and $\varphi_b=0$ for a fixed floor or $\varphi_b=\kappa vu/L$ for a proportional floor $b=\kappa\vth$ with prespecified $0\le\kappa<1$.
  Empirical substitution and centering give $\hat\sigma_A^2(p) \plim \Var\{\varphi_A(p)\}$, with positive limiting variance by \ref{it:scalar-crossing}.
  More strongly, for every deterministic $\delta_N\downarrow0$,
  \begin{equation} \label{eq:direct-local-uniform}
    \sup_{|r-p|\le\delta_N} \left|
      \sqrt N\{\hat A_b(r)-A_b(r)\} -N^{-1/2}\sum_i\varphi_{A,i}(p)
    \right|=o_p(1).
  \end{equation}
  The plug-in variance $\hat\sigma_A^2(r)$ converges uniformly on this shrinking neighborhood to the same limit.
  Hence, every deterministic sequence $p_N\to p$ has the centered studentized standard normal limit needed at the neighboring grid endpoints.
\end{proposition}

\begin{proof}
Write $P_N$ for the empirical average and $q=q_b$ throughout.
Let $\theta_{\mathrm{nu}}=(\eta,\pi,b)$ be the nuisance vector, with estimate $\hat\theta_{\mathrm{nu}}=(\hat\eta,\hat\pi,\hat b)$ and error $\Delta=\hat\theta_{\mathrm{nu}}-\theta_{\mathrm{nu}}$.
The envelope $\mathcal H \coloneqq (|w|+\norm z)(|y|+|w|+\norm z) \in L^2(\Pop)$ bounds the score and its first and second derivatives locally around $\theta_{\mathrm{nu}}$, up to a constant.
For least squares, the normal equations give $\hat Q_z(\hat\eta-\eta)=P_N[zh]$, $\hat Q_z(\hat\pi-\pi)=P_N[zv]$, and $\hat L(\hat\vth-\vth)=P_N[\hat v u]$, where $\hat Q_z=P_N[zz']$.
Since $\hat Q_z\plim Q_z$ and $P_N[zu]=O_p(N^{-1/2})$, the adjustment expansions follow and $P_N[\hat v u]=P_N[vu]+O_p(N^{-1})$; also $\hat L\plim L$.
Each plug-in influence differs from its population counterpart by at most $o_p(1)\mathcal H$ uniformly over observations, by consistency of these moments and the projection coefficients.
Then $P_N\mathcal H^2=O_p(1)$ verifies \ref{it:scalar-nuisance}.
For population cutoffs use the measurable convention $\xi_r=\quant q(1-r)$, and for sample cutoffs and fractional weights use the descending ordering in \Cref{subsec:sample-computation}.
The bounds hold for every minimizer on each sample path, so the localization requires no separate measurable selection.

\emph{Localization without a cutoff rate.}
The cutoff condition $\Pop(q>\xi)\le p\le\Pop(q\ge\xi)$ and atomlessness give $\Pop(q>\xi_*)=p$.
For every sufficiently small fixed $\varepsilon>0$,
\[
  \Pop(q>\xi_*-\varepsilon) > p > \Pop(q\ge\xi_*+\varepsilon).
\]
If either inequality failed, the corresponding adjacent threshold would also satisfy the cutoff condition, contradicting uniqueness.
These strict count gaps trap all population minimizing cutoffs within $\varepsilon$ of $\xi_*$ uniformly over $|r-p|\le\delta_N$, for all large $N$.
On $\mathcal H\le K$ score perturbations are bounded by $CK\|\Delta\|$, while the remaining count is bounded by the tail frequency of $\mathcal H$.
Applying the law of large numbers to fixed indicators and then letting $K\to\infty$ traps all empirical minimizing cutoffs for the true and fitted scores within $\varepsilon$ of $\xi_*$ with probability tending to one.
No quantitative lower bound on the count gaps is needed, and neighboring cutoffs may be nonunique or atomic.

\emph{Sampling variation with known scores.}
Write $\GG_N=\sqrt N(P_N-\Pop)$ for the centered empirical process.
Put $A_N^0(r)=\inf_\xi\{P_N\ell_\xi(q)+r\xi\}$.
For any oracle empirical minimizer $\hat\xi_r^0$, optimality gives
\[
  \GG_N\ell_{\hat\xi_r^0}(q) \le \sqrt N\{A_N^0(r)-A_b(r)\} \le \GG_N\ell_{\xi_r}(q).
\]
On a fixed compact interval $I$ around $\xi_*$, the hinge class is pointwise measurable by continuity in $\xi$ and has square-integrable envelope $|q|+\sup_{\xi\in I}|\xi|$.
Since $|\ell_\xi(q)-\ell_{\xi'}(q)|\le|\xi-\xi'|$, its $L^2(\Pop)$ bracketing numbers grow at most as $O(\varepsilon^{-1})$ as $\varepsilon\downarrow0$, giving the $\Pop$-Donsker property by \citet[Theorems~2.7.11 and~2.5.6]{vandervaart1996Weak}.
Localization holds for every fixed $\varepsilon>0$, so the maximal cutoff distance and, by the same Lipschitz bound, the maximal $L^2(\Pop)$ distance are $o_p(1)$.
Asymptotic $L^2(\Pop)$ equicontinuity then makes both bounds $\GG_N\ell_{\xi_*}(q)+o_p(1)$ uniformly over $|r-p|\le\delta_N$.
The constants $r\xi$ cancel on centering, so neither a squared-cutoff remainder nor a cutoff convergence rate enters.

\emph{Effect of fitting the scores.}
Let $s_r^0,s_r^1$ be oracle and fitted fractional maximizing weights, each with empirical mass $r$, and put $d_{p^\dagger}^*=\indic{q>\xi_*}$.
For fixed $\varepsilon,K>0$, localization and $CK\|\Delta\|\le\varepsilon$ confine disagreement on $\{\mathcal H\le K\}$ to $\{|q-\xi_*|\le 2\varepsilon\}$ for both sets of weights, uniformly on the shrinking budget neighborhood.
The weighted disagreement is thus bounded by the empirical envelope mass in that band plus $P_N[\mathcal H\indic{\mathcal H>K}]$ with probability tending to one.
Passing to the limit as $N\to\infty$ via the law of large numbers, and then letting $\varepsilon\downarrow 0$ and $K\uparrow\infty$, yields $P_N[\mathcal H|s_r^j-d_{p^\dagger}^*|]=o_p(1)$ for $j=0,1$ by cutoff atomlessness and integrability of $\mathcal H$.
Taylor expansion gives $q_{\hat\theta_{\mathrm{nu}}}-q=\dot q_0'\Delta+O(\mathcal H\|\Delta\|^2)$.
Evaluating both objectives at each maximizing weight bounds $\hat A_b(r)-A_N^0(r)$ between $P_N[(s_r^j-1)(q_{\hat\theta_{\mathrm{nu}}}-q)]$ for $j=0,1$.
Thus, uniformly,
\[
  \hat A_b(r)-A_N^0(r)
    = d_*'\Delta + o_p(1) \|\Delta\| + O_p(1) \|\Delta\|^2, \qquad
    d_* = \E[(d_{p^\dagger}^*-1) \dot q_0].
\]
Substituting the joint nuisance expansion proves~\eqref{eq:direct-local-uniform} with influence $\ell_{\xi_*}(q)-\E[\ell_{\xi_*}(q)]+d_*'\varphi_{\mathrm{nu}}$, where $\varphi_{\mathrm{nu}}=(\varphi_\eta',\varphi_\pi',\varphi_b)'$.
The derivatives $\dot q_\eta=-zv$, $\dot q_\pi=z(2bv-h)$, and $\dot q_b=-v^2$, together with $\E[zv]=\E[zh]=0$, identify $d_*=(a_\eta',a_\pi',B_v)'$ and give \eqref{eq:direct-if}.

\emph{Fitted variance.}
With $\hat d_r = P_N[(s_r^1-1) \dot q_{\hat\theta_{\mathrm{nu}}}]$, the fitted influence $\hat\varphi_{A,i}(r) = \ell_{\hat\xi_r}(\hat q_i) + \hat d_r'\hat\varphi_{\mathrm{nu},i}$ and centered empirical variance $\hat\sigma_A^2(r)$ coincide for OLS with the explicit plug-in formula in \eqref{eq:plug-in-variance} (\Cref{app:grid-implementation}), because $P_N[z_i\hat v_i]=P_N[z_i\hat h_i]=0$.
The weighted consistency just proved gives $\hat d_r\to d_*$ uniformly, and hinge contraction gives
\[
  P_N |\ell_{\hat\xi_r}(q_{\hat\theta_{\mathrm{nu}}})-\ell_{\xi_*}(q)|^2
    \le C\{\|\Delta\|^2P_N\mathcal H^2+|\hat\xi_r-\xi_*|^2\} = o_p(1).
\]
The empirical-$L^2$ condition \ref{it:scalar-nuisance} gives $P_N\|\hat\varphi_{\mathrm{nu}}\|^2=O_p(1)$ and empirical-$L^2$ convergence of the nuisance term.
Centering, the second-moment law, and Cauchy--Schwarz give uniform variance consistency.
Together with the local expansion and positive limiting variance, this consistency justifies studentization at deterministic shares converging to the crossing.
\end{proof}

For least squares with a fixed or proportional floor, conditional full support of $y$ given $(w,z)$ suffices for the positive variance condition in \ref{it:scalar-crossing}.
Wherever $v\ne0$, the known-score term has distinct slopes in $y$ on either side of the cutoff, while the nuisance corrections are affine in $y$.
Full support therefore gives positive conditional variance when $v\ne0$, which happens with positive probability since $L>0$.

\subsection{Asymptotic normality of the tipping estimator} \label{subsec:tipping-estimator-proof}

\begin{proof}[Proof of \Cref{thm:tipping-estimator}]
\emph{Slope.}
The superdifferential of $A_b$ at $p^\dagger$ consists of the minimizing cutoffs in \eqref{eq:tail-dual}, so \ref{it:scalar-crossing} makes it the singleton $\{\xi_*\}$.
Thus $A_b$ is differentiable at $p^\dagger$ with $A_b'(p^\dagger)=\xi_*>0$ by \Cref{cor:minimum-exclusion}.

\emph{Rate.}
Let $\hat F_{q_b}(t)=N^{-1}\sum_i\indic{\hat q_i\le t}$ and let $\hat F_{q_b}^{-1}$ be its left-continuous quantile.
The fractional balance $\hat A_b(p)=\int_0^p\hat F_{q_b}^{-1}(1-s)\,ds-P_N\hat q$ is concave, so its nonnegative set is an interval.
Fix $\varepsilon>0$ and put $p_N^\pm=p^\dagger\pm M/\sqrt N$.
Apply \eqref{eq:direct-local-uniform} with $\delta_N=M/\sqrt N$ and subtract its value at $p^\dagger$ to cancel the common influence uniformly over $|p-p^\dagger|\le M/\sqrt N$.
Differentiability of $A_b$ at $p^\dagger$ then gives
\[
  \sqrt N\hat A_b(p_N^\pm) = \pm\xi_* M+\sqrt N\hat A_b(p^\dagger)+o_p(1),
\]
where $\sqrt N\hat A_b(p^\dagger)=O_p(1)$ by \Cref{prop:direct-support-null}.
Choose $M$ large enough that $\Prob\{|\sqrt N\hat A_b(p^\dagger)|<\xi_* M/2\}\ge1-\varepsilon/2$ for all large $N$.
Then $\hat A_b(p_N^-)<0<\hat A_b(p_N^+)$ with probability at least $1-\varepsilon$ for all large $N$.
Concavity places the first zero $\widehat p^\dagger$ between these points, proving $\sqrt N(\widehat p^\dagger-p^\dagger)=O_p(1)$ and an interior crossing with probability tending to one.

\emph{Limit.}
With probability tending to one, $\hat A_b(\widehat p^\dagger)=0$.
Write $h_N=\sqrt N(\widehat p^\dagger-p^\dagger)$.
On $|h_N|\le M$, the local uniform expansion gives
\[
  0=\sqrt N\hat A_b(p^\dagger)+\sqrt N\{A_b(\widehat p^\dagger)-A_b(p^\dagger)\}+o_p(1)
  =\sqrt N\hat A_b(p^\dagger)+\xi_* h_N+o_p(1).
\]
Tightness permits $M\to\infty$ after $N$, hence $h_N=-\sqrt N\hat A_b(p^\dagger)/\xi_*+o_p(1)$.
The support-balance central limit theorem proves \eqref{eq:tipping-al}.

\emph{Integer crossing.}
Score consistency and the law of large numbers give a positive mean of the fitted support scores and at least one negative score with probability tending to one.
The ceiling identity of \Cref{subsec:sample-computation} yields an admissible count with $0\le k^\dagger/N-\widehat p^\dagger<1/N$, so interiority and the asymptotic distribution transfer.
\end{proof}

\paragraph{Cutoff and variance consistency}
Take $\delta_N=N^{-1/4}$, so $\Prob\{|\widehat p^\dagger-p^\dagger|\le\delta_N\}\to1$.
Localization from \Cref{prop:direct-support-null} keeps every fitted minimizing cutoff near $\xi_*$ throughout this neighborhood, including the marginal crossing order statistic $\hat\xi$.
Its local uniform variance consistency likewise applies at $\widehat p^\dagger$.
Therefore $\hat\xi\plim\xi_*$ and $\hat\sigma_A^2(\widehat p^\dagger)\plim\Var(\varphi_A)$, and Slutsky's theorem justifies the Wald alternative of \Cref{rem:wald}.

\subsection{Grid-inversion implementation and coverage} \label{app:grid-implementation}

\paragraph{Plug-in variance estimator}
For $p\in(0,1)$ with $k=\lfloor Np\rfloor$, set $\hat\xi_p=\hat q_{[\lceil Np\rceil]}$ and define exclusion weights $s_{p,i}^1$ as $1$ for the top $k$ observations, $Np-k$ for $[k+1]$, and $0$ thereafter under the index tie-breaking of \Cref{subsec:sample-computation}.
Given fitted nuisance influences $(\hat\varphi_{\eta,i},\hat\varphi_{\pi,i},\hat\varphi_{b,i})$ and plug-in loadings
\[
  \hat a_\eta(p) = -\frac1N\sum_{i=1}^N s_{p,i}^1 z_i\hat v_i, \
  \hat a_\pi(p) = \frac1N\sum_{i=1}^N s_{p,i}^1 z_i(2\hat b\hat v_i-\hat h_i), \
  \hat B_v(p) = \frac1N\sum_{i=1}^N (1-s_{p,i}^1)\hat v_i^2,
\]
form $\hat\varphi_{A,i}(p) = \ell_{\hat\xi_p}(\hat q_i) + \hat a_\eta(p)'\hat\varphi_{\eta,i} + \hat a_\pi(p)'\hat\varphi_{\pi,i} + \hat B_v(p)\hat\varphi_{b,i}$ and estimate the root-$N$ balance variance by
\begin{equation} \label{eq:plug-in-variance}
  \hat\sigma_A^2(p) = \frac1N \sum_{i=1}^N
    \left\{ \hat\varphi_{A,i}(p)-\bar\varphi_A(p) \right\}^2, \qquad
  \bar\varphi_A(p) = \frac1N \sum_{i=1}^N \hat\varphi_{A,i}(p).
\end{equation}
For OLS, $\hat\varphi_{\eta,i}=\hat Q_z^{-1}z_i\hat h_i$ and $\hat\varphi_{\pi,i}=\hat Q_z^{-1}z_i\hat v_i$ with $\hat Q_z = N^{-1}\sum_{i=1}^N z_iz_i'$, while $\hat\varphi_{b,i}=0$ for a fixed floor or $\kappa\hat v_i\hat u_i/\hat L$ for a proportional floor $b=\kappa\vth$.

\paragraph{Endpoint tests, clipping, and fallback}
On a deterministic grid $p_{0,N}<\cdots<p_{J_N,N}$ covering the reporting range $\fP=[\underline p,\overline p]$, form the pointwise bounds
\[
  L_A(p) = \hat A_b(p) - z_{1-\alpha/2}\hat\sigma_A(p)/\sqrt N, \qquad
  U_A(p) = \hat A_b(p) + z_{1-\alpha/2}\hat\sigma_A(p)/\sqrt N.
\]
A cell $[p_{j,N},p_{j+1,N}]$ is discarded if its left endpoint satisfies $L_A(p_{j,N})>0$ or its right endpoint satisfies $U_A(p_{j+1,N})<0$, omitting the left test on the first cell $[p_{0,N},p_{1,N}]$ and the right test on the last cell $[p_{J_N-1,N},p_{J_N,N}]$ so that crossings outside $\fP$ are retained at the nearest boundary.
The reported confidence interval $[\hat p_L,\hat p_U]$ is the hull of all surviving cells clipped coordinate-wise to $\fP$; if no cell survives, the procedure defaults defensively to the full reporting range $\fP$.
If the orientation check ($\hat c>0$) or a fit, positive-standard-error, or retained-variation check fails, the procedure returns no interval.
In the calibration, such draws count as noncoverage (\Cref{app:scalar-validation}).

\paragraph{Coverage proof}
\Cref{cor:grid-sign-inversion} establishes coverage for a generic criterion $M$ that changes sign at the crossing on $p_{0,N}<\cdots<p_{J_N,N}$ with bounds $L_M,U_M$, and \Cref{lem:support-boundary} handles crossings outside $\fP$.

\begin{corollary}[Coverage by cell inversion] \label{cor:grid-sign-inversion}
  Suppose $M(p)<0$ for $p<p^\dagger$ and $M(p)\ge0$ for $p>p^\dagger$ on the grid domain, with $M(p^\dagger)=0$ when $p^\dagger$ belongs to that domain.
  Choose a deterministic cell containing $\min\{p_{J_N,N},\max\{p_{0,N},p^\dagger\}\}$ (either neighboring cell at a grid node).
  At its nonomitted left endpoint $l_N$ and right endpoint $r_N$, suppose respectively
  \[
    \limsup_N\Prob\{L_M(l_N)>0\}\le\alpha/2,
    \qquad
    \limsup_N\Prob\{U_M(r_N)<0\}\le\alpha/2.
  \]
  Then the clipped hull $[\hat p_L,\hat p_U]$ covers $p^\dagger_{\fP}$ with asymptotic probability at least $1-\alpha$, including crossings outside the grid or reporting range.
  Consistent estimators of the asymptotic standard deviations and centered standard normal limits at the tested endpoints suffice for the error bounds.
  For a fixed finite grid, pointwise limits at its tested endpoints suffice.
  For a changing count grid, these limits must hold along the tested endpoint sequences.
\end{corollary}

\begin{proof}[Proof of \Cref{cor:grid-sign-inversion}]
\emph{Adjacent tests and clipping.}
Let $C_N$ be the specified cell containing the grid-clipped crossing $\min\{p_{J_N,N},\max\{p_{0,N},p^\dagger\}\}$.
Every nonomitted left test has $M(l_N)\le0$ and every nonomitted right test has $M(r_N)\ge0$.
If $p^\dagger<p_{0,N}$, the first cell is tested only at its right endpoint, and if $p^\dagger>p_{J_N,N}$, the last cell is tested only at its left endpoint.
The union bound ensures that $C_N$ is accepted with liminf probability at least $1-\alpha$, regardless of the number of grid cells.
The hull of the accepted cells then contains the grid-clipped crossing, and coordinate-wise clipping to $[\underline p,\overline p]$ transfers this inclusion to coverage of $p^\dagger_{\fP}$.
The full-domain fallback when no cell is accepted cannot reduce coverage.

\emph{Sufficient endpoint limits.}
For a centered normal limit, $M(l_N)\le0$ implies
\[
  \{L_M(l_N)>0\} \subseteq \left\{
    \frac{\sqrt N\{\hat{M}(l_N)-M(l_N)\}}{\hat\sigma_M(l_N)} > z_{1-\alpha/2}
  \right\},
\]
and the right test has the analogous lower-tail inclusion.
\end{proof}

\begin{lemma}[Boundary support consistency] \label{lem:support-boundary}
Under \Cref{ass:scalar-support}\ref{it:scalar-moments}--\ref{it:scalar-nuisance}, $\hat A_b$ converges uniformly to $A_b$ on $[0,1]$, and $\hat\sigma_A(r_N)=O_p(1)$ along any deterministic sequence of shares in a compact subset of $(0,1)$.
\end{lemma}

\begin{proof}
\emph{Uniform balance.}
Because $A_b(p)=-\int_0^{1-p}\quant{q_b}(s)\,ds$, the uniform estimation error is bounded by the integrated absolute quantile difference, the Wasserstein-1 distance $W_1$ between the fitted and population score laws:
\[
  \sup_{p\in[0,1]}|\hat A_b(p)-A_b(p)|
  \le W_1(\hat P_N^{\hat q},P_{q_b}),
\]
where $\hat P_N^{\hat q}$ is the empirical law of the fitted scores.
Coupling fitted and oracle scores observation by observation costs at most $P_N|\hat q-q_b|=o_p(1)$ by nuisance consistency and the score envelope, and the oracle empirical score law converges in Wasserstein-1 by the first-moment empirical law.
Consequently, the left side is $o_p(1)$.

\emph{Cutoff bound.}
At an interior share $r$, the cutoff inequalities give
\[
  |\hat\xi_r|\min(r,1-r)\le P_N|\hat q|,
\]
so $\hat\xi_{r_N}=O_p(1)$ along any deterministic sequence in a compact subset of $(0,1)$.

\emph{Variance bound.}
The envelope, the bounded fractional weights, and empirical mean-square consistency of the fitted nuisance influences bound the empirical second moment of the complete fitted influence by $O_p(1)$.
As a result, $\hat\sigma_A(r_N)=O_p(1)$.
\end{proof}

\begin{proof}[Proof of \Cref{thm:breakdown-interval}]
Set $M=A_b$; then the sign conditions of \Cref{cor:grid-sign-inversion} follow from \Cref{lem:tail-concave,prop:tipping}.
At a crossing in the reporting range, including either reporting boundary, the vanishing mesh puts every tested endpoint of the chosen cell near $p^\dagger$, and \Cref{prop:direct-support-null} gives its sequential studentized limit.
For a crossing strictly outside the reporting range, the outer nodes eventually lie on the same side of the crossing.
The cell at that end has one tested endpoint, which converges to the nearer reporting boundary as the mesh vanishes.
Continuity and \Cref{lem:tail-concave} give a strictly signed balance at that boundary.
By \Cref{lem:support-boundary}, the estimated balance converges to that value and the test half-width vanishes at rate $O_p(N^{-1/2})$, so the probability of discarding the cell tends to zero.
Thus the clipped hull covers $p^\dagger_{\fP}$ with the stated asymptotic probability.
On that event, $p\in(\underline p,\hat p_L)$ implies $p<p^\dagger$, and $p\in(\hat p_U,\overline p)$ implies $p>p^\dagger$.
\Cref{prop:tipping} gives the preservation and overturning ranges.
Either range is empty if its corresponding interval endpoint lies on that side's reporting boundary.
If the probability of reporting no interval tends to zero, counting those cases as noncoverage reduces the coverage probability by at most $o(1)$.
\end{proof}

\subsection{Covariate-based exclusion and contaminated sampling} \label{app:information-restrictions}

Finally, we relate unrestricted fractional exclusions $\mathcal D_p$ to covariate-restricted rules and contaminated-sampling neighborhoods.

If exclusion can use only $V$, a function of the observed record, the relevant score is conditional support $m_V \coloneqq \E[q_b\mid V]$:
\begin{equation} \label{eq:information-support}
  \sup_{0 \le d(V) \le 1,\ \E\left[d(V)\right] = p} \E[d(V)q_b] = \Tp(m_V) \le \Tp(q_b),
\end{equation}
where $\Tp$ is the upper-tail integral defined in \Cref{subsec:exhaustion}, and the equality follows from iterated expectation and upper-tail allocation.
The inequality follows because every $\sigma(V)$-measurable rule belongs to $\mathcal D_p$.
An estimated ranking based on baseline information cannot remove more population support than ranking by true conditional support.
At the same budget, the best rule using the full record can remove at least as much support, and richer information weakly lowers the corresponding tipping fraction.
Covariate-measurable subpopulations correspond to $V = X$.
A measurable subset of mass $p$ attains the upper-tail bound if it contains all records with scores strictly above the cutoff and enough tied records to reach $p$.
Fractional weights attain the bound even when no such subset exists.

The retained laws form $\mathcal Q_p \coloneqq \{\mathbb Q : (1 - p) \mathbb Q \le \Pop\}$, where the inequality holds on every measurable set.
Equivalently, their densities relative to $\Pop$ are bounded by $1/(1 - p)$.
This is the contaminated-sampling family of \citet{horowitz1995Identification}, used to describe compositional loss among existing types.
The support balance gives
\begin{equation} \label{eq:retained-law-bridge}
  \inf_{\mathbb Q \in \mathcal Q_p} \E_{\mathbb Q}[q_b]
  = \frac{\E[q_b] - \Tp(q_b)}{1 - p}
  = -\frac{A_b(p)}{1 - p}, \qquad 0 \le p < 1.
\end{equation}
When the reference adjustments and floor are known, the retained-law problem reduces to a scalar trimmed-expectation problem in the framework of \citet{palomba2026Sensitivity}.

\section{Sensitivity Curves for Linear Contrasts} \label{sec:theory}

We extend the fixed reference adjustment of \Cref{sec:setup} to linear contrasts, derive the sample and population curves, and relate them to tipping and AMIP.
The Supplement develops curve inference (\Cref{app:curve-inference}).

Let $x=(w,z')'\in\R^d$, with $\E[y^2]<\infty$ and $Q\coloneqq\E[xx']\succ0$.
The reference projection and residual are
\begin{equation} \label{eq:model}
  \beta \coloneqq Q^{-1}\E[xy], \qquad
  u \coloneqq y-x'\beta, \qquad
  \E[xu]=0.
\end{equation}
For a nonzero contrast $a\in\R^d$, put $r_a\coloneqq Q^{-1}a$ and $\mu_a\coloneqq a'r_a=\E[(r_a'x)^2]$ (recovering $w$'s coefficient at $a=e_1$ and the fitted value at $x_0$ at $a=x_0$).

\begin{proposition}[Least-squares profile for a contrast] \label{prop:contrast-profile}
For $Q\succ0$, $a\ne0$, and every $t\in\R$, the unique constrained population least-squares solution is
\[
  \beta(t) \coloneqq \arg\min_{\gamma:\,a'\gamma=t}\E[(y-x'\gamma)^2]
    = \beta+\frac{t-a'\beta}{a'Q^{-1}a}Q^{-1}a.
\]
Equivalently, $r_a/\mu_a$ minimizes the mean-squared fitted-value change $\E[(x'\Delta)^2]$ subject to $a'\Delta=1$.
\end{proposition}

\begin{proof}[Proof of \Cref{prop:contrast-profile}]
Projection orthogonality gives $\E[(y-x'\gamma)^2] = \E[u^2]+(\gamma-\beta)'Q(\gamma-\beta)$.
Write $\gamma-\beta=(t-a'\beta)r_a/\mu_a+h_0$ with $a'h_0=0$, so the quadratic loss is $(t-a'\beta)^2/\mu_a+h_0'Qh_0$ by $r_a'Qh_0=0$.
Positive definiteness gives the unique minimizer $h_0=0$, including for $t-a'\beta=1$.
\end{proof}

The normalized influence and leverage variables for this profile are
\begin{equation} \label{eq:contrast-dir-pair}
  Y(a) \coloneqq (r_a'x)u, \qquad Z(a) \coloneqq \frac{(r_a'x)^2}{\mu_a}, \qquad \E[Y(a)] = 0, \quad \E[Z(a)] = 1.
\end{equation}
Along the profile, the residual at contrast $t$ is $u-(t-a'\beta)r_a'x/\mu_a$.
Minimizing its retained mean square therefore gives an adverse movement of $\E[Y(a)d]/\E[Z(a)(1-d)]$ whenever the denominator is positive, using $\E[Y(a)]=0$.
For $a=e_1$, the Frisch--Waugh--Lovell theorem gives $r_a'x=v/L$ and $\mu_a=1/L$, recovering \eqref{eq:dir-pair}.

\subsection{The Dinkelbach--threshold reformulation} \label{subsec:engine}

Fix an array $(Y_i,Z_i)_{i=1}^N$ with $Z_i\ge0$ and a deletion count $1\le k<N$.
For $\Set\coloneqq\{S\subset\{1,\dots,N\}:|S|=k\}$, write $Y_S=\sum_{i\in S}Y_i$ and $Z_{-S}=\sum_{i\notin S}Z_i$.
The Dinkelbach transform replaces the ratio $Y_S/Z_{-S}$ by an affine criterion and a modified score:
\[
  F_N(\lambda)\coloneqq\max_{S\in\Set}(Y_S-\lambda Z_{-S}), \qquad W_i(\lambda)\coloneqq Y_i+\lambda Z_i.
\]

\begin{proposition}[Fractional representation] \label{prop:dinkelbach}
Suppose $Z_{-S}>0$ for all $S\in\Set$.
The Dinkelbach representation \citep{dinkelbach1967Nonlinear} gives the following:
\begin{enumerate}[label=\textup{(\roman*)}]
  \item $F_N$ is finite, continuous, convex, and strictly decreasing;
  \item $\hat\delta=\max_{S\in\Set}Y_{S}/Z_{-S}$ is the unique root of $F_N(\lambda)=0$;
  \item the ratio maximizers are exactly the top-$k$ sets of $W_i(\hat\delta)$.
\end{enumerate}
\end{proposition}

\begin{proof}
As the maximum of finitely many affine functions $\lambda\mapsto Y_S-\lambda Z_{-S}$ with strictly negative slopes $-Z_{-S}<0$, $F_N$ satisfies \textup{(i)}.
Every $S\in\Set$ satisfies $Y_S-\hat\delta Z_{-S}\le0$, with equality if and only if $S$ maximizes $Y_S/Z_{-S}$, and strict monotonicity gives \textup{(ii)}.
Finally, $Y_S-\hat\delta Z_{-S}=\sum_{i\in S}W_i(\hat\delta)-\hat\delta\sum_{i=1}^N Z_i$ depends on $S\in\Set$ only through $\sum_{i\in S}W_i(\hat\delta)$, giving \textup{(iii)}.
\end{proof}

\begin{lemma}[Top-$k$ threshold representation]\label{lem:topk}
For reals $V_{[1]}\ge \cdots\ge V_{[N]}$ in descending order and $1\le k\le N$,
\[
  \sum_{j=1}^k V_{[j]}
  = \min_{\xi\in\R}\Big\{\textstyle\sum_{i=1}^N (V_i-\xi)_+ + k\xi\Big\},
\]
with minimizers $\{\xi:\#\{i:V_i>\xi\}\le k\le\#\{i:V_i\ge\xi\}\}$.
\end{lemma}

\Cref{lem:topk} is the empirical form of \eqref{eq:tail-dual} at $p=k/N$, multiplied by $N$.
Applying it to $W_i(\lambda)$ gives the normalized criterion below, where $p_N=k/N$.
\begin{equation} \label{eq:Gamma-def}
  \begin{aligned}
  \Gamma_N(\lambda,\xi)
  &\coloneqq \frac1N\sum_{i=1}^N
    \big[(Y_i+\lambda Z_i-\xi)_+ + p_N\xi - \lambda Z_i\big], \\
  f_N(\lambda)
  &\coloneqq \frac{F_N(\lambda)}{N}
    = \min_{\xi\in\R}\Gamma_N(\lambda,\xi).
  \end{aligned}
\end{equation}

\paragraph{Fitted influence and leverage}

On a sample with nonsingular $\hat Q_N\coloneqq N^{-1}\sum_i x_ix_i'$, write $\hat\beta\coloneqq\hat Q_N^{-1}N^{-1}\sum_i x_iy_i$, $\hat u_i\coloneqq y_i-x_i'\hat\beta$, $\rhat_a\coloneqq\hat Q_N^{-1}a$, and $\hat\mu_a\coloneqq a'\hat Q_N^{-1}a$.
The fitted influence score $\hat Y_i(a) = \rhat_a'x_i\hat u_i$ and normalized leverage $\hat Z_i(a) = (\rhat_a'x_i)^2/\hat\mu_a$ satisfy $\sum_i\hat Y_i = 0$ and $N^{-1}\sum_i\hat Z_i = 1$.
For $1/N\le p<1$ and $k=\lfloor pN\rfloor$, the ratio for these scores is
\begin{equation} \label{eq:dir}
  \Ddir(p) \coloneqq \max_{S \in \Set} \frac{\sum_{i \in S}\hat Y_i(a)}{\sum_{i \notin S}\hat Z_i(a)}.
\end{equation}
Let $T_{N,p}(V) \coloneqq N^{-1}\sum_{j=1}^k V_{[j]}$ and $\nu^{\max}_{N,p} \coloneqq T_{N,p}(\hat Z)$.
Here $\nu^{\max}_{N,p} < 1$ certifies positive retained directional variation for every size-$(N - k)$ sample.

\subsection{Curve computation with a numerical error bound} \label{app:curve-computation}

On the domain $\nu^{\max}_{N,p}<1$, \Cref{prop:dinkelbach} identifies $\Ddir(p)$ with the unique root of $f_N(\lambda)=T_{N,p}(\hat Y+\lambda\hat Z)-\lambda$.
Each evaluation sorts $\hat Y_i+\lambda\hat Z_i$ and sums the largest $k$ scores.
Bisection on the bracket $[T_{N,p}(\hat Y),T_{N,p}(\hat Y)/(1-\nu^{\max}_{N,p})]$ from \Cref{prop:amip} reaches tolerance $\varepsilon$ in $O(1+\log(1+H/\varepsilon))$ evaluations, where $H$ is the bracket width and $\varepsilon$ is the target error in the root.
The minimum retained leverage $1-\nu^{\max}_{N,p}$ bounds the magnitude of every affine slope from below, so $|f_N(\lambda)|\ge (1-\nu^{\max}_{N,p})|\lambda-\Ddir(p)|$.
Taking $\varepsilon=o(N^{-1/2})$ makes the root approximation error negligible for inference. 
For a stopping rule based on $|f_N(\lambda)|$, divide the residual by $1-\nu^{\max}_{N,p}$ to obtain the root error bound.
The selected set is exactly optimal if it remains top-$k$ at its own attained ratio (\Cref{prop:dinkelbach}).

\begin{lemma}[The empirical curve is nondecreasing] \label{lem:emp-curve}
For $1\le k<N-1$, if every size-$(N-k-1)$ retained sample has positive directional leverage, then $\Ddir((k+1)/N)\ge\Ddir(k/N)$.
\end{lemma}

\begin{proof}
The leverage condition also holds at count $k$ (since leverage is nonnegative), so both criteria have unique roots by \Cref{prop:dinkelbach}.
At the budget-$k$ root, the retained modified scores $W_i(\Ddir(k/N))$ sum to zero, so adding the largest of them to the excluded set leaves the budget-$(k+1)$ criterion nonnegative there.
Strict decrease then gives a weakly larger root.
\end{proof}

\subsection{The population curve} \label{app:curve-population}

For $p\in(0,1)$, write $\tau=1-p$, $k=\lfloor pN\rfloor$, and $m_Z=\E[Z]$.

\begin{assumption}[Data-generating process] \label{ass:dgp}
  $(Y_i,Z_i)$ are i.i.d.\ with common distribution $(Y,Z)$; $Z_i\ge0$ almost surely, and $\E[Y^2]<\infty$, $\E[Z^2]<\infty$.
\end{assumption}

\begin{assumption}[Denominator non-degeneracy]\label{ass:denom}
Assume $\quant{Z}(\tau)>0$.
For $Z\ge0$, this is equivalent to $\int_0^\tau\quant{Z}(u)\,du>0$ and to $\Pop(Z=0)<\tau$, implying $m_Z>0$.
\end{assumption}

Under \Cref{ass:dgp,ass:denom}, the smallest retained denominator divided by $N$ is $N^{-1}\sum_{j=k+1}^{N} Z_{[j]}$, which converges almost surely to $\int_0^\tau\quant{Z}(u)\,du>0$, so the probability that $Z_{-S}>0$ for every $S\in\Set$ tends to one.

\begin{assumption}[Positive upper-tail numerator] \label{ass:postail}
$\Tp(Y) > 0$.
\end{assumption}

For the directional pair $(Y(a),Z(a))$, \Cref{ass:denom} holds exactly when $\Pop(r_a'x=0)<\tau$.

Applying the tail dual \eqref{eq:tail-dual} to $W(\lambda)=Y+\lambda Z$ gives the population criterion
\begin{equation} \label{eq:cvar-dual}
  f(\lambda) \coloneqq \min_{\xi\in\R}\E[(W(\lambda)-\xi)_+ + p\xi - \lambda Z]
  = \Tp(W(\lambda))-\lambda m_Z.
\end{equation}

\begin{proposition}[Existence and uniqueness of the population root] \label{prop:pop-root}
For an integrable pair $(Y,Z)$ with $Z\ge0$ satisfying \Cref{ass:denom}, $f(\lambda)=\Tp(Y+\lambda Z)-\lambda m_Z$ is continuous and strictly decreasing on $\R$, with $\lim_{\lambda\to-\infty}f(\lambda)=+\infty$ and $\lim_{\lambda\to\infty}f(\lambda)=-\infty$.
Hence $f$ has a unique real root $\delta$, which is strictly positive if and only if \Cref{ass:postail} holds.
For a directional contrast, $\E[Y(a)]=0$, so the root is positive whenever $Y(a)$ is nonconstant (\Cref{lem:tail-concave}).
This root equals the fractional ratio value
\[
  \delta=\sup_{0\le d\le1,\ \E[d]=p}
    \frac{\E[Yd]}{\E[Z(1-d)]}.
\]
If, at the root, there is a cutoff $\xi$ with $\Pop(W(\delta)\ge\xi)=p$, then the supremum is attained by the region $A_p^*=\{W(\delta)\ge\xi\}$ and coincides with the supremum over measurable regions of mass $p$.
For $(Y(a),Z(a))$ with $m_Z=1$, the fractional ratio value is $\ddir$.
\end{proposition}

\begin{proof}
By \Cref{ass:denom}, $c_Z\coloneqq m_Z-\Tp(Z)=\int_0^\tau\quant{Z}(u)\,du>0$.
Subadditivity and positive homogeneity of $\Tp$ give $f(\lambda_2)\le f(\lambda_1)-(\lambda_2-\lambda_1)c_Z$ for $\lambda_2>\lambda_1$, which gives both limits at infinity.
Since $|\Tp(V)-\Tp(B)|\le\E[|V-B|]$, $f$ is $2m_Z$-Lipschitz, so it has a unique root, positive exactly when $f(0)=\Tp(Y)>0$.
For any feasible weight $d\in[0,1]$ with $\E[d]=p$, upper-tail duality gives $\E[Z(1-d)] = m_Z-\E[Zd] \ge m_Z-\Tp(Z) = c_Z>0$, and
\[
  \E[Yd]-\delta\E[Z(1-d)] =
    \E[W(\delta)d]-\delta m_Z \le \Tp(W(\delta))-\delta m_Z = f(\delta)=0,
\]
so $\E[Yd]/\E[Z(1-d)]\le\delta$.
Choosing the upper-tail weight $d_p^*=\indic{W(\delta)>\xi}+\gamma_p\indic{W(\delta)=\xi}$, where $\xi$ is a $(1-p)$-quantile of $W(\delta)$ and $\gamma_p\in[0,1]$ satisfies $\E[d_p^*]=p$, achieves equality $\E[W(\delta)d_p^*]=\Tp(W(\delta))$, so its ratio attains $\delta$.
When $\Pop(W(\delta)\ge\xi)=p$, we may take $\gamma_p=1$, giving $d_p^*=\indic{A_p^*}$ and establishing region attainment.
\end{proof}

\begin{assumption}[Population threshold regularity] \label{ass:threshold}
For every $\lambda\ge0$, $W(\lambda)=Y+\lambda Z$ has a unique minimizing cutoff $\xi(\lambda)=\quant{W(\lambda)}(\tau)$ in \eqref{eq:cvar-dual}, and $\Pop(W(\lambda)\ge\xi(\lambda))=p$.
(On compact $\lambda$-sets, a density that is positive and continuous near $\quant{W(\lambda)}(\tau)$ uniformly over the set is sufficient.)
\end{assumption}

For the fitted directional curve, \Cref{prop:consistency} establishes convergence to the fractional root under the sampling and moment conditions in \ref{C1} and \Cref{ass:denom}.
The curve central limit theorem requires cutoff regularity only near the population root (Supplement, \Cref{ass:reg}).
All top-$p$ allocations of the root score attain the same ratio, though they can leave different identifying variation when $Z$ varies among observations tied at the cutoff.

\subsection{The curve reaches the margin at the tipping fraction} \label{app:curve-tipping}

For a normalized pair with $\E[Z]=1$, put
\begin{equation} \label{eq:surface}
  f(\lambda,p) \coloneqq \Tp(Y+\lambda Z)-\lambda.
\end{equation}
For the coefficient pair in \eqref{eq:dir-pair}, $q_b=L(Y+cZ)$ with $\E[q_b]=Lc$, so positive homogeneity gives
\begin{equation} \label{eq:direct-balance}
  A_b(p) = \Tp(q_b)-\E[q_b] = L f(c,p).
\end{equation}

\begin{proposition}[Curve and support identify the same crossing] \label{prop:criterion}
  For the coefficient pair in \eqref{eq:dir-pair}, let $p\in\mathcal P_+\coloneqq\{p\in(0,1):\Tp(Z)<1\}$, $c=\vth-b>0$, and $\E[|Y|]<\infty$.
  Then
  \[
    \ddir(p)\ge c \quad\Longleftrightarrow\quad \Tp(Y+cZ)\ge c \quad\Longleftrightarrow\quad A_b(p)\ge0.
  \]
  Under \Cref{prop:tipping}, $p^\dagger\in\mathcal P_+$, $\ddir(p^\dagger)=c$, and $p^\dagger=\inf\{p\in\mathcal P_+:\ddir(p)\ge c\}$.
\end{proposition}

\begin{proof}
  On $\mathcal P_+$, $f(\cdot,p)$ decreases strictly through its unique root $\ddir(p)$ (\Cref{prop:pop-root}), so $\ddir(p)-c$ has the sign of $f(c,p)$ and hence of $A_b(p)$ by \eqref{eq:direct-balance}.
  Since $Z\ge0$ with $\E[Z]=1$, $\mathcal P_+=(0,\Pop(Z>0))$, and $Z=0$ forces $Y=0$ and $q_b=0$, so $p^\dagger<\Pop(q_b>0)\le\Pop(Z>0)$.
  Thus $p^\dagger\in\mathcal P_+$, where the first zero $A_b(p^\dagger)=0$ gives $\ddir(p^\dagger)=c$ and $p^\dagger=\inf\{p\in\mathcal P_+:\ddir(p)\ge c\}$.
\end{proof}

On the coverage event of \Cref{thm:breakdown-interval}, the tipping interval yields sign statements for $\ddir(p)-c$ on $\mathcal P_+$.
The Supplement constructs a simultaneous curve band (\Cref{thm:curve-band}) and relates the scalar and curve influence functions at the crossing (\Cref{subsec:curve-scalar-connection}).

For the fitted pair in \eqref{eq:dir} and $p\in(0,1)$, define the criterion
\begin{equation} \label{eq:fractional-contour}
  \hat f_N(\lambda,p)
  \coloneqq \min_{\xi\in\R}\left\{\frac1N\sum_i(\hat Y_i+\lambda\hat Z_i-\xi)_+ + p\xi\right\}-\lambda.
\end{equation}
For the coefficient on $w$, $\hat q_i=\hat L(\hat Y_i+\hat c\hat Z_i)$ with $N^{-1}\sum_i\hat q_i=\hat L\hat c$, so \eqref{eq:direct-estimator} gives $\hat A_b(p)=\hat L\hat f_N(\hat c,p)$ on $(0,1)$ under a common orientation and floor.
At count nodes $p=k/N$ ($1\le k<N$), $\hat f_N$ reduces to $f_N$ in \eqref{eq:Gamma-def}, so $\hat A_b(p)$ and $\Ddir(p)-\hat c$ share the same sign whenever $\nu_{N,p}^{\max}<1$.
Between count nodes ($k=\lfloor Np\rfloor$), $\hat f_N$ interpolates linearly by adding $(p-k/N)$ times the $(k+1)$-st largest modified score while $\Ddir(p)$ remains constant, so the two signs can disagree.

\subsection{Comparison with the AMIP approximation} \label{app:curve-amip}

\begin{proposition}[Relation to the first-order approximation] \label{prop:amip}
  For the directional pair $(Y(a),Z(a))$ with $\E[|Y(a)|]<\infty$ and $\Tp(Z(a))<1$,
  \[
    \Tp(Y(a)) \le \ddir \le \frac{\Tp(Y(a))}{1 - \Tp(Z(a))}.
  \]
  The lower bound is the first-order AMIP approximation, with sample analogue $T_{N,p}(\hat Y(a))=N^{-1}\sum_{j=1}^k\hat Y_{[j]}(a)$.
  The same bounds hold for the fitted pair whenever $\nu_{N,p}^{\max}=T_{N,p}(\hat Z(a))<1$.
\end{proposition}

\begin{proof}
  Since $\E[Y(a)]=0$, we have $f(0,p)=\Tp(Y(a))\ge 0$; strict decrease of $f(\cdot,p)$ under $\Tp(Z(a))<1$ (\Cref{prop:pop-root}) then gives $\ddir\ge 0$.
  With $Z(a)\ge0$ and $\ddir\ge0$, monotonicity of $\Tp$ gives $\ddir=\Tp(Y(a)+\ddir Z(a))\ge\Tp(Y(a))$, while subadditivity and positive homogeneity give $\ddir\le\Tp(Y(a))+\ddir\Tp(Z(a))$, yielding the upper bound.
  For the fitted pair, $\sum_i\hat Y_i(a)=0$ likewise implies $T_{N,p}(\hat Y(a))\ge 0$ and $\Ddir(p)\ge 0$ by strict decrease of $f_N$ under $\nu_{N,p}^{\max}<1$.
  Monotonicity, subadditivity, and positive homogeneity of $T_{N,p}$ (as a maximum over size-$k$ subsets) yield the sample bounds.
\end{proof}

For the uniform-split attaining weight $d_p^*$, put $\nu^*\coloneqq\E[Z(a)d_p^*]\le\Tp(Z(a))$ and $\Ba(p)\coloneqq 1-\nu^*>0$.
Rearranging $\E[\{Y(a)+\ddir Z(a)\}d_p^*]=\ddir$ gives
\begin{equation} \label{eq:amip-exact}
  \ddir = \frac{\Tp(Y(a))}{\Ba(p)} - \frac{\Tp(Y(a))-\E[Y(a)d_p^*]}{\Ba(p)}.
\end{equation}
The nonnegative reranking loss vanishes exactly when $d_p^*$ is also a top-$p$ weight of $Y(a)$, refining the upper bound of \Cref{prop:amip} to $\Tp(Y(a))/\Ba(p)$ (with $\ddir=\Tp(Y(a))/(1-p)$ for $Z(a)\equiv 1$).
When $\Tp(Y(a))>0$, the original upper bound is attained if and only if $d_p^*$ is simultaneously top-$p$ for both $Y(a)$ and $Z(a)$, and the bound ratio $1/\{1-\Tp(Z(a))\}$ tends to $1$ as $p\to 0$.
At count nodes with $\nu_{N,p}^{\max}<1$, \eqref{eq:amip-exact} holds identically under the empirical measure for any attaining size-$k$ set.

\section{Unrestricted-Refitting Comparisons} \label{sec:refitting-comparisons}

\begin{proposition}[Refitting difference] \label{prop:refit-balance-gap}
  For a retention weight $R \in [0,1]$ with $\E[R] > 0$, let $\E_R[\cdot] \coloneqq \E[R(\cdot)]/\E[R]$ denote expectation under the retained law.
  Suppose the retained second-moment matrix of $(w,z)$ is nonsingular, and let $\vth_R^{\mathrm{full}}$ denote the coefficient on $w$ in the unrestricted linear projection of $y$ on $(w,z)$ under $\E_R$.
  Put $H_R \coloneqq \E_R[zz']$, $L_R \coloneqq \E_R[v^2]$, and $a_R \coloneqq \E_R[zv]$.
  Then $H_R \succ 0$, $L_R > 0$, and the reprojected identifying variation $S_R \coloneqq L_R - a_R'H_R^{-1}a_R$ satisfies $S_R > 0$.
  Moreover, with $m_R \coloneqq \E_R[z\{h - \vth(R)v\}]$,
  \begin{equation} \label{eq:refit-balance-gap}
    \vth_R^{\mathrm{full}} - \vth(R) = -\frac{a_R'H_R^{-1}m_R}{S_R}.
  \end{equation}
\end{proposition}

\begin{proof}
  Because $(v,z) = (w - z'\pi, z)$ is an invertible linear transformation of $(w,z)$, its retained second-moment matrix is positive definite; hence $H_R \succ 0$, $L_R > 0$, and the Schur complement $S_R > 0$.
  Let $u_R \coloneqq h - \vth(R)v = y - \vth(R)w + z'\{\vth(R)\pi - \eta\}$.
  Since $u_R$ differs from $y$ by a linear combination of $(v,z)$ with coefficient $-\vth(R)$ on $v$, the unrestricted projection of $u_R$ on $(v,z)$ under $\E_R$ has coefficient $\vth_R^{\mathrm{full}} - \vth(R)$ on $v$.
  By the Frisch--Waugh--Lovell theorem with residualized regressor $\tilde v_R \coloneqq v - z'H_R^{-1}a_R$ (which satisfies $\E_R[\tilde v_R^2] = S_R$),
  \[
    \vth_R^{\mathrm{full}} - \vth(R)
    = \frac{\E_R[\tilde v_R u_R]}{S_R}
    = \frac{\E_R[vu_R] - a_R'H_R^{-1}\E_R[zu_R]}{S_R}
    = -\frac{a_R'H_R^{-1}m_R}{S_R},
  \]
  since $\E_R[vu_R] = 0$ by definition of $\vth(R)$.
\end{proof}

Replacing $\Pop$ with the empirical distribution applies \eqref{eq:refit-balance-gap} directly to the selected-set checks in \Cref{sec:bridge}, for both subset and fractional retention weights.
If the residualized regressor stays orthogonal to the controls after exclusion ($a_R = 0$), the two slopes agree even when the outcome adjustment shifts.
Otherwise, the gap can take either sign and can be large even with a small numerator when $S_R$ is small.
For any nonzero linear contrast $a'\beta$, an invertible reparameterization with first coordinate $a'\beta$ reduces the comparison to \eqref{eq:refit-balance-gap}.

\begin{remark}[Agreement with refitting in randomized comparisons] \label{rem:rct-equivalence}
  Let $w \in \{0,1\}$ satisfy $w \indep (y(1),y(0),X)$ with $\Pop(w = 1) = e \in (0,1)$, set $y = wy(1) + (1 - w)y(0)$, and let $z$ consist of an intercept and functions of $X$.
  For any covariate-based retention weight $R = s(X) \in [0,1]$ with $\E[R] > 0$, we have $v = w - e$ and $\E[R\,zv] = 0$, so $\vth(R) = \E_R[\tau(X)]$, where $\tau(X) \coloneqq \E[y(1) - y(0) \mid X]$.
  When the retained full design is nonsingular, \Cref{prop:refit-balance-gap} implies $\vth_R^{\mathrm{full}} = \vth(R) = \E_R[\tau(X)]$.
  Outcome- or treatment-dependent loss need not preserve this agreement.
\end{remark}

\section{Primary Empirical Specifications} \label{app:primary-specifications}

We maintain the finite-type observed-case model for Mindspark (Supplement, \Cref{app:finite-type}) and conduct deterministic sample audits for STAR and Ruggedness.
Unrestricted refits evaluate the full specification on the complement of each fixed-adjustment deletion set, without certifying global optimality over same-size subsets.

\subsection{Mindspark: frame, scoring, and population} \label{app:mindspark-details}

The lottery assigned $619$ students within $19$ center--time-slot preference strata at three centers \citep{muralidharan2019Disrupting}.
Overall endline participation is $84.7\%$ among offered students and $89.5\%$ among controls.
For the $535$ students with complete released baseline and endline math scores ($264$ offered and $271$ controls), we regress endline achievement on an intercept, lottery offer, and baseline achievement.
For Hindi, we use the same specification with students who have both baseline and endline Hindi scores ($N=537$).
Although the first two columns of Table~2 in \citet{muralidharan2019Disrupting} are labeled as including fixed effects, our regression omits stratum effects and matches the offer coefficients and standard errors reported in those columns to their displayed precision.
The offer coefficients and their standard errors are $\MSMathThetaDisplay$ ($0.0637$) for math and $0.2274$ ($0.0622$) for Hindi.

Holding the released item-response-theory scoring map and normalization fixed, finite response patterns and binary offer induce finitely many record types.
We maintain the singleton-cutoff, interior-split, and nondegeneracy conditions of \Cref{prop:finite-type-support}.
Potential records are assumed independent and identically distributed within each stratum, with lottery assignment independent of records and fixed stratum-by-offer counts.
Response may depend on a student's potential record, and inference targets the design-weighted observed-case mixture (\Cref{cor:finite-type-strata}).
Because the smallest stratum-by-offer cell has only three recruits, we use the asymptotically conservative i.i.d.\ standard error for the tipping interval.
The analysis conditions on usable scores without modeling item-parameter uncertainty or missing outcomes.
The Supplement reports equal-budget composition comparisons (\Cref{app:additional-empirical-analyses}).

\subsection{STAR: analysis frame and retained variation} \label{app:star-details}

The women's fall-grade specification in Panel~A of Table~5 in \citet{angrist2009Incentives} includes an intercept, the three offer indicators, and categorical controls for mother tongue, high-school group, November course count, last-minute studying, and both parents' education ($32$ design columns after omitting the lowest observed coded level of each).
Applying the released no-show exclusion and requiring an observed fall grade, first-year GPA, and complete controls retains $729$ women ($441$ controls, $105$ support-only, $121$ incentive-only, and $62$ combined-offer).
Fall-grade availability requires taking one-semester courses, and the observed-case projection conditions on post-assignment November course load.
Recorded grades and categorical controls induce an atomic support-score law whose population cutoff stability and sampling conditions are unverified.

On the complement of the half-effect set in \Cref{sec:star-illustration}, the refit is $\STARHalfRefit$ (below the floor of approximately $2.103$), with $88.8\%$ of the reference identifying variation retained.
Both the half-effect and sign-crossing complements retain full rank ($32$).

\paragraph{Sparse controls and retained variation}
Let $X$ be the sample design matrix, $\hat Q_N \coloneqq N^{-1}X'X$, and $j$ the row of the only woman in the base course-count category.
The vector $\gamma_0$ placing $+1$ on the intercept and $-1$ on each of the four included course indicators satisfies $X\gamma_0 = e_j$ and $a'\gamma_0 = 0$ for the combined-offer contrast $a$.
Deleting $j$ alone reduces the rank to $31$ with null space $\operatorname{span}\{\gamma_0\}$, leaving the full coefficient vector unidentified on the complement of any deletion set containing $j$.
Because $a'\gamma_0 = 0$, the contrast remains estimable after deleting $j$ alone, and row $j$ contributes zero identifying variation since $\hat v_j / \hat L = (X\hat Q_N^{-1}a)_j = N\gamma_0'a = 0$.
Under fixed adjustments, every subset of up to $145$ deletions ($145/729$ of the sample) retains more than $9.067\%$ of the full-sample identifying variation, including sets with singular complements.
The Supplement gives conditions under which a zero-index atom lies below the active population cutoff (\Cref{prop:zero-index-atom}).

\subsection{Ruggedness: finite-share comparison} \label{app:ruggedness-specification}

Following Table~1 of \citet{nunn2012Ruggedness}, we regress log real GDP per capita in 2000 on ruggedness, an Africa indicator, and their interaction.
The controls include an intercept, diamond production, the shares of land with fertile soil and tropical climate, distance to the coast, and interactions of these four variables with the Africa indicator.
Among the $170$ complete-case countries, the Africa differential slope is $0.3205$, and the audit uses the sign floor $b=0$.
Refitting after deleting the $10$ countries selected under fixed adjustments yields an interaction coefficient of $-0.0684$.
At every evaluated budget through $51$ countries ($51/170$), every subset retains positive identifying variation under fixed adjustments and the selected-set refits remain nonsingular.

\section{Calibration Methods} \label{app:calibration-methods}

These simulations evaluate finite-sample coverage and reporting rates under the specified sampling laws.
All primary intervals use direct-support inversion (\Cref{app:direct-inference,app:grid-implementation}), without multiplier simulation or a fitted-cutoff Wald step.
The Supplement (\Cref{app:calibration-designs}) details the application-based data-generating processes and numerical guards.

\subsection{Primary scalar experiment} \label{app:scalar-validation}

The primary experiment has $22$ law--sample-size cells with $12{,}000$ independent draws each: five laws each for Mindspark math ($N=535$) and Hindi ($N=537$), six for STAR ($N=729$), and two synthetic laws at $N\in\{200,800,3200\}$.
The $16$ application-based cells each evaluate a sign and a half-effect conclusion ($32$ evaluations), and each synthetic cell evaluates one fixed floor $b=1$, giving $38$ evaluations overall.
The reporting ranges are $[0.005,0.20]$ for Mindspark, $[0.005,0.10]$ for STAR, and $[0.02,0.20]$ for the synthetic laws.

Mindspark and STAR laws resample analysis-sample design rows and vary the conditional outcome distribution (one STAR law also reweights design rows).
Their rounded and discrete-residual variants serve as finite-support stress tests with fractional cutoff splitting rather than validations of atomless-crossing inference.
Even with continuous conditional outcomes, a vanishing residualized regressor creates an atom at zero score; accordingly, these designs do not establish cutoff regularity for recorded STAR grades.

The synthetic populations regress $y$ on $w=T$ with controls $z=(1,C)'$ (equivalently, $x=(1,T,C)'$ and contrast $a=(0,1,0)'$).
Ordering the four covariate cells as $(T,C)=(0,0),(0,1),(1,0),(1,1)$, the cell probabilities, conditional means, and conditional scales are
\[
  (0.30,0.35,0.10,0.25), \qquad (0,0.2,0.9,2.3), \qquad (0.5,1.2,0.8,1.5).
\]
Outcomes equal the cell mean plus the cell scale times independent standard-normal or unstandardized Student-$t_3$ noise.

\paragraph{Targets and interval computation}

For laws with continuous outcomes, we compute population curves and crossings by numerically solving equations based on model-implied conditional tail masses and first moments.
For finite-support laws, we sort the exact scores with their probabilities and split cutoff mass fractionally.

In each sample, we evaluate the padded count grid $k/N$ for $k=\lfloor N\underline p\rfloor,\dots,\lceil N\overline p\rceil$.
At each node we compute the fractional support balance and the centered empirical second moment (divisor $N$) of the complete fitted influence given in~\eqref{eq:plug-in-variance}, including the floor-estimation term for proportional floors.
Grid-cell inversion with critical value $z_{0.975}$ targets the clipped crossing $p^\dagger_{\fP}$.
No interval is reported if the estimated coefficient fails the orientation check ($\hat\vth \le 0$ in the applications; $\hat\vth \le 1$ in the synthetic laws) or if a model-fit, positive-standard-error, or retained-variation check fails.

\paragraph{Reporting failures and Monte Carlo uncertainty}

Across all $264{,}000$ draws, $567$ failed the orientation check and produced no interval: $1$ of $60{,}000$ in Mindspark math, $13$ of $60{,}000$ in Hindi, $377$ of $72{,}000$ in STAR (concentrated in the two nonlinear heteroskedastic laws at rates of $1.23\%$ and $1.48\%$), and $176$ of $72{,}000$ in the synthetic laws ($174$ under Student-$t_3$ noise at $N=200$).
Each omitted draw counts as noncoverage for every conclusion it evaluates, yielding $958$ non-reported conclusion evaluations ($2 \times 391 + 176$).

Simultaneous exact binomial confidence intervals across the $38$ evaluations allocate $0.05/76$ to each tail and compare lower bounds against a $0.94$ benchmark.
A separate $100{,}000$-replication small-$N$ Student-$t_3$ confirmation uses $0.025$ per tail outside that simultaneous family, and additional stress tests for boundary crossings and small positive margins appear in the Supplement (\Cref{app:scalar-additional}).

\section{Finite-Sample Limits and Cutoff Atoms} \label{app:finite-sample-limits}

Pointwise asymptotic validity does not yield uniformly informative finite-sample intervals over an unrestricted finite-variance class.

\begin{proposition}[No uniform finite-sample localization] \label{prop:no-uniform-localization}
  Consider the intercept-only projection with floor $b=0$ and reporting range $[0,0.20]$, and let $P = \operatorname{Unif}[1/2,3/2]$.
  For any $N\ge 1$ and $0<\alpha<1/2$, any interval $I_N$ covering the clipped tipping fraction with probability at least $1-\alpha$ under every positive-mean, finite-variance law satisfies
  \[
    \E_{P^{\otimes N}}[\operatorname{width}(I_N)] \ge (0.20 - p_0)(1 - 2\alpha),
  \]
  where $p_0 = 3/2 - \sqrt{9/4 - 0.02} \approx 0.00668$.
\end{proposition}

\begin{proof}
  Under $P$, $q_0 = y > 0$ almost surely, so $p^\dagger(P) = +\infty$ and the clipped target is $0.20$.
  Fix $\mu = 0.01$ and, for small $\varepsilon \in (0, 1-\mu)$, set
  \[
    P_\varepsilon = (1-\varepsilon)P + \varepsilon\,\delta_{-M_\varepsilon}, \qquad
    M_\varepsilon = \frac{1-\varepsilon-\mu}{\varepsilon}.
  \]
  Then $\E_{P_\varepsilon}[y] = \mu > 0$ and $\Var_{P_\varepsilon}(y) < \infty$.
  For $p \le 1-\varepsilon$, the upper $p$-tail lies in $[1/2, 3/2]$, so $\Tp(y) = p\bigl(\frac{3}{2} - \frac{p}{2(1-\varepsilon)}\bigr)$.
  Equating $\Tp(y)$ to the net support $\mu$ gives the crossing $p(\varepsilon)$ as the smaller root, which satisfies $p(\varepsilon) \to p_0 < 0.20$ as $\varepsilon \downarrow 0$.

  Because $P$ and $\delta_{-M_\varepsilon}$ are mutually singular, $\operatorname{TV}(P^{\otimes N}, P_\varepsilon^{\otimes N}) \le N\varepsilon$.
  Hence
  \begin{align*}
    \Prob_{P^{\otimes N}}\bigl(\{0.20, p(\varepsilon)\} \subset I_N\bigr)
    &\ge \Prob_{P^{\otimes N}}(0.20 \in I_N) + \Prob_{P^{\otimes N}}\bigl(p(\varepsilon) \in I_N\bigr) - 1 \\
    &\ge (1-\alpha) + \bigl(\Prob_{P_\varepsilon^{\otimes N}}(p(\varepsilon) \in I_N) - N\varepsilon\bigr) - 1
     \ge 1 - 2\alpha - N\varepsilon.
  \end{align*}
  On this event, $\operatorname{width}(I_N) \ge 0.20 - p(\varepsilon)$, so $\E_{P^{\otimes N}}[\operatorname{width}(I_N)] \ge (0.20 - p(\varepsilon))(1 - 2\alpha - N\varepsilon)$.
  Letting $\varepsilon \downarrow 0$ at fixed $N$ yields the bound.
  Replacing $\delta_{-M_\varepsilon}$ by any smooth symmetric density on $[-M_\varepsilon - 1, -M_\varepsilon + 1]$ preserves the mean, crossing, and total-variation bound for small $\varepsilon$.
\end{proof}

In this intercept-only setting, the lower bound concerns the unrestricted positive-mean, finite-variance class, which includes the all-positive baseline $P$.
Known outcome or support bounds, or a uniform tail envelope, rule out such perturbations; a range estimated from the sample does not.
Uniform asymptotic coverage over a regular class with explicit higher-moment bounds is established in the Supplement (\Cref{prop:uniform-tipping}).

\paragraph{Cutoff atoms and design limits}

Under \Cref{ass:scalar-support}, atomless-crossing inference requires a unique minimizing cutoff and positive variance of $\varphi_A$, without assuming positive score density or a cutoff-estimation rate.
For discrete data, \Cref{prop:finite-type-support} in the Supplement handles an interior split of a single cutoff type (with fixed-count stratification in \Cref{cor:finite-type-strata}), while pointwise and uniform sensitivity-curve inference requires stronger cutoff regularity (\Cref{ass:reg,ass:unif-p}).
When a crossing splits a cutoff atom and tied records respond differently to fitting, the first-order limit can be nonlinear.
Standard Gaussian and ordinary bootstrap inference then need separate justification.
Adding random noise to break ties alters the score distribution and can shift $p^\dagger$.
Finally, dependent sampling and generated outcomes (such as estimated item-response scores) require separate first-stage and variance arguments rather than a different bootstrap or larger critical value.

\clearpage
\addsec{Supplement}

We begin with Mindspark tipping inference under the maintained finite-type model and independent sampling within strata with fixed assignment counts.
The next two sections develop sensitivity-curve inference and give its proofs, including the connection to tipping inference.
The remaining sections give sufficient conditions and population examples, calibration designs and evidence, and additional sample analyses for Mindspark and the college STAR experiment.
The main paper's appendix gives curve computation, the scalar tipping proofs, the linear-contrast profile, the curve--tipping equivalence and AMIP bounds, empirical specifications, primary scalar calibration methods, and finite-sample limitations.
References to results outside the Supplement refer to the main paper.

\renewcommand{\theproposition}{S\arabic{proposition}}
\renewcommand{\thecorollary}{S\arabic{corollary}}
\renewcommand{\theassumption}{S\arabic{assumption}}
\renewcommand{\thetheorem}{S\arabic{theorem}}
\renewcommand{\thelemma}{S\arabic{lemma}}
\renewcommand{\theremark}{S\arabic{remark}}
\renewcommand{\thedefinition}{S\arabic{definition}}
\renewcommand{\thecondition}{SN\arabic{condition}}
\renewcommand{\theequation}{S\arabic{equation}}
\renewcommand{\thefigure}{S\arabic{figure}}
\renewcommand{\thetable}{S\arabic{table}}
\setcounter{proposition}{0}
\def\theHproposition{supplement.\arabic{proposition}}
\setcounter{corollary}{0}
\def\theHcorollary{supplement.\arabic{corollary}}
\setcounter{assumption}{0}
\def\theHassumption{supplement.\arabic{assumption}}
\setcounter{theorem}{0}
\def\theHtheorem{supplement.\arabic{theorem}}
\setcounter{lemma}{0}
\def\theHlemma{supplement.\arabic{lemma}}
\setcounter{remark}{0}
\def\theHremark{supplement.\arabic{remark}}
\setcounter{definition}{0}
\def\theHdefinition{supplement.\arabic{definition}}
\setcounter{condition}{0}
\def\theHcondition{supplement.\arabic{condition}}
\setcounter{equation}{0}
\def\theHequation{supplement.\arabic{equation}}
\setcounter{figure}{0}
\def\theHfigure{supplement.\arabic{figure}}
\setcounter{table}{0}
\def\theHtable{supplement.\arabic{table}}
\setcounter{section}{0}
\def\theHsection{supplement.\arabic{section}}
\renewcommand{\thesection}{S\arabic{section}}
\section{Tipping with Discrete Records and Stratification} \label{app:finite-type}

In the Mindspark application (\Cref{sec:mindspark-illustration}), holding the released scoring map fixed gives an observed-case population with finitely many record types (\Cref{app:mindspark-details}).
We maintain that tipping splits the mass of a single type at the cutoff, rather than approximating the scores by a continuous distribution.
\Cref{cor:finite-type-strata} then shows that the i.i.d.\ variance is asymptotically conservative under fixed-count stratification.

\begin{proposition}[Singleton cutoff] \label{prop:finite-type-support}
  Let $\Pop$ assign positive probabilities $\lambda_j$ to finitely many distinct records $o_j=(y_j,w_j,z_j)$.
  Suppose $Q_z$ is nonsingular, $L>0$, $c=\vth-b>0$, and $\Pop(q_b<0)>0$, under ordinary least squares (OLS) adjustments with a fixed floor or a proportional floor $b=\kappa\vth$, $0\le\kappa<1$.
  Write $q_j=q_b(o_j)$ and $m=\sum_j\lambda_jq_j$.
  Assume a unique type $j_*$ has score $\xi_*=q_{j_*}>0$ distinct from all other $q_j$ and, with $H=\{j:q_j>\xi_*\}$,
  \[
    \sum_{j\in H} \lambda_j q_j < m < \sum_{j\in H} \lambda_jq_j + \lambda_{j_*}\xi_*.
  \]
  Hence $p^\dagger=\sum_{j\in H}\lambda_j+\rho$ with $0<\rho<\lambda_{j_*}$.
  Set $d_{p^\dagger}^*=1$ on $H$, $\rho/\lambda_{j_*}$ on $j_*$, and $0$ elsewhere in the loadings of \Cref{app:support-expansion}, and suppose the resulting complete influence $\varphi_A$ in \eqref{eq:support-influence-decomposition} has positive variance.
  Under i.i.d.\ sampling, the unclipped fractional estimator satisfies
  \[
    \sqrt N(\widehat p^\dagger-p^\dagger) =
      \frac1{\sqrt N}\sum_{i=1}^N\psi(O_i)+o_p(1), \qquad
      \psi=-\varphi_A/\xi_*.
  \]
  The plug-in estimator is consistent for the variance of the support-balance influence function $\varphi_A$.
  The same root-$N$ expansion holds for the unclipped count share $k^\dagger/N$.
  Before applying diagnostic checks under which no interval is reported, the grid-cell interval covers the clipped crossing asymptotically with probability at least $1-\alpha$.
\end{proposition}

\begin{proof}
  The reference projections, floor, and support scores are smooth in the type frequencies $\lambda'$.
  The strict inequalities locally preserve $H$, the singleton cutoff $j_*$, and the interior split, yielding
  \[
    p^\dagger(\lambda') = \sum_{j\in H}\lambda_j' +
      \frac{m(\lambda') - \sum_{j\in H}\lambda_j'q_j(\lambda')}{q_{j_*}(\lambda')}.
  \]
  Near $(p^\dagger,\lambda)$, the balance is smooth in $\lambda'$ and affine in $p$ with slope $q_{j_*}(\lambda')$, equal to $\xi_*$ at the reference law.
  Its $\lambda'$-derivative at $p^\dagger$ gives the centered known-score term $\ell_{\xi_*}(q_b)-\E[\ell_{\xi_*}(q_b)]$, where $\ell_{\xi_*}(q)=(q-\xi_*)_+-q$, plus $\E[(d_{p^\dagger}^*-1)\partial_\nu q_b]'\varphi_\nu$, where $\nu=(\eta,\pi,b)$ and $\varphi_\nu$ is the joint OLS influence.
  Projection orthogonality reduces the latter to the loadings of \Cref{app:direct-inference}.
  Expanding at nearby $p$ leaves a remainder $O(\norm{\Delta}^2+|p-p^\dagger|\norm{\Delta})$ for $\Delta=\lambda'-\lambda$, so the balance expansion holds uniformly on shrinking neighborhoods of $p^\dagger$.
  The multinomial delta method proves the linear expansion, and $0\le k^\dagger/N-\widehat p^\dagger<1/N$ transfers it to $k^\dagger/N$.
  Local stability of $j_*$ and uniform convergence of the split fraction give consistent loadings and complete variance.
  Coverage follows from \Cref{cor:grid-sign-inversion} for crossings in the reporting range, including its endpoints.
  For exterior crossings, consistency and the strictly signed boundary balance suffice.
\end{proof}

\paragraph{Fixed-count stratification}
Suppose $M$ students have independent potential records, identically distributed within finitely many strata $s$, where $y(t)$ and $R(t)$ are the potential outcome and usable-assessment indicator under offer $t\in\{0,1\}$ (allowing $R(t)$ to depend arbitrarily on the student's potential record).
Assignment is independent of potential records with fixed stratum-by-offer counts $M_{st}=Mr_{st}+O(1)$, where $r_{st}>0$ and $\sum_{s,t}r_{st}=1$.
For $\omega=\sum_{s,t}r_{st}\E_s[R(t)]>0$, define the observed-case target law by
\[
  \Pop_{\mathrm{obs}}(B) = \frac1\omega \sum_{s,t}r_{st}
    \E_s\!\left[R(t)\indic{(y(t),t,z)\in B}\right].
\]

\begin{corollary}[Conservative i.i.d.\ variance] \label{cor:finite-type-strata}
  Suppose $\Pop_{\mathrm{obs}}$ satisfies \Cref{prop:finite-type-support} with crossing influence $\psi$.
  With $N_{\mathrm{obs}}=\sum_iR_i$ and $\mu_{st}=\E_s[R(t)\psi(y(t),t,z)]$,
  \[
    \sqrt{N_{\mathrm{obs}}}(\widehat p^\dagger-p^\dagger)\ \dlim\ \Normal(0,V_{\mathrm{strat}}), \qquad
      V_{\mathrm{strat}} = \frac1\omega \sum_{s,t}r_{st} \Var_s\{R(t)\psi\},
  \]
  and
  \[
    V_{\mathrm{iid}}=\E_{\Pop_{\mathrm{obs}}}[\psi^2] =
      V_{\mathrm{strat}} + \frac1\omega \sum_{s,t}r_{st}\mu_{st}^2 \ge V_{\mathrm{strat}}.
  \]
  Before applying diagnostic checks under which no interval is reported, the grid-cell interval using i.i.d.\ complete-influence standard errors has asymptotic coverage at least $1-\alpha$ for the clipped crossing of $\Pop_{\mathrm{obs}}$.
\end{corollary}

\begin{proof}
  Empirical type proportions converge to those of $\Pop_{\mathrm{obs}}$ at rate $O_p(M^{-1/2})$, so the same smooth finite-dimensional map gives $\widehat p^\dagger-p^\dagger=N_{\mathrm{obs}}^{-1}\sum_iR_i\psi(O_i)+o_p(M^{-1/2})$.
  Conditional on assignment, the summands are independent and bounded, with total mean $\sum_{s,t}M_{st}\mu_{st}=O(1)$ (as $\sum_{s,t}r_{st}\mu_{st}=0$), and variance $M\sum_{s,t}r_{st}\Var_s(R(t)\psi)+O(1)$.
  The central limit theorem (CLT) and $N_{\mathrm{obs}}/M\to\omega$ yield the limit; expanding cell second moments gives the variance identity.
  For crossings in the reporting range, including its endpoints, the mesh $1/N_{\mathrm{obs}}=o_p(1)$ places the tested endpoints of the crossing cell in a shrinking neighborhood of $p^\dagger$ with probability tending to one.
  Uniform expansion and variance consistency give a centered, i.i.d.-studentized limit there with variance $V_{\mathrm{strat}}/V_{\mathrm{iid}}\le1$ (degenerate at zero if $V_{\mathrm{strat}}=0$).
  Since the population balance has the required sign at both realized endpoints, the union bound of \Cref{cor:grid-sign-inversion} applies without conditioning on the grid.
  Exterior crossings follow as in \Cref{prop:finite-type-support}.
\end{proof}

These are pointwise, fixed-type asymptotics under maintained population conditions, and they are not verified by an empirical cutoff and interior split.
Coverage for an implementation with diagnostic checks additionally requires the probability that no interval is reported to tend to zero.
The stratified model targets the design-weighted observed-case mixture with the scoring map held fixed.

\section{Inference for the Sensitivity Curve} \label{app:curve-inference}

Use a pointwise interval for worst-case movement at a prespecified loss budget, and a simultaneous band if the budget may be chosen after inspecting the curve.
To assess a regression conclusion, compare movement with its margin and account for their joint uncertainty.
For the sensitivity curves characterized in \Cref{sec:theory}, \Cref{thm:contour,cor:contour-roots,cor:coverage} give the pointwise expansion and interval, while \Cref{thm:fclt,thm:curve-band} develop simultaneous inference.
Proofs are in \Cref{app:curve-inference-proofs}, and sufficient conditions verifying curve regularity are in \Cref{app:primitive-verifications}.

\subsection{Setup and pointwise assumptions}

For $y=x'\beta+u$ and fixed $a\ne0$, recall $Q=\E[xx']$, $r_a=Q^{-1}a$, and $\mu_a=a'r_a$ from \Cref{sec:theory}.
Use $Y(a)=(r_a'x)u$ and $Z(a)=(r_a'x)^2/\mu_a$ from \eqref{eq:contrast-dir-pair}, with $\E[Z(a)]=1$.
At budget $p\in(0,1)$, write $\tau=1-p$, suppressing $p$ where clear, and define
\begin{equation} \label{eq:active}
  W^*_a \coloneqq Y(a)+\ddir(p)\,Z(a), \qquad
  \xia \coloneqq \quant{W^*_a}(1-p), \qquad
  A^*\coloneqq\{W^*_a\ge\xia\}.
\end{equation}
The deleted/retained identifying variation and known-input score are
\begin{align}
  \nu_{a,Z}^* &\coloneqq \E[Z(a)\indic{A^*}], \notag \\
  \Ba &\coloneqq 1-\nu_{a,Z}^* = \E[Z(a)\indic{A^{*,c}}], \label{eq:const} \\
  \psi_a^* &\coloneqq (W_a^*-\xia)_+ + p\,\xia-\ddir(p)\,Z(a). \notag
\end{align}
For the selected moments $m_a\coloneqq\E[x(r_a'x)\indic{A^*}]$ and $m_{a,u}\coloneqq\E[xu\indic{A^*}]$, set $\dsc=\ddir(p)/\mu_a$ and define the direction coefficient
\begin{equation} \label{eq:g}
  \gradient\coloneqq\dsc\,a+\frac{1}{\Ba}\left[m_{a,u}+2\dsc(m_a-a)\right], \qquad
  \zeta_a\coloneqq Q^{-1}\gradient.
\end{equation}
Subscript $i$ denotes score evaluation at $O_i=(x_i,y_i)$; accounting for fitted residuals and direction gives
\begin{equation} \label{eq:Psi}
  \Psi_{a,i}(p)=\underbrace{\psi^*_{a,i}(p)}_{\text{tail fluctuation}}
  -\underbrace{m_a(p)'Q^{-1}x_iu_i}_{\text{residual estimation}}
  -\underbrace{\Ba(p)(r_a'x_i)(\zeta_a(p)'x_i)}_{\text{direction estimation}}.
\end{equation}

\Cref{thm:design-if} derives the direction-estimation term, and \Cref{cor:adaptive} gives conditions under which it vanishes.

Unlike the scalar interval in \Cref{thm:breakdown-interval}, the curve interval uses local cutoff density bounds.
\begin{assumption}[Pointwise CLT regularity] \label{ass:reg}
In addition to \Cref{ass:dgp,ass:denom}, impose conditions \ref{C1}--\ref{C4} below.
For a directional contrast, \Cref{ass:postail} follows from $\E[Y(a)]=0$ whenever $Y(a)$ is nonconstant (\Cref{lem:tail-concave}).
\begin{enumerate}[label=\textup{(C\arabic*)},ref=\textup{C\arabic*}]
  \item\label{C1} \textbf{Design and score envelope.}
     The full regression records $O_i=(x_i,y_i)$ are i.i.d.\ draws from $\Pop$.
    The regression setup in \Cref{sec:theory} holds with $a\neq0$ fixed, $0<\E[u^2]<\infty$, $\E[\norm{x}^2u^2]<\infty$, and $\E[\norm{x}^4]<\infty$.
  \item\label{C2} \textbf{Quantile regularity.}
    The score $W=Y+\delta Z$ is absolutely continuous on a neighborhood of $\xi=\quant{W}(\tau)$, with a density $f_W$ that is continuous and positive at $\xi$; in the directional case, the same local condition holds for $W(\lambda)$ at $\xi(\lambda) = \quant{W(\lambda)}(\tau)$ for $\lambda$ near $\ddir$, ensuring uniqueness of the cutoff and exact upper-tail mass $\Pop\{W(\lambda)\ge\xi(\lambda)\}=p$ there.
    Proofs use the implied two-sided local mass bounds: $(\xi-t,\xi]$ and $(\xi,\xi+t]$ each have probability between positive constant multiples of small $t>0$.
  \item\label{C3} \textbf{Nonzero denominator slope.}
    With $\nu_p^Z\coloneqq\E[Z\indic{W\ge\xi}]$, the denominator slope satisfies $B\coloneqq m_Z-\nu_p^Z=\E[Z\indic{W<\xi}]>0$ (directionally $\Ba>0$).
  \item\label{C4} \textbf{Non-degenerate influence variance.}
    $\Var(\Psi_a)>0$.
\end{enumerate}
\end{assumption}

The expansions use \ref{C1}--\ref{C3}, and nondegenerate pointwise inference also uses \ref{C4}.
The fractional root exists without global \Cref{ass:threshold} (\Cref{prop:pop-root}); \ref{C2} ensures mass-$p$ tail attainment at the root, with sufficient conditions in \Cref{app:primitive-verifications}.

\subsection{Pointwise expansion and confidence interval}

\begin{theorem}[Expansion of the fitted criterion] \label{thm:contour}
Under \Cref{ass:reg} at a fixed $p$,
\[
  \sqrt N\{\hat f_N(\ddir(p),p)-f(\ddir(p),p)\}
    = \frac1{\sqrt N}\sum_i\Psi_{a,i}(p)+o_p(1),
\]
where $\hat f_N$ is the fractional criterion in \eqref{eq:fractional-contour} and $f$ is its population counterpart in \eqref{eq:surface}.
\end{theorem}

\begin{corollary}[Expansion of the fitted curve] \label{cor:contour-roots}
Under the same conditions,
\[
  \sqrt N\{\Ddir(p)-\ddir(p)\}
  =\frac1{\Ba(p)\sqrt N}\sum_i\Psi_{a,i}(p)+o_p(1),
  \qquad \omega_a^2(p)=\frac{\Var\{\Psi_a(p)\}}{\Ba(p)^2}.
\]
The limit is $\Normal(0,\omega_a^2(p))$.
\end{corollary}

Dividing the criterion error at the population root by $\Ba(p)$ gives the first-order error in the estimated curve.
To estimate its standard error, use the OLS quantities $\hat Q_N,\rhat_a,\hat\mu_a,\hat u_i$ from \Cref{sec:theory}.
For $k=\lfloor Np\rfloor$ and $p_N=k/N$, let $S^*$ be the top-$k$ set of $\hat W_i^*=\hat Y_i(a)+\Ddir(p)\hat Z_i(a)$, breaking ties by index, with cutoff $\hat\xi_a(p)=\hat W^*_{[k]}$; it attains \eqref{eq:dir} by \Cref{prop:dinkelbach}.
Set $\hat t_{a,i}=\rhat_a'x_i$, $\hat\dsc=\Ddir(p)/\hat\mu_a$, and $\hat\Ba=N^{-1}\sum_{i\notin S^*}\hat Z_i(a)$.
Set $\hat m_a=N^{-1}\sum_{i\in S^*}x_i\hat t_{a,i}$ and $\hat m_{a,u}=N^{-1}\sum_{i\in S^*}x_i\hat u_i$, and hence
\begin{equation} \label{eq:ghat}
  \hat\gradient = \hat\dsc\,a+\hat\Ba^{-1}\big[\hat m_{a,u}+2\hat\dsc(\hat m_a-a)\big], \qquad
  \hat\zeta_a = \hat Q_N^{-1}\hat\gradient.
\end{equation}
The fitted influence score is
\begin{equation} \label{eq:psihat-mv}
  \hat\Psi_{a,i} = (\hat W_i^*-\hat\xi_a)_+ + p_N\hat\xi_a-\Ddir(p)\hat Z_i(a)
  -(x_i'\hat Q_N^{-1}\hat m_a)\hat u_i-\hat\Ba\,\hat t_{a,i}(\hat\zeta_a'x_i).
\end{equation}
The estimated standard error (SE) is
\begin{equation} \label{eq:se}
  \widehat{\mathrm{SE}}(\Ddir(p))
  =\{N^{-1}\hat\Ba(p)^{-2}\widehat{\Var}(\hat\Psi_a(p))\}^{1/2},
\end{equation}
where $\widehat{\Var}$ is the centered empirical second moment with divisor $N$.
Using $p$ instead of $p_N$ in the scores adds a common offset and leaves this variance unchanged.

\begin{corollary}[Pointwise confidence interval] \label{cor:coverage}
Under \Cref{ass:reg} at a prespecified budget $p$, the Wald confidence interval (CI)
\[
  \mathrm{CI}_{1-\alpha}=\big[\Ddir(p)\pm z_{1-\alpha/2}\,\widehat{\mathrm{SE}}(\Ddir(p))\big]
\]
has asymptotic coverage $1-\alpha$ for $\ddir(p)$.
\end{corollary}

\Cref{prop:se} establishes consistency of the standard error in \eqref{eq:se}.

\subsection{Estimated margins, orientation, and gap inference} \label{app:estimated-margins}

A fixed floor still leaves an estimated margin (\Cref{sec:setup}).
\begin{assumption}[Asymptotically linear margin] \label{ass:margin-al}
  For a population margin $c > 0$ and independent and identically distributed (i.i.d.) observations $O_i = (x_i,y_i)$, $\hat c$ admits an influence function $\varphi_c$ with $\E[\varphi_c] = 0$ and $\E[\varphi_c^2] < \infty$, satisfying
    \begin{equation} \label{eq:c-al}
    \begin{gathered}
      \sqrt N(\hat c-c)
      = \frac1{\sqrt N}\sum_i\varphi_c(O_i)+o_p(1),\\
      \frac1N\sum_i
      \{\hat\varphi_{c,i}-\varphi_c(O_i)\}^2=o_p(1).
    \end{gathered}
  \end{equation}
\end{assumption}

\paragraph{Contrast margins and empirical orientation}
For a prespecified contrast $a_0'\beta$ and fixed coefficient floor $b\ne a_0'\beta$, let $\iota=\operatorname{sign}(a_0'\beta-b)$ orient the adverse direction as $a=\iota a_0$.
This convention audits a conclusion that the contrast lies above $b$ when $\iota=1$ and below $b$ when $\iota=-1$. 
The margin, estimate, and influence are
\[
  c(\Pop) = |a_0'\beta-b|, \qquad
  \hat c = |a_0'\hat\beta-b|, \qquad
  \varphi_c(x,y) = (r_a'x)u.
\]
Empirically use $\hat\iota=\operatorname{sign}(a_0'\hat\beta-b)$, $\hat a=\hat\iota a_0$, and $\hat\varphi_{c,i}=(\rhat_{\hat a}'x_i)\hat u_i$, evaluating the curve and scores in direction $\hat a$.
When $c(\Pop)>0$, the estimated orientation agrees with the population orientation with probability tending to one, so the pointwise and uniform results each carry over to estimated orientation.
At $a_0'\beta=b$, $|\cdot|$ is nondifferentiable and the estimated sign need not stabilize.
For the proportional floor $b=\kappa a_0'\beta$, with $0\le\kappa<1$ and $a_0'\beta>0$, the adverse direction is $a=a_0$ and the margin is $c=(1-\kappa)a_0'\beta$.
The floor and margin influences are $\varphi_b=\kappa(r_a'x)u$ and $\varphi_c=(1-\kappa)(r_a'x)u$, with empirical substitution for \eqref{eq:c-al} ($\kappa=1/2$ for half-effect, $\kappa=0$ for sign preservation).

\paragraph{Pointwise gap interval}
Estimate $g(p)=\ddir(p)-c$ by $\hat g(p)=\Ddir(p)-\hat c$, using paired scores:
\begin{equation} \label{eq:gap-score}
  \begin{aligned}
    \varphi_{g,i}(p) &= \frac{\Psi_{a,i}(p)}{\Ba(p)}-\varphi_c(O_i),
    &\qquad \hat\varphi_{g,i}(p) &= \frac{\hat\Psi_{a,i}(p)}{\hat\Ba(p)}-\hat\varphi_{c,i},
  \end{aligned}
\end{equation}
where both margin scores are zero if the margin is known.
Let $\sigma_g^2(p)=\Var(\varphi_g(p))$ and $\hat\sigma_g^2(p)=\widehat{\Var}(\hat\varphi_g(p))$.
Under \Cref{ass:reg,ass:margin-al} at a prespecified $p$ with $\sigma_g^2(p)>0$, the Wald interval with asymptotic coverage $1-\alpha$ is
\[
  \big[\hat g(p)\pm z_{1-\alpha/2}\hat\sigma_g(p)/\sqrt N\big].
\]

\subsection{Simultaneous bands and implementation} \label{app:functional}

Take $\fP=[\underline p,\overline p]\subset(0,1)$ compact.
\begin{assumption}[Uniform regularity in $p$] \label{ass:unif-p}
\Cref{ass:reg} holds at every $p\in\fP$, together with conditions~\ref{U1}--\ref{U2} below.
\begin{enumerate}[label=\textup{(U\arabic*)},ref=\textup{U\arabic*}]
  \item\label{U1} \textbf{Uniform quantile regularity.}
    There exist an open neighborhood $\gU_0\subset\R\times(0,1)$ of the root path $\{(\ddir(p),p):p\in\fP\}$ and constants $\eta_0>0$ and $0<c_f\le C_f<\infty$ such that for every $(\lambda,p)\in\gU_0$, the score $W(\lambda)=Y(a)+\lambda Z(a)$ has a continuous density with values in $[c_f,C_f]$ on $(\xi(\lambda,p)-\eta_0,\xi(\lambda,p)+\eta_0)$, where $\xi(\lambda,p)$ is its $(1-p)$-quantile.
    Consequently, for all sufficiently small $t>0$,
    \[
      \sup_{(\lambda,p)\in\gU_0}\Pop\bigl(|W(\lambda)-\xi(\lambda,p)|\le t\bigr)\le 2C_f t.
    \]
  \item\label{U2} \textbf{Uniformly nonzero slope and variance.}
    \[
      \inf_{p\in\fP}\Ba(p)>0,\qquad \inf_{p\in\fP}\Var(\Psi_a(p))>0.
    \]
\end{enumerate}
\end{assumption}

\begin{lemma}[The sensitivity curve] \label{lem:curve}
Under \Cref{ass:unif-p}, the map $p\mapsto\ddir(p)$ is continuous and strictly increasing on $\fP$.
On the interior of $\fP$ it is continuously differentiable, with
\begin{equation} \label{eq:curve-slope}
  \partial_p\ddir(p)=\frac{\xi_a(p)}{\Ba(p)}.
\end{equation}
\end{lemma}
Consequently, the cutoff and coefficient paths $\xia,m_a,m_{a,u},\Ba,\zeta_a$ are continuous on $\fP$.

\begin{theorem}[Functional central limit theorem] \label{thm:fclt}
Under \Cref{ass:unif-p}, the expansions in \Cref{thm:contour,cor:contour-roots} hold uniformly over $p\in\fP$.
In $\ell^\infty(\fP)$, the process $\sqrt N(\Ddir-\ddir)$ converges weakly to a tight mean-zero Gaussian process $\GG$ with almost surely uniformly continuous paths and covariance kernel
\begin{equation} \label{eq:kernel}
  K(p,q) = \frac{\E[\Psi_a(p)\Psi_a(q)]}{\Ba(p)\Ba(q)}, \qquad
  K(p,p) = \omega_a^2(p).
\end{equation}
\end{theorem}

\subsubsection{Band implementation with paired scores} \label{app:gap-band-implementation}

Using independent standard-normal multipliers $e_i$, independent of the data and shared by the curve and margin across all $p\in\fP$, form
\[
  \hat{\GG}_{g,N}^*(p) =
    \frac1{\sqrt N}\sum_{i=1}^N e_i\{\hat\varphi_{g,i}(p)-\bar{\hat\varphi}_g(p)\}, \qquad
  \bar{\hat\varphi}_g(p) = \frac1N\sum_{i=1}^N\hat\varphi_{g,i}(p),
\]
and let $\hat q^g_{1-\alpha}$ be the conditional $(1-\alpha)$-quantile of $\sup_{p\in\fP}|\hat{\GG}_{g,N}^*(p)|/\hat\sigma_g(p)$.

\begin{theorem}[Functional limit and simultaneous band] \label{thm:curve-band}
  Under \Cref{ass:unif-p,ass:margin-al} and $\inf_{p\in\fP}\sigma_g^2(p)>0$,
  \[
    \sqrt N(\hat g-g)\rightsquigarrow \mathbb G_g \quad \text{in }\ell^\infty(\fP),
  \]
  where $\mathbb G_g$ is a tight, centered Gaussian process with covariance kernel
  $\E[\varphi_g(p)\varphi_g(q)]$. Moreover,
  \[
    \Prob\left(
      g(p)\in\left[
        \hat g(p)\pm
        \frac{\hat q^g_{1-\alpha}\hat\sigma_g(p)}{\sqrt N}
      \right]
      \ \forall p\in\fP
    \right)\longrightarrow 1-\alpha.
  \]
\end{theorem}

Setting both margin scores to zero gives a known-margin gap band; adding back $c$ gives the curve band.
An estimated margin requires a positive lower bound on gap variance, not just on curve variance.
With fixed tie-breaking, fitted scores and standard deviations depend only on $k=\lfloor Np\rfloor$, making the studentized multiplier statistic constant on $[k/N,(k+1)/N)$; evaluating every represented count gives its exact supremum over $\fP$.
\Cref{app:mc-paired-gap} compares coverage at count-cell starts with coverage over the full reporting range.

\subsection{Connection to scalar tipping inference} \label{subsec:curve-scalar-connection}

For margins $c$ in the image $\ddir(\operatorname{int}\fP)$, the unclipped tipping fraction is $p^\dagger(c)=\ddir^{-1}(c)$, and \eqref{eq:curve-slope} gives $\frac{d}{dc}p^\dagger(c)=\Ba(p^\dagger(c))/\xi_a(p^\dagger(c))>0$.
For fixed orientation $\iota$, the tipping fraction is nonincreasing in the oriented floor $\iota b$ (\Cref{def:tipping}).
Reported interval endpoints may move in either direction.

At the scalar crossing $p=p^\dagger$ for the coefficient on $w$, suppose the conditions of \Cref{prop:direct-support-null} and \Cref{ass:reg,ass:margin-al} hold with $\sigma_g^2(p)>0$ and the same orientation and fitted floor in both procedures: $c=\vth-b$ and $\hat c=\hat\vth-\hat b$ for $\hat A_b$.
At $\ddir(p^\dagger)=c$ (\Cref{prop:criterion}), the normalization in \eqref{eq:direct-balance} gives the same upper tail, with support-score cutoff $\xi_*=L\xi_a(p^\dagger)$ and retained identifying variation $B_v(p^\dagger)=L\Ba(p^\dagger)$.
The complete scores satisfy
\begin{equation} \label{eq:direct-equivalence}
  \varphi_A(p)=L\{\Psi_a(p)-\Ba(p)\varphi_c\}=L\Ba(p)\varphi_g(p).
\end{equation}
\Cref{subsec:curve-scalar-equivalence-proof} proves the score identity.
Consistency of the standard deviations and \eqref{eq:direct-equivalence} imply that $\sqrt N\,\hat A_b(p)/\hat\sigma_A(p)$ and $\sqrt N\,\hat g(p)/\hat\sigma_g(p)$ differ by $o_p(1)$ at the crossing.
At an interior crossing, $\xi_*=L\xia(p)$ cancels $L$ from \eqref{eq:direct-equivalence}, giving the asymptotic variance of the tipping estimator in \Cref{thm:tipping-estimator} as $\Var(\Psi_a(p)-\Ba(p)\varphi_c)/\xia(p)^2$.

\section{Proofs for Curve Inference} \label{app:curve-inference-proofs}

Write $P=\Pop$, $P_N$ for the empirical average, $\GG_N=\sqrt N(P_N-P)$, and $\norm h_{N,2}=(P_Nh^2)^{1/2}$, using \eqref{eq:active}--\eqref{eq:Psi} and suppressing $p$ where clear.
For the direction correction, define the scalar root $\delta^{\mathrm{sc}}(r)$ for $a'r>0$ by
\begin{equation}\label{eq:hdef}
  f(\varrho;r) \coloneqq \Tp\{(r'x)u+\varrho(r'x)^2\}-\varrho(r'Qr) = 0.
\end{equation}
Here $\varrho$ is the unnormalized multiplier of \Cref{prop:pop-root}, related to the movement in \eqref{eq:surface} by $\lambda=(a'r)\varrho$; define
\begin{equation} \label{eq:Envel}
  \Envel(r) \coloneqq (a'r)\,\delta^{\mathrm{sc}}(r), \qquad
  \Envel(r_a) = \ddir,\ \ \delta^{\mathrm{sc}}(r_a)\eqqcolon\dsc = \ddir/\mu_a.
\end{equation}
Positive homogeneity of $\Tp$ makes $\Envel$ homogeneous of degree zero.

The moments in \ref{C1} give $H\coloneqq1+\norm x\,\abs u+\norm x^2\in L^2(P)$.
Write $\hat\theta\coloneqq(\hat\beta,\rhat_a)$, $\theta_0\coloneqq(\beta,r_a)$, and $\hat Q_N\coloneqq N^{-1}\sum_ix_ix_i'$.
OLS normal equations and $\hat Q_N\plim Q\succ0$ give
\begin{equation}\label{eq:first-stage}
  \begin{aligned}
    \norm{\hat\theta-\theta_0}
      &= O_p(N^{-1/2}),\\
    \sqrt N(\hat\beta-\beta)
      &= Q^{-1}N^{-1/2}\sum_i x_i u_i+o_p(1),\\
    \sqrt N(\rhat_a-r_a)
      &= -Q^{-1}N^{-1/2}\sum_i(x_ix_i'-Q)r_a+o_p(1).
  \end{aligned}
\end{equation}

For a candidate coefficient vector $\beta^\circ$ and direction $r$, write $\theta=(\beta^\circ,r)$, $t_a=r_a'x$, and $c_0=a'r_a=\mu_a$.
On compact neighborhoods with $a'r\ge c_0/2$, define
\begin{equation} \label{eq:fb-not}
  Y_\theta=(r'x)(y-x'\beta^\circ), \qquad
  Z_\theta=\frac{(r'x)^2}{a'r}, \qquad
  V_\theta(\lambda)=Y_\theta+\lambda Z_\theta.
\end{equation}
At $\theta_0$ their gradients are column vectors
\[
  D_{\beta^\circ}Y_{\theta_0}=-t_ax, \qquad
  D_rY_{\theta_0}=xu, \qquad
  D_rZ_{\theta_0}=\frac{2t_ax}{c_0}-\frac{t_a^2a}{c_0^2}.
\]
The nuisance coefficients of the criterion at the population root are
\begin{equation} \label{eq:fb-coeff}
  \begin{aligned}
    \E[D_{\beta^\circ}Y_{\theta_0}\indic{A^*}]&=-m_a,\\
    \mathsf D_a&\coloneqq\E[(D_rY_{\theta_0}+\ddir D_rZ_{\theta_0})\indic{A^*}]-\ddir\E[D_rZ_{\theta_0}]\\
      &=m_{a,u}+2\dsc m_a-\dsc(\nu^*_{a,Z}+1)a,
      \qquad \dsc=\ddir/c_0.
  \end{aligned}
\end{equation}
Here $\E[D_rZ_{\theta_0}]=a/c_0$; since $\Ba=1-\nu^*_{a,Z}$, the ratio $\mathsf D_a/\Ba$ gives the expression in \eqref{eq:g}.

\begin{lemma}[Direction differentiability] \label{lem:pointwise-regularity}
Under the standing conditions and \ref{C1}--\ref{C3}, the population functional $\Envel$ in \eqref{eq:Envel} is differentiable at $r_a$, with $\gradient=\mathsf D_a/\Ba$.
\end{lemma}

\begin{proof}
Fix $\beta^\circ=\beta$, let $q=(r,\lambda)$, $q_0=(r_a,\ddir)$, and write $V_q=Y_{(\beta,r)}+\lambda Z_{(\beta,r)}$, $Z_r=Z_{(\beta,r)}$, and $A_0=\{V_{q_0}\ge\xia\}$.
Use the tail-value representation $\Tp(V)=\sup_{0\le w\le1,\,\E w=p}\E[Vw]$; fractional cutoff weights accommodate neighboring atoms without changing the value.
At the base point, the maximizing weight is uniquely $w_0=\indic{A_0}$ almost surely.
All neighboring cutoffs converge to $\xia$ by the strict population count gaps at $\xia\pm\eta$ and $L^1$ convergence of the scores.
Since $|V_q-V_{q_0}|\le C\norm{q-q_0}H$, every maximizing weight $w_q$ differs from $w_0$ only in a shrinking band around $\xia$ or where $H$ is large.
Truncation and cutoff atomlessness give $\E[H|w_q-w_0|]\to0$.
Thus the population sandwich
\[
  \E[(V_q-V_{q_0})w_0] \le \Tp(V_q)-\Tp(V_{q_0}) \le \E[(V_q-V_{q_0})w_q]
\]
has gap $o(\norm{q-q_0})$.
The score map has an $L^1$ Taylor expansion, so the population criterion $\Tp(V_q)-\lambda\E[Z_r]$ is differentiable at the base point with partial derivatives $-\Ba$ in $\lambda$ and $\mathsf D_a$ in $r$.
The standing denominator assumption gives $B_{\min}=\int_0^\tau\quant{Z_{r_a}}(s)\,ds>0$.
Every nearby retained weight of mass $\tau$ has leverage at least $B_{\min}-\E|Z_r-Z_{r_a}|\ge B_{\min}/2$.
Hence every secant of the population criterion over $\lambda\in\R$ has slope at most $-B_{\min}/2$; continuity preserves opposite signs at two fixed points bracketing $\ddir$, giving a globally unique root $\lambda(r)$.
Evaluating the criterion at the base root first gives $|\lambda(r)-\ddir|=O(\norm{r-r_a})$.
The joint differentiability just proved then yields
\[
  \lambda(r)-\ddir = \Ba^{-1}\mathsf D_a'(r-r_a)+o(\norm{r-r_a}).
\]
Rescaling the normalized root equation by $\varrho=\lambda/(a'r)$ gives exactly \eqref{eq:hdef}; thus $\lambda(r)=\Envel(r)$ and $\nabla\Envel(r_a)=\mathsf D_a/\Ba$.
\end{proof}

\subsection{Value, consistency, and selection bounds} \label{subsubsec:fb-sandwich}

Write $k(p)=\lfloor pN\rfloor$, $p_N(p)=k(p)/N$, and define the count criterion for \eqref{eq:fb-not} by
\[
  f_{N,\theta}(\lambda;p) = T_N(V_\theta(\lambda))-\lambda P_NZ_\theta, \qquad
  T_N(W)=\max_{|S|=k(p)} P_N[W\indic S].
\]
At $\hat\theta$ the count root is $\Ddir(p)$ and $P_NZ_{\hat\theta}=1$.
The population criterion at $\theta_0$ is $f$ in \eqref{eq:surface}.

\begin{lemma}[Value and root stability] \label{lem:value-stability}
For $1\le k<N$ and arrays $V,W$ with cardinality-$k$ top sets $S_V,S_W$,
\[
  P_N[(V-W)\indic{S_W}] \le T_N(V)-T_N(W)\le P_N[(V-W)\indic{S_V}],
\]
and hence $|T_N(V)-T_N(W)| \le P_N|V-W|$.

For $f(\lambda)=T_N(Y+\lambda Z)-\lambda P_NZ$, $Z\ge0$, and top sets $S_j$ at $\lambda_j$, $\lambda_1<\lambda_2$,
\[
  -P_N[Z\indic{S_1^c}] \le \frac{f(\lambda_2)-f(\lambda_1)}{\lambda_2-\lambda_1} \le -P_N[Z\indic{S_2^c}].
\]
If every retained denominator is at least $B_{\min}>0$, then $f$ has a unique root $\ell$, and for any comparison point $\ell_0$,
\[
  |\ell-\ell_0|\le |f(\ell_0)|/B_{\min}.
\]
For two leverage arrays, uniformly over $|S|=k$,
\[
  P_N[Z_\theta\indic{S^c}] \ge N^{-1}\sum_{j=k+1}^{N}Z_{[j]}(\theta_0)-P_N|Z_\theta-Z_{\theta_0}|.
\]
\end{lemma}

\begin{proof}
Optimality gives the value sandwich; substituting $Y+\lambda_jZ$ and subtracting $(\lambda_2-\lambda_1)P_NZ$ gives the slope bounds.
The denominator floor gives a unique ratio root by \Cref{prop:dinkelbach}, and the slope bound gives root stability.
Replacing $Z_\theta$ by $Z_{\theta_0}$ on $S^c$ and minimizing gives the bottom-sum bound.
\end{proof}

\begin{proposition}[Uniform convergence and consistency] \label{prop:consistency}
Under \Cref{ass:dgp,ass:denom,ass:postail}, for every compact $[0,\Lambda]$, $\sup_{\lambda\in[0,\Lambda]}|f_N(\lambda)-f(\lambda)|\plim0$ and $\hat\delta\plim\delta$, the population root for fractional exclusions.
For the directional pair, suppose the regression setup in \Cref{sec:theory}, the full-record sampling and moment conditions in \ref{C1}, and \Cref{ass:denom} hold.
Then $\Ddir\plim\ddir$, the unique real fractional root of \Cref{prop:pop-root}, without cutoff regularity or directional nondegeneracy.
\end{proposition}

\begin{proof}
For $H_0=|Y|+\Lambda Z$, choose $K$ with $\Pop(H_0>K)<\min(p,\tau)$.
Since $|W(\lambda)|\le H_0$ for $|\lambda|\le\Lambda$, the population and, with probability tending to one, every empirical cutoff minimizer lie in $[-K,K]$ by \Cref{lem:topk}, including ties.
On this rectangle the criterion is VC-subgraph with integrable envelope proportional to $H_0+K$; its uniform law, with rounding error $\le K|p_N-p|$, gives uniform criterion convergence on $[-\Lambda,\Lambda]$ after minimizing over $\xi$, without \Cref{ass:postail}.
The positive-root brackets $f(\delta-\eta)>0>f(\delta+\eta)$ from \Cref{prop:pop-root}, together with positive retained leverage for every size-$k$ set with probability tending to one, yield $\hat\delta\plim\delta$.

OLS consistency localizes $\hat\theta$ in a fixed compact neighborhood with $a'\rhat_a\ge c_0/2$ with probability tending to one, where \Cref{lem:value-stability} gives
\[
  \sup_{|\lambda|\le\Lambda} |f_{N,\hat\theta}(\lambda)-f_{N,\theta_0}(\lambda)| \le
    C_\Lambda\norm{\hat\theta-\theta_0} P_NH = o_p(1).
\]
The lemma's bottom-sum bound and $P_N|Z_{\hat\theta}-Z(a)|=o_p(1)$ transfer the positive oracle retained-leverage limit under \Cref{ass:denom} to a fitted denominator floor.
Thus the fitted root is well defined and inherits the signs at $\ddir-\eta$ and $\ddir+\eta$, including when $\ddir=0$.
\end{proof}

\begin{lemma}[Cutoff trapping and weighted selection] \label{lem:selection-template}
Let $W_t(O_i)$ be oracle scores indexed by $t\in K$, with $A_t=\{W_t\ge\xi_t\}$, $P(A_t)=p_t$, and $k_N(t)/N=p_t+O(N^{-1})$ uniformly.
Suppose their level and band indicators obey uniform laws of large numbers and, for each small $\eta>0$,
\[
  \inf_t\min\{p_t-P(W_t\ge\xi_t+\eta),\ P(W_t>\xi_t-\eta)-p_t\}>0, \qquad
  \sup_tP(|W_t-\xi_t|\le\eta)\longrightarrow0
\]
as $\eta\downarrow0$ in the second expression.
Fix $C>0$, $H\ge1$ with $PH^2<\infty$, and deterministic $\varepsilon_N\downarrow0$.
Jointly over $t\in K$, all perturbed arrays with $|V_i-W_t(O_i)|\le C\varepsilon_NH_i$, all measurable cardinality-$k_N(t)$ top sets $S$, and all threshold minimizers $\hat\xi$ in \Cref{lem:topk},
\[
  \sup|\hat\xi-\xi_t|\plim0, \qquad
  \sup P_N[L\indic{S\triangle A_t}]\plim0, \quad
  L\in\{1,H,H^2\}.
\]
\end{lemma}

\begin{proof}
For fixed $\eta>0$, the empirical fraction with $|V_i-W_t(O_i)|>\eta/2$ is at most $2C\varepsilon_NP_NH/\eta=o_p(1)$.
The oracle count gaps at $\xi_t\pm\eta/2$, their uniform laws, and budget rounding therefore give fewer than $k_N(t)$ scores at or above $\xi_t+\eta$ and more than $k_N(t)$ strictly above $\xi_t-\eta$.
These inequalities trap both adjacent order statistics and every threshold minimizer, giving
\[
  S\triangle A_t \subseteq \{|W_t-\xi_t|\le\eta+C\varepsilon_NH\},
\]
irrespective of tie allocation.
For fixed $M$ and eventually $C\varepsilon_NM\le\eta$, the weighted mass is bounded by
\[
  M^2P_N\{|W_t-\xi_t|\le2\eta\}+P_N[H^2\indic{H>M}].
\]
For fixed $\eta$, the uniform law bounds the empirical band probability by its population counterpart plus $o_p(1)$ uniformly in $t$.
The population band probability vanishes uniformly as $\eta\downarrow0$, and integrability of $H^2$ makes the tail term vanish as $M\to\infty$.
\end{proof}

Below, $\mathcal I$ is $\{p\}$ under \ref{C1}--\ref{C3} or compact $\fP$ under \Cref{ass:unif-p}, with the standing assumptions; $A_p^*,\xia(p),\Ba(p)$ denote \eqref{eq:active}--\eqref{eq:const} at $p$.

\begin{lemma}[Criterion and retained-leverage bounds] \label{lem:fb-sandwich}
For each deterministic $\varepsilon_N\downarrow0$, the following bounds hold uniformly over $p\in\mathcal I$ and the indicated parameter ranges.
\begin{enumerate}[label=\textup{(\alph*)},ref=\textup{(\alph*)}]
  \item\label{it:fb-algebra}
    For $\theta,\theta'$ in a compact neighborhood with $a'r,a'r'\ge c_0/2$ and bounded $\lambda$, $|f_{N,\theta}(\lambda;p)-f_{N,\theta'}(\lambda;p)|\le C\norm{\theta-\theta'}P_NH$.
  \item\label{it:fb-selection}
    For $\norm{\theta-\theta_0}\le\varepsilon_N$ and $|\lambda-\ddir(p)|\le\varepsilon_N$, the threshold minimizers converge to $\xia(p)$ and every cardinality-$k(p)$ top set $S$ satisfies
        \[
          P_N[H^2\indic{S\triangle A_p^*}]=o_p(1), \qquad
          P_N[Z_\theta\indic{S^c}]=\Ba(p)+o_p(1).
        \]
  \item\label{it:fb-taylor}
    At $\lambda=\ddir(p)$ and for $\norm{\theta-\theta_0}\le\varepsilon_N$,
        \[
          \begin{aligned}
            f_{N,\theta}(\ddir(p);p)-f_{N,\theta_0}(\ddir(p);p)
              &=-m_a(p)'(\beta^\circ-\beta)+\mathsf D_a(p)'(r-r_a)\\
              &\quad+o_p(1)\norm{\theta-\theta_0}+O_p(1)\norm{\theta-\theta_0}^2 .
          \end{aligned}
        \]
  \item\label{it:fb-denom}
    With $B_{\min}=\int_0^{1-\max\mathcal I}\quant{Z(a)}(s)\,ds>0$, every size-$k(p)$ set has retained leverage at least $B_{\min}/2$ with probability tending to one, for all $\norm{\theta-\theta_0}\le\varepsilon_N$.
\end{enumerate}
\end{lemma}

\begin{proof}
The product and quotient bounds for \eqref{eq:fb-not} give
\[
  |V_\theta(\lambda)-V_{\theta'}(\lambda)|\le C(1+|\lambda|)\norm{\theta-\theta'}H, \qquad
  |Z_\theta-Z_{\theta'}|\le C\norm{\theta-\theta'}\norm x^2.
\]
Apply the contraction in \Cref{lem:value-stability} for part~\ref{it:fb-algebra}.

For part~\ref{it:fb-selection}, apply \Cref{lem:selection-template} to $(W_a^*(p),\xia(p),p)$.
The root path is bounded by $\E|Y(a)|/B_{\min}$ by population retained leverage, so the score perturbation is bounded by $C\varepsilon_NH$.
Condition~\ref{C2} at a singleton and \ref{U1} on an interval give the required count gaps and vanishing band probabilities.
Level and band indicators are VC half-planes and their intersections in $(Y(a),Z(a))$; truncation extends their uniform laws to fixed integrable weights.
In particular,
\[
  |P_N[Z_\theta\indic{S^c}]-\Ba(p)|
  \le P_N|Z_\theta-Z(a)|
    +P_N[Z(a)\indic{S\triangle A_p^*}]
    +|(P_N-P)[Z(a)\indic{A_p^{*,c}}]|,
\]
where the right-hand side is uniformly $o_p(1)$, using $Z(a)\le CH$.

For part~\ref{it:fb-taylor}, put $\Delta\theta=(\Delta\beta^\circ,\Delta r)=\theta-\theta_0$ and $\lambda=\ddir(p)$.
The observation-wise expansion is
\[
  V_\theta(\lambda)-V_{\theta_0}(\lambda)
  =(D_{\beta^\circ}Y_{\theta_0})'\Delta\beta^\circ+(D_rY_{\theta_0}+\lambda D_rZ_{\theta_0})'\Delta r+R_\theta,
  \qquad |R_\theta|\le CH\norm{\Delta\theta}^2.
\]
Replace both bounding sets in the value sandwich by $A_p^*$ using part~\ref{it:fb-selection}, at cost $o_p(1)\norm{\Delta\theta}$, and then apply the weighted uniform laws to the derivative coordinates.
The remainder averages to $O_p(1)\norm{\Delta\theta}^2$; expanding the full subtraction $-\lambda P_NZ_\theta$ gives \eqref{eq:fb-coeff}.

For part~\ref{it:fb-denom}, use the bottom-trimmed-sum bound in \Cref{lem:value-stability} at $k(\max\mathcal I)$.
The normalized bottom sum converges to $B_{\min}$ by the trimmed-sum law, and the perturbation is bounded by $C\varepsilon_NP_N\norm x^2=o_p(1)$.
\end{proof}

\subsection{Influence functions and pointwise inference} \label{subsec:pointwise-inference-proofs}

\begin{theorem}[Design influence function] \label{thm:design-if}
Under \Cref{ass:reg}, the coefficient $\gradient$ in \eqref{eq:g} equals $\nabla_r\Envel(r)\vert_{r=r_a}$, and $\rhat_a$ contributes to $\sqrt N(\Ddir-\ddir)$ the first-order term $\gradient'\sqrt N(\rhat_a-r_a)$.
The gradient is orthogonal to the reference contrast direction $r_a$, so $\gradient'r_a=0$ by Euler's relation.
The per-observation design influence is
\begin{equation}\label{eq:design-if}
  d_{a,i}\coloneqq \gradient'\varphi_{r,i}=-(r_a'x_i)(\zeta_a'x_i), \qquad
  \varphi_{r,i}\coloneqq r_a-(r_a'x_i)Q^{-1}x_i, \qquad
  \zeta_a\coloneqq Q^{-1}\gradient,
\end{equation}
where $\varphi_{r,i}$ is the influence function of $\rhat_a$ and $\E[d_{a,i}]=0$.
The contribution of $d_{a,i}$ to the criterion score in \eqref{eq:Psi} is $\Ba d_{a,i}$.
\end{theorem}

\begin{proof}
\Cref{lem:pointwise-regularity} gives $\gradient=\mathsf D_a/\Ba$, and \eqref{eq:fb-coeff} gives its closed form.
For $\gradient'r_a=0$, the root identity $\E[W^*_a\indic{W^*_a\ge\xia}]=\ddir$ with $W^*_a=Y(a)+\ddir Z(a)$ implies $r_a'm_{a,u}=\ddir \Ba$ and $r_a'm_a=\mu_a\nu^*_{a,Z}$; substituting and using $\dsc\mu_a=\ddir$ collapses $\gradient'r_a$ to zero.
Combining $\varphi_{r,i}=-Q^{-1}(x_ix_i'-Q)r_a=r_a-(r_a'x_i)Q^{-1}x_i$ with $\gradient'r_a=0$ gives \eqref{eq:design-if}.
The criterion coefficient $\Ba\gradient$ becomes the root coefficient $\gradient$ by the fitted slope calculation in the proof of \Cref{cor:contour-roots}.
\end{proof}

\begin{corollary}[Partial adaptivity] \label{cor:adaptive}
If $\gradient=0$, the design term from \Cref{thm:design-if} vanishes, so the criterion influence \eqref{eq:Psi} reduces to $\tilde\psi_{a,i}\coloneqq\psi^*_{a,i}-m_a'Q^{-1}x_i u_i$ and the root influence in \Cref{cor:contour-roots} is $\tilde\psi_{a,i}/\Ba$.
Index sufficiency $\E[x\mid t,u]=\E[x\mid t]$ and mean-linearity $\E[x\mid t]=\mu_a^{-1}a\,t$, $t=r_a'x$, jointly imply $\gradient=0$ (for example, mean-zero elliptically symmetric $x$ with $u\indep x$); this also always holds at $d=1$.
\end{corollary}

\begin{proof}
For $\Delta_x(t)=\E[x\mid t]-\mu_a^{-1}a\,t$, conditioning in \eqref{eq:g} under index sufficiency gives $\Ba\gradient=\E[\Delta_x(t)(u+2\dsc t)\indic{W^*_a\ge\xia}]$, which vanishes under mean-linearity.
At $d=1$, $x$ is determined by its index and $\gradient'r_a=0$ forces $\gradient=0$.
\end{proof}

\begin{lemma}[Compact parameter meshes] \label{lem:parameter-mesh}
A jointly measurable class $\mathcal H=\{h_\theta:\theta\in\Theta\}$ with compact $\Theta\subset\R^m$ and envelope and parameter Lipschitz modulus $M\in L^2(P)$ is pointwise measurable and $P$-Donsker.
With $\norm{f}_{N,2}\coloneqq(P_N f^2)^{1/2}$, its empirical covering numbers satisfy $\log\mathcal N(\varepsilon,\mathcal H,\norm\cdot_{N,2})\le m\log(1+C_\Theta\norm M_{N,2}/\varepsilon)$ for all $\varepsilon>0$.
Squares and pairwise products of $\mathcal H$ satisfy uniform laws of large numbers.
\end{lemma}

\begin{proof}
A countable dense parameter set gives pointwise measurability, and Euclidean nets give polynomial bracketing and the Donsker property \citep[Theorems~2.7.11 and~2.5.6]{vandervaart1996Weak}.
Nets of radius $\varepsilon/\norm M_{N,2}$ give the empirical bound, with a singleton empirical class if $\norm M_{N,2}=0$.
The countable dense set also makes the sample image a measurable random compact set.
Approximating both parameters by a finite $\delta$-net bounds the pointwise error in each product by $2\delta M^2$, so the law of large numbers on the net and $P_N M^2\to PM^2<\infty$ give the uniform laws as $\delta\downarrow0$.
\end{proof}

\begin{proof}[Proof of \Cref{thm:contour,cor:contour-roots} and their uniform extension]
All remainders hold uniformly over $\mathcal I$, proving also the expansions in \Cref{thm:fclt}.

\emph{Hinge term at the population root.}
For $(s,\ell)=(Y(a),Z(a))$, define
\begin{equation} \label{eq:criterion-hinge}
  \chi_{\lambda,\xi,p}(s,\ell) = (s+\lambda\ell-\xi)_++p\xi-\lambda\ell.
\end{equation}
Positive-part contraction gives a parameter Lipschitz modulus $2\ell+2+\sup|\xi|$ and envelope $C(1+|s|+\ell)$ on any compact parameter domain.
Both belong to $L^2(P)$ by \Cref{ass:dgp}, so \Cref{lem:parameter-mesh} makes the class pointwise measurable and $P$-Donsker.
With $\chi_\xi=\chi_{\ddir(p),\xi,p}(Y(a),Z(a))$ from \eqref{eq:criterion-hinge}, \Cref{lem:topk} gives $f_{N,\theta_0}(\ddir(p);p)=\min_\xi\Gamma_N(\xi)$ with $\Gamma_N(\xi)=P_N\chi_\xi+(p_N(p)-p)\xi$.
Any minimizer $\xi_N^0$ satisfies $\xi_N^0-\xia(p)=o_p(1)$ by \Cref{lem:fb-sandwich}\ref{it:fb-selection}, and empirical and population optimality give
\[
  (P_N-P)(\chi_{\xi_N^0}-\chi_{\xia(p)})+(p_N(p)-p)(\xi_N^0-\xia(p))
  \le \Gamma_N(\xi_N^0)-\Gamma_N(\xia(p))\le0.
\]
In the fixed compact cutoff interval supplied by \Cref{lem:fb-sandwich}\ref{it:fb-selection}, the hinge Lipschitz bound gives $\sup_{p\in\mathcal I}\norm{\chi_{\xi_N^0}-\chi_{\xia(p)}}_{L^2(P)}=o_p(1)$.
Asymptotic $L^2(P)$ equicontinuity of the Donsker class makes the first term uniformly $o_p(N^{-1/2})$, while rounding costs $O_p(N^{-1})$.
Since $\chi_{\xia(p)}=\psi_a^*(p)$ and $P\chi_{\xia(p)}=f(\ddir(p),p)=0$, the count criterion at $\theta_0$ is $P_N\psi_a^*(p)+o_p(N^{-1/2})$.

\emph{Fitted criterion.}
Apply \Cref{lem:fb-sandwich}\ref{it:fb-taylor} at $\hat\theta$ (taking $\varepsilon_N=N^{-1/4}$), and insert \eqref{eq:first-stage} and \eqref{eq:design-if} to obtain
\[
  f_{N,\hat\theta}(\ddir(p);p)=P_N\Psi_a(p)+o_p(N^{-1/2}).
\]
The score is centered and square integrable by the hinge identity and the OLS influence formulas.
Cutoff trapping of the next fitted order statistic makes the fractional correction in \eqref{eq:fractional-contour} $O_p(N^{-1})$.

\emph{Fitted root.}
The Donsker bound on the hinge term and the $\sqrt N$-consistent OLS rates with bounded coefficients give $f_{N,\hat\theta}(\ddir(p);p)=O_p(N^{-1/2})$.
The retained-leverage floor in \Cref{lem:fb-sandwich}\ref{it:fb-denom} and root stability in \Cref{lem:value-stability} yield
\[
  |\Ddir(p)-\ddir(p)| \le 2|f_{N,\hat\theta}(\ddir(p);p)|/B_{\min}=O_p(N^{-1/2}).
\]
At the secant endpoints $\ddir(p)$ and $\Ddir(p)$, \Cref{lem:fb-sandwich}\ref{it:fb-selection} now gives fitted retained leverage $\Ba(p)+o_p(1)$, so the secant bounds give
\[
  f_{N,\hat\theta}(\ddir(p);p)=\{\Ba(p)+o_p(1)\}\{\Ddir(p)-\ddir(p)\},
\]
which holds when the roots coincide.
Since $\Ba(p)\ge B_{\min}$, dividing gives \Cref{cor:contour-roots}.
\end{proof}

\subsubsection{Variance consistency}

Write $\Delta(p)=\Psi_a(p)/\Ba(p)$, $\hat\Delta(p)=\hat\Psi_a(p)/\hat\Ba(p)$, and let $\gG_\Psi=\{\Delta(p):p\in\mathcal I\}$ and $\hat{\gG}_{\Psi,N}=\{\hat\Delta(p):p\in\mathcal I\}$.

\begin{lemma}[Empirical covering by a parameter mesh] \label{lem:score-mesh}
On a fixed compact domain $\Theta$ for $\theta=(e,r,\lambda,\mu,\xi,p,B,t,\zeta)$, with $e,r,t,\zeta\in\R^d$ and $\mu,B$ bounded away from zero, define
\[
  h_\theta(x,u) = \frac{
    \big((r'x)(u-x'e) + \tfrac{\lambda}{\mu}(r'x)^2 - \xi\big)_+
    + p\xi - \tfrac{\lambda}{\mu}(r'x)^2
  }{B} - (x't)(u-x'e) - (r'x)(\zeta'x).
\]
The family $\mathcal F_\Theta=\{h_\theta:\theta\in\Theta\}$ has envelope and parameter Lipschitz modulus $M=C_\Theta H\in L^2(P)$ and satisfies \Cref{lem:parameter-mesh} with $d_\Theta=4d+5$.
Choose $\Theta$ containing the population score parameters and a budget neighborhood of $\mathcal I$ so that it also contains $p_N(p)$ for all large $N$.
If the fitted parameters localize uniformly in $\Theta$, one event $\mathcal C_N$ of probability tending to one gives the following bound for all covering radii,
\[
  \log\mathcal N(\varepsilon,\mathcal F_\Theta, \norm\cdot_{N,2}) \le
    \psi(\varepsilon) \coloneqq d_\Theta\log(1+C_\Theta''/\varepsilon), \qquad
    0<\varepsilon\le1.
\]
Both $\gG_\Psi$ and $\hat{\gG}_{\Psi,N}$ inherit this empirical bound, with enlarged constants for internal centers, and the corresponding $L^2(P)$ bound.
\end{lemma}

\begin{proof}
Positive-part contraction and the product and quotient rules give $|h_\theta|\le M$ and $|h_\theta-h_{\theta'}|\le M\norm{\theta-\theta'}$.
The strong law gives $\norm M_{N,2}\le2(PM^2)^{1/2}$ with probability tending to one, so intersect this event with fitted localization to obtain $\mathcal C_N$ and apply \Cref{lem:parameter-mesh}.
For $\Delta(p)$ take
\[
  (e,r,\lambda,\mu,\xi,p,B,t,\zeta)
  =(0,r_a,\ddir(p),\mu_a,\xi_a(p),p,\Ba(p),Q^{-1}m_a(p)/\Ba(p),\zeta_a(p)).
\]
The fitted tuple uses $e=\hat\beta-\beta$, budget $p_N(p)$, the same count root and selection throughout, and $u-x'e=\hat u$; division by $\hat\Ba$ cancels the last slope factor in \eqref{eq:psihat-mv}, reproducing $\hat\Delta(p)$ exactly, also at $d=1$.
Selection enters only through finitely many coefficients.
\end{proof}

\begin{proposition}[Plug-in consistency] \label{prop:se}
Let $\mathcal I=\{p\}$ under \Cref{ass:reg}, or $\mathcal I=\fP$ under \Cref{ass:unif-p}.
The fitted coefficients in \eqref{eq:psihat-mv} are uniformly consistent on $\mathcal I$ and satisfy the compact localization of \Cref{lem:score-mesh}.
\[
  \begin{gathered}
    \sup_{p\in\mathcal I}|\hat\Ba(p)-\Ba(p)|\plim0,\\
    \sup_{p\in\mathcal I}\left\{\norm{\hat\Psi_a(p)-\Psi_a(p)}_{N,2}+\norm{\hat\Delta(p)-\Delta(p)}_{N,2}\right\}\plim0.
  \end{gathered}
\]
In particular, at a fixed $p$, $\sqrt N\,\widehat{\mathrm{SE}}(\Ddir(p))\plim\omega_a(p)$.
\end{proposition}

\begin{proof}[Proof of \Cref{prop:se}]
The root expansion, \eqref{eq:first-stage}, and \Cref{lem:fb-sandwich}\ref{it:fb-selection} give uniform consistency of roots, OLS inputs, cutoffs, and weighted selection.
The weighted laws yield $(\hat m_a,\hat m_{a,u},\hat\Ba)\plim(m_a,m_{a,u},\Ba)$: oracle weights are bounded by $CH$ and fitting costs $o_p(1)P_NH$.
The slope floor, $\hat Q_N\plim Q\succ0$, and \eqref{eq:ghat} give $(\hat\gradient,\hat\zeta_a)\plim(\gradient,\zeta_a)$ uniformly.
On an interval, \Cref{lem:curve} and dominated convergence across null cutoff events give continuous population paths; compactness and the denominator floors then localize the fitted parameters, also at a singleton.
The score Lipschitz bound in \Cref{lem:score-mesh}, $p_N-p=O(N^{-1})$, and $P_NH^2\plim\E H^2$ give both empirical-$L^2$ conclusions.
At fixed $p$, empirical-$L^2$ score convergence and the first-moment law give $P_N\hat\Psi_a\plim P\Psi_a=0$.
The second-moment law and Cauchy--Schwarz then give centered variance and standard-error consistency.
\end{proof}

\begin{proof}[Proof of \Cref{cor:coverage}, margin scores, and the pointwise gap interval]
The OLS expansion \eqref{eq:first-stage} and the delta method give the margin influence functions in \Cref{app:estimated-margins}, with factor $1-\kappa$ for a proportional floor.
For $c(\Pop)>0$, $\Prob(\hat\iota=\iota)\to1$; on this event and a fixed compact neighborhood of $\theta_0=(\beta,r_a)$, score differences are bounded by $C\norm{\hat\theta-\theta_0}H$.
Together with \eqref{eq:first-stage} and $P_NH^2\plim PH^2<\infty$, this verifies \eqref{eq:c-al} and fixed-direction orientation limits.
For the curve, \Cref{cor:contour-roots,prop:se} and Slutsky's theorem give \Cref{cor:coverage}.
For the gap, subtract the margin expansion in \eqref{eq:c-al} from the curve expansion; the difference has influence \eqref{eq:gap-score}.
The two fitted scores converge in empirical $L^2$ by \Cref{prop:se} and \eqref{eq:c-al}; hence $P_N\hat\varphi_g(p)\plim0$, and the second-moment law and Cauchy--Schwarz give $\hat\sigma_g^2(p)\plim\sigma_g^2(p)$.
The i.i.d.\ central limit theorem and Slutsky's theorem give the stated gap coverage.
\end{proof}

\subsection{Curve geometry and functional limit} \label{subsec:band-proofs}
Fix $\fP=[\underline p,\overline p]\subset(0,1)$ under \Cref{ass:unif-p}.

\begin{proof}[Proof of \Cref{lem:curve}]
Let $A_{\lambda,p}=\{W(\lambda)\ge\xi(\lambda,p)\}$ and $B(\lambda,p)=\E[Z(a)\indic{A_{\lambda,p}^c}]$.
As $(\lambda',p')\to(\lambda,p)$ in $\gU_0$, $L^1$ convergence of the scores and strict count gaps at $\xi(\lambda,p)\pm\eta$ trap the moving cutoff for each sufficiently small $\eta>0$.
Cutoff atomlessness and dominated convergence then give continuity of retained leverage and the selected moments.

Differentiating the tail integral gives $\partial_p f(\lambda,p)=\quant{W(\lambda)}(1-p)=\xi(\lambda,p)$, using quantile continuity at $1-p$ under \ref{U1}.

For $\lambda_1<\lambda_2$ near $\lambda$, upper-tail optimality gives
\[
  \E[Z(a)\indic{A_{\lambda_1,p}}]-1
  \le \frac{f(\lambda_2,p)-f(\lambda_1,p)}{\lambda_2-\lambda_1}
  \le \E[Z(a)\indic{A_{\lambda_2,p}}]-1.
\]
Continuity of $B$ therefore gives the continuous derivative $\partial_\lambda f(\lambda,p)=-B(\lambda,p)$, with $B(\ddir(p),p)=\Ba(p)>0$ by \ref{U2}.

The two derivatives are continuous on $\gU_0$ and $\partial_\lambda f$ is strictly negative at every root, so the implicit function theorem gives \eqref{eq:curve-slope}.
The local solutions agree with the population root by \Cref{prop:pop-root} and extend past the endpoints of $\fP$, giving continuity on the closed interval.

At the root, normalization and the tail identity give $\E W_a^*=\Tp(W_a^*)=\ddir(p)$, so the retained scores $W_a^*\indic{A^{*,c}}$ have mean zero.
Since they lie strictly below $\xi_a(p)$ on a region of mass $1-p>0$, the cutoff is positive, and \eqref{eq:curve-slope} makes the curve strictly increasing.
Composing the continuous cutoff and selected moments with the root path gives continuity of $\xia,m_a,m_{a,u},\Ba$ on closed $\fP$; fixed $Q$ and the positive slope floor in \eqref{eq:g} also give continuity of $\zeta_a$.
\end{proof}

\begin{proof}[Proof of \Cref{thm:fclt}]
By \Cref{lem:curve,ass:unif-p,lem:score-mesh,lem:parameter-mesh}, $\gG_\Psi$ is a pointwise measurable $P$-Donsker class with envelope $CH\in L^2(P)$ and uniform laws for its squares and products.
Its compact continuous coefficient path and the score Lipschitz bound make $p\mapsto\Delta(p)$ uniformly continuous in $L^2(P)$.
The uniform expansion from \Cref{subsec:pointwise-inference-proofs}, $\sqrt N(\Ddir-\ddir)=\GG_N\Delta+o_p(1)$, yields the tight Gaussian limit with covariance \eqref{eq:kernel} and almost surely uniformly continuous paths.
\end{proof}

\subsection{Multiplier validity} \label{subsec:multiplier-proofs}

Unless explicitly conditional on the data, multiplier probabilities are joint over data and multipliers.
Use the curve-only specialization of \Cref{app:gap-band-implementation}:
\begin{equation} \label{eq:multiplier}
  \hat{\GG}_N^*(p)\coloneqq\left.\hat{\GG}_{g,N}^*(p)\right|_{\hat\varphi_c\equiv0}.
\end{equation}

Define the centered oracle multiplier process by
\[
  \GG_N^\circ(p)=\frac1{\sqrt N}\sum_{i=1}^N e_i\{\Delta_i(p)-P_N\Delta(p)\}.
\]
By \Cref{lem:parameter-mesh,lem:score-mesh}, $\gG_\Psi$ is $P$-Donsker, so independent standard-normal multipliers give the conditional limit \citep[Theorem~2.9.6]{vandervaart1996Weak}
\begin{equation} \label{eq:oracle-mclt}
  \GG_N^\circ\rightsquigarrow\GG \qquad
  \text{in }\ell^\infty(\fP)\text{ conditionally on the data, in probability}.
\end{equation}

\begin{lemma}[Uniform plug-ins and fitted multipliers] \label{lem:fitted-multiplier}
Under \Cref{ass:unif-p},
\begin{enumerate}[label=(\roman*)]
  \item\label{it:std} The uniform plug-in and compact-localization conclusions of \Cref{prop:se} hold on $\fP$.
  \item\label{it:sup} The fitted multiplier difference is negligible in supremum norm conditionally on the data, in probability, so \eqref{eq:oracle-mclt} holds for the fitted curve multiplier in \eqref{eq:multiplier}.
\end{enumerate}
\end{lemma}

\begin{proof}
The first part is \Cref{prop:se} for $\mathcal I=\fP$.

\emph{Multiplier replacement.}
Given the data, the difference process $\hat{\GG}_N^*-\GG_N^\circ$ is the Gaussian multiplier indexed by the centered differences $\eta(p)-P_N\eta(p)$, where $\eta(p)=\hat\Delta(p)-\Delta(p)$.
Adjoin the zero score to anchor the process.
Empirical centering is a contraction, so the resulting class has diameter at most $2D_N$, where $D_N=\sup_p\norm{\eta(p)}_{N,2}=o_p(1)$.
Taking differences of $\varepsilon/4$-nets for $\hat{\gG}_{\Psi,N}$ and $\gG_\Psi$, then centering, gives a log covering bound $\log 2+2\psi(\varepsilon/4)$ by \Cref{lem:score-mesh}, allowing internal centers and the zero score.
On the common covering event intersected with $\{2D_N\le1\}$, Dudley's bound for centered Gaussian processes \citep[Chapter~2]{vandervaart1996Weak} gives a conditional expected absolute supremum bounded by
\[
  C\int_0^{2D_N}\!\sqrt{1+2\psi(\varepsilon/4)}\,d\varepsilon=o_p(1).
\]
The event has probability tending to one, so conditional Markov gives negligibility in probability, and conditional Slutsky with \eqref{eq:oracle-mclt} gives the fitted limit.
\end{proof}

\begin{proof}[Proof of \Cref{thm:curve-band}]
Adjoining mean-zero $\varphi_c\in L^2(P)$ to $\gG_\Psi$ gives the joint limit $(\GG,Z_c)$ with covariance of $(\Delta(p),\varphi_c)$, hence $\sqrt N(\hat g-g)\rightsquigarrow\GG_g=\GG-Z_c$ in $\ell^\infty(\fP)$.
This continuous Gaussian process has covariance $\E[\varphi_g(p)\varphi_g(q)]$ and continuous variance $\sigma_g^2(p)$; the augmented Donsker class also gives the oracle conditional multiplier limit.
Curve replacement is negligible by \Cref{lem:fitted-multiplier}; margin replacement is constant in $p$ with conditional variance $\le P_N(\hat\varphi_c-\varphi_c)^2=o_p(1)$.
Conditional Chebyshev and Slutsky give $\hat{\GG}_{g,N}^*\rightsquigarrow\GG_g$ conditionally in probability.

By the plug-in part of \Cref{lem:fitted-multiplier} and \Cref{ass:margin-al}, $\sup_p P_N(\hat\varphi_g(p)-\varphi_g(p))^2=o_p(1)$.
Finite meshes of the compact score family give uniform first- and second-moment laws for $\varphi_g(p)$: its squared envelope is integrable, as is the margin cross-product envelope $CH|\varphi_c|$ by Cauchy--Schwarz.
Since $P\varphi_g(p)=0$, empirical-$L^2$ convergence also gives $\sup_p|P_N\hat\varphi_g(p)|=o_p(1)$; Cauchy--Schwarz therefore gives $\sup_p|\hat\sigma_g^2(p)-\sigma_g^2(p)|=o_p(1)$ for the centered variances.
The positive gap-variance floor then gives conditional convergence of $\sup_p\abs{\hat{\GG}_{g,N}^*(p)}/\hat\sigma_g(p)$ to $\sup_p\abs{\GG_g(p)}/\sigma_g(p)$.

Let $M_\infty=\sup_{p\in\fP}\abs{\GG_g(p)}/\sigma_g(p)$ and let $F_g$ be its cumulative distribution function (CDF).
By variance continuity and the positive gap-variance floor, $\GG_g/\sigma_g$ is a centered Gaussian random element in $C(\fP)$ with unit marginal variance.
Zero lies in its support, so $\operatorname{ess\,inf}M_\infty=0$, while for any fixed $p_0\in\fP$,
\[
  \Prob(M_\infty=0)\le\Prob\{\GG_g(p_0)/\sigma_g(p_0)=0\}=0.
\]
The Gaussian supremum density theorem \citep{tsirelson1976Density}, applied to budgets and signs, gives continuity on the positive range; hence $F_g$ is everywhere continuous.
P\'olya's theorem gives uniform convergence in probability of the conditional CDFs to $F_g$, hence $F_g(\hat q^g_{1-\alpha})\plim 1-\alpha$.
For the observed studentized supremum $M_N^{\sup}=\sup_p\sqrt N\,\abs{\hat g(p)-g(p)}/\hat\sigma_g(p)$, continuous mapping gives $F_g(M_N^{\sup})\rightsquigarrow\mathrm{Unif}(0,1)$.
Thus $F_g(M_N^{\sup})-F_g(\hat q^g_{1-\alpha})$ has a limiting distribution continuous at zero, with probability $1-\alpha$ below zero.
By monotonicity of $F_g$, the event $M_N^{\sup}\le\hat q^g_{1-\alpha}$ agrees with the transformed comparison except possibly when $F_g(M_N^{\sup})=F_g(\hat q^g_{1-\alpha})$, whose probability vanishes.
\end{proof}

\subsection{Scalar--curve influence equivalence} \label{subsec:curve-scalar-equivalence-proof}

\begin{proof}[Proof of \eqref{eq:direct-equivalence}]
At $p=p^\dagger$, $c=\ddir(p)$ and both $\hat c,\Ddir(p)$ are within $O_p(N^{-1/2})$ of $\ddir(p)$ by \Cref{ass:margin-al,cor:contour-roots}.
The secant bound in \Cref{lem:value-stability} and \Cref{lem:fb-sandwich}\ref{it:fb-selection} first give the count-criterion identity
\[
  f_{N,\hat\theta}(\hat c;p)
    =\{\Ba(p)+o_p(1)\}\{\Ddir(p)-\hat c\}.
\]
Cutoff trapping bounds the next fitted order statistic, so the fractional adjustment is
\[
  \hat f_N(\hat c,p)-f_{N,\hat\theta}(\hat c;p)
    =\frac{Np-k}{N}\hat W_{[k+1]}(\hat c)=O_p(N^{-1}).
\]
Use the exact fitted identity following \eqref{eq:fractional-contour}, $\hat A_b(p)=\hat L\hat f_N(\hat c,p)$, with $\hat L\plim L$.
Combining this identity with \eqref{eq:gap-score} yields the influence score $L\Ba(p)\varphi_g(p)$.
Comparing the two expansions gives
\[
  N^{-1/2}\sum_{i=1}^N\{\varphi_{A,i}(p)-L\Ba(p)\varphi_{g,i}(p)\}=o_p(1).
\]
The centered $L^2$ summand has variance zero by the i.i.d.\ CLT, establishing equality almost surely.
\end{proof}

\section{Curve Regularity, Population Examples, and Coverage} \label{app:primitive-verifications}

\begin{proposition}[Continuous and mixed controls] \label{prop:continuous-design-regularity}
Let $(x,y)$ be i.i.d.\ in fixed dimension $d$, fix $a\ne0$, and suppose $Q=\E[xx']\succ0$, $\E\norm{x}^4<\infty$, and $\Pop(x'Q^{-1}a=0)=0$.
Write $y=m(x)+\sigma_0(x)\varepsilon$ with measurable $m,\sigma_0$ satisfying $\E[(1+\norm{x}^2)m(x)^2]<\infty$ and $0<\sigma_-\le\sigma_0(x)\le\sigma_+<\infty$.
Suppose $\E[\varepsilon\mid x]=0$ and $\varepsilon\mid x$ has a jointly measurable density $h_x(t)$, strictly positive and continuous in $t$ for almost every $x$, such that for deterministic $M_h,V<\infty$ and almost every $x$,
\[
  \sup_{t\in\R}(1+t^2)h_x(t)\le M_h, \qquad
  \lim_{|t|\to\infty}t^2h_x(t)=0, \qquad
  \E[\varepsilon^2\mid x]\le V.
\]
With $\beta=Q^{-1}\E[xm(x)]$, \Cref{ass:dgp,ass:denom,ass:threshold,ass:reg} hold at every $p\in(0,1)$ and \Cref{ass:unif-p} holds on every compact $\fP\subset(0,1)$; hence pointwise intervals and simultaneous multiplier bands apply.
\end{proposition}

\begin{proposition}[Zero-index atoms] \label{prop:zero-index-atom}
Drop $\Pop(x'Q^{-1}a=0)=0$ from \Cref{prop:continuous-design-regularity}, set $\rho_0=\Pop(x'Q^{-1}a=0)$, and fix $\fP=[\underline p,\overline p]\subset(0,1)$ with $\overline p<1-\rho_0$.
Then at each $p\in\fP$ a mass-$p$ region attains the curve value at a unique positive cutoff, and \Cref{ass:dgp,ass:denom,ass:reg,ass:unif-p} hold on $\fP$.
Thus pointwise intervals and simultaneous multiplier bands apply without \Cref{ass:threshold} (with the gap band still using \Cref{thm:curve-band}).
\end{proposition}

\begin{proof}[Proof of \Cref{prop:continuous-design-regularity,prop:zero-index-atom}]
Set $r_0=Q^{-1}a$, $\mu=a'r_0$, $t_a=r_0'x$, $Y=t_au$, and $Z=t_a^2/\mu$.
The bounded scales and moment assumptions give $\beta=Q^{-1}\E[xm(x)]$, $\E[xu]=0$, $0<\E u^2<\infty$, and $\E[\norm x^2u^2]<\infty$, so $\E Y=0$, $\E Z=1$, $\E(Y^2+Z^2)<\infty$, and $H=1+\norm x|u|+\norm x^2\in L^2$, establishing the standing moments and \ref{C1}.

\emph{Leverage and positive cutoffs.}
Fix $\fP=[\underline p,\overline p]$ with $0<\underline p\le\overline p<1-\rho_0$.
Because $\Pop(Z=0)=\rho_0<1-\overline p$, $B_{\min}=\int_0^{1-\overline p}\quant Z(t)\,dt>0$, and bottom-quantile allocation yields $\E[ZR]\ge B_{\min}$ for every retention weight $0\le R\le1$ with $\E R=1-p\ge1-\overline p$.
Conditional full support on $\{t_a\ne0\}$ makes $Y$ nonconstant with $\E Y=0$, so \Cref{lem:tail-concave} gives $\Tp(Y)>0$ for all $p\in(0,1)$; \Cref{ass:denom,prop:pop-root} then yield a unique positive fractional root $\delta(p)\le\E|Y|/B_{\min}$.
The tail integral is continuous in $p$ and $\E Z$-Lipschitz in $\lambda$.
The criterion $\Tp(W_\lambda)-\lambda\E Z$ is therefore jointly continuous, and the leverage floor bounds its slope above by $-B_{\min}$, giving continuity of $p\mapsto\delta(p)$.
For every $\lambda\ge0$, $W_\lambda=t_au+\lambda Z\mid x$ has a strictly positive continuous density on $\R$ when $t_a\ne0$ and a point mass at $0$ when $t_a=0$, verifying \Cref{ass:threshold} when $\rho_0=0$.
In either case, at $\delta=\delta(p)$ we have $\int_0^{1-p}\quant{W_\delta}(t)\,dt=\E[W_\delta]-\Tp(W_\delta)=0$ while $\Pop(W_\delta<0)>0$, forcing $\xi(p)=\xia(p)>0$.
On $(0,\infty)$ the CDF of $W_\delta$ is continuous and strictly increasing, so the cutoff is unique, the upper-tail region has exact mass $p$, and $\delta(p)=\ddir(p)$.

\emph{Joint nuisance regularity.}
Write $\theta=(\beta^\circ,r)$, $\mu_r=a'r$, $s=r'x$, $g=m(x)-x'\beta^\circ+\lambda s/\mu_r$, and $t=(w/s-g)/\sigma_0(x)$ for $s\ne0$, so $W_{\theta,\lambda}=s(y-x'\beta^\circ)+\lambda s^2/\mu_r$.
Restrict to compact parameter sets with $\mu_r\ge\mu/2$, bounded $\lambda$, and $w\in[\eta,M]$ ($\eta>0$).
Given $x$, the score CDF is $F_x(t)$ ($s>0$), $1-F_x(t)$ ($s<0$), and $1$ ($s=0$).
For $s\ne0$,
\[
\begin{aligned}
  \partial_w F&=h_x(t)/(|s|\sigma_0),&
  \nabla_{\beta^\circ} F&=\operatorname{sign}(s)h_x(t)x/\sigma_0,\\
  \partial_\lambda F&=-|s|h_x(t)/(\mu_r\sigma_0),&
  \nabla_r F&=\frac{\operatorname{sign}(s)h_x(t)}{\sigma_0}
  \left[\left(-\frac w{s^2}-\frac\lambda{\mu_r}\right)x+\frac{\lambda s}{\mu_r^2}a\right].
\end{aligned}
\]
Because $t^2h_x(t)\to0$ pointwise in $x$, these derivatives extend continuously by $0$ at $s=0$; actual differentiability at $s=0$ holds because $|F-1|\le\Pop(|\varepsilon|>C_x/|s|\mid x)=O(s^2)=o(|s|)$ for fixed $x$.
Using $w/s=g+\sigma_0 t$ and $(1+t^2)h_x(t)\le M_h$,
\[
  \frac{h_x(t)}{|s|\sigma_0}\le\frac{C(1+|m(x)|+\norm x)}{\eta},\qquad
  \frac w{s^2}h_x(t)\le\frac{C(1+m(x)^2+\norm x^2)}{\eta},
\]
so all first derivatives and, hence, difference quotients along parameter segments are dominated by the integrable envelope $C\{1+|m(x)|+\norm x^3+\norm x\,m(x)^2\}$.
Thus the unconditional CDF is jointly $C^1$ on positive-score domains, with finite, continuous, strictly positive density $\E[h_x(t)/(|s|\sigma_0)]$ (extended by $0$ at $s=0$; positivity follows from $\mu_r>0,Q\succ0\implies\Pop(s\ne0)>0$).

\emph{Uniform regularity and positive variances.}
By the implicit function theorem and uniqueness, the continuous root path induces a compact positive cutoff path.
On a small common compact neighborhood of the nuisance, root, and cutoff paths, the density is bounded above and away from zero (\ref{C2}, \ref{U1}), and $L^1$ continuity of $Z_\theta=(r'x)^2/(a'r)$ keeps retained leverage at least $B_{\min}/2$ (\ref{C3} and the slope clause of \ref{U2}).
\Cref{lem:pointwise-regularity} gives direction differentiability with gradient \eqref{eq:g}.
Finally, with $\alpha(x)=m_a(p)'Q^{-1}x$ and $B=\Ba(p)$, the score $\Psi_a(p)/B-\gamma(x)u$ has $u$-slopes $-\alpha(x)/B-\gamma(x)$ on the retained region and $(t_a-\alpha(x))/B-\gamma(x)$ on the active region by \eqref{eq:Psi}.
Where $t_a\ne0$, these slopes differ by $t_a/B\ne0$, so conditional full support yields positive conditional --- and hence unconditional --- variance for both $\gamma=0$ and $\gamma=t_a$.
Path continuity, cutoff atomlessness, the common $L^2$ envelope, and compactness of $\fP$ yield positive variance floors (\ref{C4} and the variance clause of \ref{U2}).
\Cref{thm:fclt,lem:fitted-multiplier} complete the proof.
\end{proof}

For a fixed contrast $a_0\ne0$ and floor $b$ with $c=\vert{}a_0'\beta-b\vert{}>0$, orienting $a=\operatorname{sign}(a_0'\beta-b)\,a_0$ and using the variance calculation above with $\gamma(x)=r_a'x$ yields \Cref{thm:curve-band} at each fixed positive margin.

\subsection{Finite covariate support} \label{subsec:finite-design-proof}

\begin{proposition}[Finite-covariate primitive verification] \label{prop:finite-design-regularity}
Let $x$ take fixed values $x_1,\dots,x_J\in\R^d$ with probabilities $\pi_j>0$ and $Q=\sum_{j=1}^J\pi_jx_jx_j'\succ0$.
Suppose $y\mid x=x_j$ has a strictly positive continuous density $h_j$ on $\R$ and a finite second moment for each $j$.
Fix $a\ne0$ with $t_{a,j}=x_j'Q^{-1}a\ne0$ for all $j$.
Under i.i.d.\ sampling, with $\beta$ from \eqref{eq:model}, \Cref{ass:reg} holds at every $p\in(0,1)$, \Cref{ass:unif-p} holds on every compact $\fP\subset(0,1)$, and $\Ba(p)\ge(1-p)\min_j t_{a,j}^2/(a'Q^{-1}a)>0$.
\end{proposition}

\begin{proof}
Finite support and finite conditional second moments give \ref{C1} and the standing moments, while $z_j=t_{a,j}^2/\mu>0$ ($\mu=a'Q^{-1}a$) gives the leverage lower bound $B_{\min}=(1-\overline p)\min_j z_j>0$ on $\fP=[\underline p,\overline p]$, verifying \Cref{ass:denom}.
Full conditional support yields $\Tp(Y(a))>0$ (\Cref{lem:tail-concave}) and hence a positive finite root (\Cref{prop:pop-root}).
For $\theta=(\beta^\circ,r)$ near $(\beta,Q^{-1}a)$, let $s_j=r'x_j$ and $\gamma_j=-s_jx_j'\beta^\circ+\lambda s_j^2/(a'r)$.
Choose a compact neighborhood on which $a'r\ge\mu/2$ and each $s_j$ stays bounded away from zero with the sign of $t_{a,j}$.
Within cell $j$, the score is $W_{\theta,\lambda}=s_jy+\gamma_j$.
Its unconditional density is
\begin{equation} \label{eq:finite-design-density}
  f_{\theta,\lambda}(w)=\sum_{j=1}^J\frac{\pi_j}{|s_j|}h_j\!\left(\frac{w-\gamma_j}{s_j}\right).
\end{equation}
The mixture CDF is jointly $C^1$ with strictly positive density everywhere, establishing \Cref{ass:threshold} for all $\lambda\ge0$ without tail-decay conditions on $h_j$.
The remaining arguments of \Cref{prop:continuous-design-regularity} --- using $B_{\min}$, \eqref{eq:finite-design-density}, and the $L^2$ envelope $C(1+|y|)$ --- yield \ref{C2}--\ref{C4}, \ref{U1}--\ref{U2}, \Cref{thm:fclt}, and (for a fixed floor with positive oriented margin) \Cref{thm:curve-band}.
\end{proof}

\subsection{Matched signal-to-noise populations} \label{app:matched-t-population}

\Cref{tab:matched-t-population} compares two populations sharing the same covariate law, conditional means, and conditional variances --- matching $\vth$ and $V=\E[(a'Q^{-1}xu)^2]$ by construction --- to show what the standardized signal-to-noise ratio leaves undetermined (\Cref{sec:discussion}).

\begin{table}[htbp]
  \centering
  \small
  \caption{Sign tipping fractions at the same coefficient and asymptotic variance} \label{tab:matched-t-population}
  \begin{tabular*}{0.95\linewidth}{@{\extracolsep{\fill}}lrrrrrr@{}}
    \toprule
    & & & \multicolumn{3}{c}{Worst-case movement} & \\
    \cmidrule(lr){4-6}
    Design & $\vth$ & $\sqrt{V}$ & $\ddir(0.02)$ & $\ddir(0.10)$ & $\ddir(0.20)$ & $p^\dagger$ \\
    \midrule
    Gaussian errors & 0.2036 & 2.146 & 0.1211 & 0.4523 & 0.7987 & 0.0375 \\
    Logistic errors & 0.2036 & 2.146 & 0.1293 & 0.4540 & 0.7839 & 0.0356 \\
    \bottomrule
  \end{tabular*}
  \par\smallskip
  \begin{minipage}{0.95\linewidth}\footnotesize
    \emph{Notes.}
    The populations match in the coefficient $\vth=a'\beta$ and its asymptotic variance $V=\E[(a'Q^{-1}xu)^2]$ to within $10^{-12}$.
    At the reference sample size of $1{,}000$, both have $\vth/\sqrt{V/1{,}000}=3$ to the same tolerance.
    The sign tipping fraction is $p^\dagger=\inf\{p:\ddir(p)\ge\vth\}$, the first exclusion share at which worst-case movement reaches the coefficient.
    The movements and tipping fractions are computed by solving the population equations numerically.
  \end{minipage}
\end{table}

Both laws use four strata $s$ and binary treatment $T$, with $x=(1,T,\indic{s=2},\indic{s=3},\indic{s=4})'$, $a=(0,1,0,0,0)'$, stratum weights $w=(0.30,0.30,0.20,0.20)$, treatment probabilities $q=(0.5,0.3,0.7,0.4)$, and outcomes $y=b_s+\kappa_{\mathrm{eff}}g_sT+e$ where $b=(0.40,-0.25,0.70,-0.35)$, $g=(0.6,-0.1,0.9,-0.4)$, and $e\perp(s,T)$ has mean $0$ and variance $1$.
The Gaussian law takes $e\sim\Normal(0,1)$; the logistic law scales a standard logistic error by $\sqrt{3}/\pi$.
We choose $\kappa_{\mathrm{eff}}$ to make $\vth/\sqrt{V/1000}=3$ at $N=1{,}000$, giving $\kappa_{\mathrm{eff}}\approx0.8101$.
All eight cell probabilities $w_s(1-q_s),w_sq_s$ are positive, $x$ spans $\R^5$, and with $L_T=\sum_{s=1}^4w_sq_s(1-q_s)>0$ the cell index $x'Q^{-1}a=(T-q_s)/L_T$ is everywhere nonzero; hence both laws satisfy \Cref{prop:finite-design-regularity}.

\subsection{Uniform tipping-interval coverage over a restricted class} \label{app:uniform-tipping}

For a law $P$ and share $p$, write $\xi_P(p)=\quant{q_b}(1-p)$, define $\varphi_{A,P,p}$ by \eqref{eq:direct-if} at $\xi_P(p)$ with the corresponding selected-moment loadings, and set $\sigma_{A,P}^2(p)=\Var_P(\varphi_{A,P,p})$.

\begin{proposition}[Uniform coverage over a regular class] \label{prop:uniform-tipping}
Fix the regression dimension, reporting range $\fP\subset(0,1)$, and compact $K\subset(0,1)$ with $\fP\subset\operatorname{int}(K)$.
Use OLS adjustments and either a fixed floor $b$ or a proportional floor $b(P)=\kappa\vth(P)$ for fixed $0\le\kappa<1$.
Let $\mathcal C$ be a class of i.i.d.\ laws satisfying, for common positive constants $\varepsilon,M,\lambda_0,L_0,c_0,\rho,m_f,M_f,\sigma_0$:
\begin{enumerate}[label=\textup{(\roman*)},nosep]
  \item $\E_P[(|y|+|w|+\norm z)^{4+\varepsilon}]\le M$, $\lambda_{\min}(\E_P[zz'])\ge\lambda_0$, and $\E_P[v^2]\ge L_0$;
  \item $c(P)\ge c_0$ and $P(q_b<0)>0$;
  \item for every $p\in K$, $q_b$ has a density bounded between $m_f$ and $M_f$ almost everywhere on $(\xi_P(p)-\rho,\xi_P(p)+\rho)$, and $\sigma_{A,P}^2(p)\ge\sigma_0^2$.
\end{enumerate}
Apply the deterministic-grid procedure of \Cref{thm:breakdown-interval} (vanishing mesh, outer nodes bracketing $\fP$ and converging to its boundaries, all nodes eventually in $K$), and assume reporting-check failure probabilities tend to $0$ uniformly over $\mathcal C$.
Counting unreported intervals as noncoverage,
\[
  \liminf_{N\to\infty}\inf_{P\in\mathcal C}
  P^{\otimes N}\!\left\{\hat p_L\le p^\dagger_{\fP}(P)\le\hat p_U\right\}
  \ge 1-\alpha,
\]
without requiring $p^\dagger(P)$ to be separated from the boundaries of $\fP$.
\end{proposition}

\begin{proof}
Fix any deterministic sequence $(P^{(N)},p_N)\in\mathcal C\times K$, and write $\xi_N=\xi_{P^{(N)}}(p_N)$, $P_N$ for the empirical measure, and $\GG_N=\sqrt N(P_N-P^{(N)})$; all stochastic orders refer to this sequence.
Condition (i) bounds the nuisance parameters and yields an envelope $CH$, with $H=(1+|y|+|w|+\norm z)^2$ and $\sup_{P\in\mathcal C}\E_P[H^{2+\varepsilon/2}]<\infty$, for the score, its first two nuisance derivatives, and nuisance influences.
The OLS normal equations give nuisance error $\Delta_N=O_P(N^{-1/2})$, its linear expansion, and empirical mean-square consistency of fitted nuisance influences.

Since $|\xi_N|\min(p_N,1-p_N)\le\E_{P^{(N)}}|q_b|$, cutoffs are uniformly bounded.
By (iii), probability gaps on either side of $\xi_N$ are at least $m_f t$ and band probabilities at most $2M_f t$ ($0<t<\rho$), so empirical count convergence and truncation of $H$ localize all oracle and fitted minimizing cutoffs within $D_N=o_P(1)$ of $\xi_N$.
For their maximizing weights $s_N^a$ ($a=0,1$), $d_N=\indic{q_b>\xi_N}$, and $R_N(T)=D_N+CT\norm{\Delta_N}$,
\[
  P_N[H|s_N^a-d_N|]\le T P_N\{|q_b-\xi_N|\le R_N(T)\}+P_N[H\indic{H>T}]=o_P(1)
\]
by letting $N\to\infty$ and then $T\to\infty$.
For any oracle empirical cutoff $\hat\xi_N^0$,
\[
  |\GG_N(\ell_{\hat\xi_N^0}-\ell_{\xi_N})(q_b)|
  \le |\hat\xi_N^0-\xi_N|\sup_t|\GG_N\indic{q_b>t}|=o_P(1),
\]
as the empirical-CDF supremum is distribution-free $O_P(1)$.
The oracle and nuisance Taylor sandwiches of \Cref{prop:direct-support-null} therefore yield
\[
  \begin{aligned}
    \sqrt N\{\hat A_b(p_N)-A_{b,P^{(N)}}(p_N)\}
    &= N^{-1/2}\sum_{i=1}^N
       \varphi_{A,P^{(N)},p_N}(O_i)+o_P(1),\\
    \hat\sigma_A^2(p_N)-\sigma_{A,P^{(N)}}^2(p_N)
    &= o_P(1),
  \end{aligned}
\]
where variance consistency follows from the weighted bound, hinge contraction, and fitted nuisance-influence consistency.
The uniform $(2+\varepsilon/2)$ moment bound and variance floor $\sigma_0^2$ yield Lyapunov studentization uniformly over $\mathcal C\times K$.
Choose a cell containing $p^\dagger(P)$ clipped to the outer grid nodes, as in \Cref{cor:grid-sign-inversion}.
The population balance is nonpositive at any nonomitted left endpoint and nonnegative at any nonomitted right endpoint, so each tested endpoint rejects with probability at most $\alpha/2+o(1)$ uniformly.
The union bound gives acceptance of the chosen cell with probability at least $1-\alpha-o(1)$.
Clipping the surviving hull to $\fP$ then gives coverage of $p^\dagger_{\fP}(P)$, and uniform vanishing of reporting failures preserves the bound.
\end{proof}

Unlike the unrestricted finite-variance class in \Cref{prop:no-uniform-localization}, this class imposes common higher-moment and regularity bounds.
The result provides neither finite-sample distribution-free coverage nor a uniform width bound; conditions (ii)--(iii) exclude weak orientation and, on $K$, vanishing crossing cutoffs.

\section{Calibration Designs and Evidence} \label{app:calibration-designs}

\paragraph{Mindspark-based populations}
For each subject, take the complete-score analysis rows $(x_i,y_i)$ of \Cref{app:mindspark-details}, OLS fit $\hat\beta$, residuals $u_i=y_i-x_i'\hat\beta$, and $s^2=N^{-1}\sum_i u_i^2$.
Design rows are drawn i.i.d.\ uniformly from the empirical design, and conditional on $x_i$, outcomes follow one of five laws (with independent noise):
\begin{enumerate}[label=\textup{(\roman*)},nosep]
  \item \emph{normal:} $x_i'\hat\beta+s\varepsilon$, $\varepsilon\sim\Normal(0,1)$;
  \item \emph{heteroskedastic:} $x_i'\hat\beta+s_i\varepsilon$ with $\varepsilon\sim\Normal(0,1)$ and $s_i=K\exp\{\gamma(c_i-\bar c)/2\}$, where $c_i$ is baseline achievement, $\gamma=\operatorname{clip}_{[-0.75,0.75]}\{\operatorname{Cov}_N(c_i,\log(u_i^2+0.05s^2))/\operatorname{Var}_N(c_i)\}$, and $K>0$ is chosen so that $N^{-1}\sum_i s_i^2=s^2$;
  \item \emph{heavy-tail:} $x_i'\hat\beta+s t_3/\sqrt3$ for Student-$t_3$ errors;
  \item \emph{rounded:} normal-law outcomes rounded to the nearest tenth and clipped at the outward-rounded bounds $\min_i(x_i'\hat\beta-9s)$ and $\max_i(x_i'\hat\beta+9s)$ (population targets account for endpoint masses and recompute the projection);
  \item \emph{empirical-residual:} $x_i'\hat\beta+\tilde u$, drawing a centered empirical residual $\tilde u$ independently of $x_i$.
\end{enumerate}

\paragraph{STAR-based populations}
Using the $729\times32$ design of \Cref{app:star-details} (in an estimable basis preserving the combined-offer contrast), let $m_i=x_i'\hat\beta$ and let $s_{g(i)}$ be the root mean square of the residuals in observation $i$'s offer arm.
With independent $\varepsilon\sim\Normal(0,1)$ or Student-$t_5$ noise, the six laws are:
\textup{(i)} $y_i+0.25\varepsilon$;
\textup{(ii)} $y_i+\varepsilon$;
\textup{(iii)} linear normal, $m_i+s_{g(i)}\varepsilon$;
\textup{(iv)} linear heavy-tail, $m_i+s_{g(i)}\sqrt{3/5}\,t_5$;
\textup{(v)} nonlinear heteroskedastic, $y_i+s_{g(i)}\varepsilon$; and
\textup{(vi)} tilted nonlinear heteroskedastic, $y_i+s_{g(i)}\varepsilon$ with row sampling weights halved (then renormalized) for rows in any control category observed at most five times.
Laws \textup{(i)}--\textup{(v)} sample rows uniformly.

\paragraph{Numerical tolerances and checks}
Population equations are solved to residual tolerance $10^{-9}$ (Mindspark) and $10^{-7}$ (STAR), cross-checked within $10^{-8}$ and $10^{-9}$ against an independent scalar-root solver (with $2\times10^{-13}$ step tolerance for finite laws).
Sample fits enforce $\hat L>10^{-12}$, retained leverage above $10^{-10}$ at the largest padded count, and directional-curve numerical gaps at most $10^{-8}$.

\subsection{Additional scalar calibration} \label{app:scalar-additional}

A $100{,}000$-replication check of the $N=200$ $t_3$ cell (originally at $94.34\%$ with bounds $[93.63\%,95.00\%]$) yields $94.68\%$ ($[94.54\%,94.82\%]$).
The separate run's lower confidence bound exceeds the $94\%$ coverage benchmark for this law.
The stress tests below use the same padded-cell rule and clipped targets, treat unreported intervals as noncoverage, and set $\mu=\phi(\Phi^{-1}(1-p^\dagger))/(1-p^\dagger)$ to obtain a target crossing $p^\dagger$.

\emph{Boundary and exterior crossings.}
We evaluate two six-law families at $N=200$ ($12{,}000$ replications per law) over $p^\dagger \in \{.200,.2025,.103,.347,.080,.380\}$, spanning grid nodes, cell interiors, reporting boundaries, and exterior crossings.
The fixed-floor family uses an intercept-only model ($y=\mu+\varepsilon$, $b=0$).
The proportional-floor family regresses $y=2\mu+X+\varepsilon$ on $(1,X)$ with independent standard-normal variables $X$ and $\varepsilon$ and $\hat b=\hat\beta_0/2$.
Both families share the population support score $\mu+\varepsilon$, and every within-family lower coverage bound exceeds $94\%$.

\emph{Weak orientation.}
We run the proportional-floor design at $N=729$ ($12{,}000$ replications per law) over $p^\dagger \in \{.004,.005,.006,.050,.100,.101\}$, where smaller crossings correspond to smaller positive reference margins.
At the three smallest targets ($p^\dagger=0.4\%,0.5\%,0.6\%$), no interval was reported in $26.12\%$, $21.75\%$, and $17.45\%$ of draws, respectively, because the estimated coefficient was at or below its floor.
Unconditional coverage was $72.31\%$, $76.18\%$, and $80.73\%$, respectively.

\subsection{Estimated-margin band calibration} \label{app:mc-paired-gap}

We reuse the four-cell design of \Cref{app:scalar-validation} with fixed floor $1$ and independent normal or unstandardized $t_3$ errors.
Each replication estimates the orientation and margin and checks coverage against the population orientation.
Draws without an estimated orientation count as noncoverage.
Every draw yielded an estimated orientation.
The estimated orientation disagreed with the population orientation in $26$ of $1{,}600$ draws in the $t_3$ cell at $N=200$.
Population curve values at both endpoints of every count cell on $[0.02,0.20]$ are computed from conditional-tail integrals.
\Cref{tab:paired-gap} reports unadjusted multiplier-band coverage over the full range; restricting to count-cell starts raises simultaneous coverage by $0.13$--$0.88$ percentage points.

\begin{table}[htbp]
  \centering
  \small
  \caption{Simulated coverage of nominal 95\% gap bands} \label{tab:paired-gap}
  \begin{tabular*}{0.95\linewidth}{@{\extracolsep{\fill}}lrr@{}}
    \toprule
    Error law & $N$ & Simultaneous coverage \\
    \midrule
    Normal & 200 & 0.932 \\
     & 800 & 0.936 \\
     & 3,200 & 0.952 \\
    \addlinespace
    Student-$t_3$ & 200 & 0.927 \\
     & 800 & 0.943 \\
     & 3,200 & 0.946 \\
    \bottomrule
  \end{tabular*}
  \par\smallskip
  \begin{minipage}{0.95\linewidth}\footnotesize
    \emph{Notes.}
    A band covers if it contains the population gap (worst-case movement minus the conclusion margin) at every exclusion share from $2\%$ to $20\%$.
    Coverage is a fraction of all attempts.
    For each error law and sample size, all $1{,}600$ replications produce a regression fit and an estimated orientation.
    Each band uses $999$ multiplier draws shared across exclusion shares.
  \end{minipage}
\end{table}

\section{Composition and Arm-Restricted Deletions} \label{app:additional-empirical-analyses}

In the Mindspark math sample of \Cref{app:mindspark-details}, the unrestricted half-effect set comprises $\MSMathHalfOffered$ offered students and $\MSMathHalfControls$ controls (baseline quartile counts $9$, $5$, $7$, and $10$), with mean outcome residuals $+1.360$ and $-1.647$ among offered students and controls, respectively.
This exclusion retains $94.24\%$ of the reference identifying variation.
\Cref{tab:mindspark-composition} compares exclusions of the same size.

\begin{table}[htbp]
  \centering
  \small
  \caption{Adjusted Mindspark math gains after equal-sized exclusions} \label{tab:mindspark-composition}
  \begin{tabular*}{0.95\linewidth}{@{\extracolsep{\fill}}lrr@{}}
    \toprule
    Deletion rule & \shortstack{Fixed-adjustment\\coefficient} & \shortstack{Full-regression\\refit} \\
    \midrule
    Top half-effect support scores & 0.1845 & 0.1843 \\
    Lowest baseline & 0.4049 & 0.4120 \\
    Highest baseline & 0.3761 & 0.3763 \\
    Adverse residual & 0.1846 & 0.1843 \\
    Largest fitted influence scores & 0.1845 & 0.1843 \\
    Random (median) & 0.3693 & 0.3693 \\
    \bottomrule
  \end{tabular*}
  \par\smallskip
  \begin{minipage}{0.95\linewidth}\footnotesize
    \emph{Notes.}
    Each rule removes 31 of 535 students with usable baseline and endline math scores.
    Coefficients are in baseline standard deviations, and 0.1847 is half the full-sample gain.
    The baseline rules pool both offer arms.
    The adverse residual rule ranks full-sample residuals signed by offer status, and the influence rule ranks scores fitted on the full sample.
    The random row reports medians across 2,000 deletion sets of the same size.
    Each refit reports the coefficient from reestimating the regression on the students retained by that rule.
  \end{minipage}
\end{table}

\paragraph{Arm-restricted sample audits}
Holding the reference adjustment and specification fixed, order each group's fitted support scores $\hat q_{g,[1]} \ge \hat q_{g,[2]} \ge \cdots$.
Provided every eligible set retains positive identifying variation, some exclusion with exact group counts $(k_g)_g$ overturns the conclusion if and only if $\sum_g\sum_{j=1}^{k_g}\hat q_{g,[j]} \ge \sum_i\hat q_i$.
The arm-only minima are the smallest overturning exact counts with all other groups held at zero.

In Mindspark, arm-only half-effect minima are $46/264$ ($17.42\%$) among offered students or $41/271$ ($15.13\%$) among controls, compared with the pooled $\MSMathHalfK/\MSMathN$.
In the STAR audit of \Cref{sec:star-illustration}, the half-effect minimum is $8/\STARFocalN$ ($\STARHalfArmShare\%$) in the combined-offer arm and $31/667$ ($4.65\%$) across the remaining arms.

\end{document}